\documentclass[aps,prl,reprint,superscriptaddress,amsmath,amssymb,nofootinbib]{revtex4-2}
\usepackage[T1]{fontenc}
\usepackage{microtype,graphicx,tikz}
\usetikzlibrary{arrows.meta}
\definecolor{ink}{HTML}{183F68}
\definecolor{teal}{HTML}{006C63}
\definecolor{rust}{HTML}{A03F16}
\makeatletter
\newenvironment{supprefs}{\NAT@thebibliography{99}}{\endNAT@thebibliography}
\makeatother
\usepackage{amsthm,mathtools,booktabs,needspace,placeins,xurl}
\usetikzlibrary{calc,positioning,plotmarks}
\definecolor{QPblue}{HTML}{183F68}
\definecolor{QPgreen}{HTML}{006C63}
\definecolor{QPfocus}{HTML}{A03F16}
\colorlet{QPedge}{ink!75}
\colorlet{QPwash}{ink!3}
\colorlet{QPrule}{ink!40}
\colorlet{QPbluewash}{ink!6}
\colorlet{QPgreenwash}{QPgreen!6}
\colorlet{QPfocuswash}{rust!6}
\newtheorem{boxtheorem}{Theorem}[section]
\newtheorem{boxlemma}[boxtheorem]{Lemma}
\newtheorem{boxproposition}[boxtheorem]{Proposition}
\theoremstyle{definition}
\newtheorem{boxdefinition}[boxtheorem]{Definition}
\newenvironment{qphighlight}{}{}
\colorlet{qurablue}{QPblue}
\colorlet{qurateal}{QPgreen}
\providecommand{\Description}[1]{}
\DeclareMathOperator{\Tr}{Tr}
\DeclareMathOperator{\diag}{diag}
\DeclareMathOperator{\U}{U}
\newcommand{\C}{\mathbb C}
\newcommand{\bra}[1]{\langle#1|}

\usepackage[hypertexnames=false,colorlinks,linkcolor=ink,citecolor=ink,urlcolor=ink,pdftitle={Exact Cost of Reversing an Unknown Unitary and Resetting the Memory}]{hyperref}
\newcommand{\ket}[1]{\lvert #1\rangle}
\newcommand{\lead}[1]{\par\noindent\textit{#1.---}}
\newcommand{\gz}{\affiliation{Thrust of Artificial Intelligence, Information Hub, The Hong Kong University of Science and Technology (Guangzhou), Guangdong 511453, China}}
\begin{document}
\title{Exact Cost of Reversing an Unknown Unitary and Resetting the Memory}
\author{Ranyiliu Chen}
\affiliation{Quantum Science Center of Guangdong-Hong Kong-Macao Greater Bay Area, Shenzhen 518045, China}
\author{Ziao Tang}\gz
\author{Lei Zhang}\gz
\author{Yimeng Cao}\gz
\author{Xin Wang}\email{felixxinwang@hkust-gz.edu.cn}\gz
\begin{abstract}
Atomic sensors use a reversed evolution to amplify weak signals. Quantum algorithms use an inverse to amplify the probability of a desired outcome. How many times must we run an unknown device forward to implement its inverse? We determine the minimum for exact, deterministic inversion of a $d$-dimensional unitary in fixed causal order. Only qubits attain the known $d^2$ lower bound. For every $d\ge3$, we prove that one more call is necessary and sufficient. We construct the circuits by working backwards from the state left in memory to determine which paths must interfere. At the minimum query count, every circuit leaves a record of the device. For every $U$ there is a $V$ whose memory state is orthogonal to that of $U$, so a measurement on the memory alone distinguishes the two perfectly. Returning all auxiliary systems to a fixed pure state raises the minimum to $d^2+d-1$ calls. In repeated use, one entangled pair from each run can replace the first call of the next, giving $m$ inversions of the same device in $md^2+1$ calls for $d\ge3$.
\end{abstract}
\maketitle
\begingroup\frenchspacing
\spaceskip=.27em plus .14em minus .10em\relax
\setlength{\abovedisplayskip}{3.5pt plus 1pt minus 1pt}
\setlength{\belowdisplayskip}{3.5pt plus 1pt minus 1pt}
\setlength{\belowdisplayshortskip}{3pt plus 1pt minus 1pt}
\setlength{\textfloatsep}{11pt plus 2pt minus 2pt}
\setlength{\intextsep}{10pt plus 2pt minus 2pt}
\lead{Introduction}
Reversing the sign of a Hamiltonian can amplify weak signals in atomic sensors~\cite{L-satin}. In many-body systems, reversal reveals how perturbations spread~\cite{L-echo}. The echo $U^\dagger P U$ of a local pulse $P$ gives access to out-of-time-order correlations~\cite{L-ion} that can be costly to infer from time-ordered measurements~\cite{L-csm}. What if we can repeat $U$ but have no control over its generator?

The same question arises in quantum search. Amplitude amplification generalizes Grover search~\cite{L-grover} by using $U^\dagger$ to reflect about $U\ket0$~\cite{L-grover-general,L-bhmt}. It raises success probability $p$ to a constant in $O(1/\sqrt p)$ calls. With forward access alone some instances require $\Omega(1/p)$ calls~\cite{L-tw}. Quantum singular value transformation likewise uses both directions~\cite{L-qsvt}.

Known Hamiltonian structure can simplify inversion~\cite{L-str}. Learning an arbitrary $U\in\mathrm U(d)$ to diamond error $\epsilon$ costs $\Theta(d^2/\epsilon)$ calls~\cite{L-est}, yet $d-1$ calls suffice for exact inversion with heralded failure~\cite{L-quintino-inversion}. Deterministic exact inversion requires at least $d^2$ calls~\cite{L-odake}. Qubits attain this bound~\cite{L-yoshida,L-pqcomb}. In general the quantum unitary reversal algorithm (QURA) uses $(\pi/2)d^2+O(d)$ calls~\cite{L-qura}. Even small constant error requires $\Omega(d^2)$ calls~\cite{L-cyz}.

Do $d^2$ calls suffice beyond qubits? Can we also restore the apparatus to its initial state? Uncomputing temporary records by retracing the circuit~\cite{L-bennett} would require the very inverse we seek.

We find that for $d\ge3$ recovery takes $d^2+1$ calls. Requiring the apparatus to return to its initial state costs another $d-2$. Reusing the record lets amplitude amplification beat independent trials when $p=o(d^{-4})$.

\newtheoremstyle{letter}{3pt}{3pt}{\normalfont}{}{\bfseries}{.}{.4em}{\thmname{#1}\thmnumber{ #2}\thmnote{ (#3)}}
\theoremstyle{letter}
\newtheorem{letterresult}{Theorem}
\lead{Two costs of reversal}
We allow $q$ unconditional calls to the same $U\in\mathrm U(d)$ in fixed causal order~\cite{L-comb08,L-guide}. Known isometries $W_j$ may use any finite memory and adapt to stored outcomes. Neither $U^\dagger$ nor controlled-$U$ is supplied~\cite{L-no-control,L-gavorova-topology}. Including every auxiliary system in the output, the full isometry $A_U$ in Fig.~\ref{fig:task} must satisfy
\begin{equation}
 A_U\ket\psi=U^\dagger\ket\psi\otimes\ket{\eta_U}
 \label{inverse}
\end{equation}
for every $U$ and every input $\ket\psi$. Linearity makes the memory independent of $\psi$, preserving entanglement with any reference. In ordinary inversion $\ket{\eta_U}$ may depend on $U$. Clean inversion returns the entire memory, including the environment, to a fixed pure state up to phase.

\begin{letterresult}[Exact query costs]\label{letter:exact}
For $d\ge2$, the optimal forward query counts for exact deterministic inversion of an unknown $U\in\mathrm U(d)$ in fixed causal order are
\begin{align}
 Q_{\rm inv}(d)&=\begin{cases}4,& d=2,\\ d^2+1,&d\ge3,\end{cases}\nonumber\\
 Q_{\rm clean}(d)&=d^2+d-1\qquad(d\ge2).
 \label{cost}
\end{align}
\end{letterresult}
Here $Q_{\rm inv}$ permits a record and $Q_{\rm clean}$ requires reset. The difference between these separate minima need not equal the cost of erasing a particular record.

\begin{figure}[!htbp]
\centering
\begin{tikzpicture}[x=1cm,y=1cm,font=\footnotesize\sffamily,>=Stealth,
 gate/.style={draw=ink!60,fill=ink!5,rounded corners=1.5pt,minimum width=.62cm,minimum height=1.08cm,inner sep=1pt}]

\foreach \y/\a/\b in {.98/{\ket\psi=U\ket\phi}/{\ket\phi},.36/{\ket0}/{\ket{\eta_U}}}{
\node[anchor=east] at (1.88,\y) {$\a$};
\draw (1.94,\y)--(4.45,\y);
\node at (4.76,\y) {$\cdots$};
\draw[->] (5.07,\y)--(7.24,\y);
\node[anchor=west] at (7.29,\y) {$\b$};}
\foreach \x/\j in {2.38/0,4.01/1,6.55/q}
\node[gate] at (\x,.67) {$W_\j$};
\foreach \x in {3.19,5.7}
\node[fill=ink,text=white,minimum size=.52cm,inner sep=1pt] at (\x,.98) {$U$};
\draw[ink!35] (.03,-.09)--(8.39,-.09);
\draw[->,ink] (.06,-.59)--(8.44,-.59);
\foreach \x/\lab in {1.03/{d^2},4.21/{d^2+1\ \ldots\ d^2+d-2},7.41/{d^2+d-1}}{
\node at (\x,-.33) {$\lab$};
\fill[ink] (\x,-.59) circle(1.35pt);}
\foreach \x/\w/\c/\uppertext/\lowertext in {1.03/1.95/rust/{Data error $>0$}/{Joint error $1$},4.21/4.16/ink/{Data error $0$}/{Joint error $1$},7.41/2.01/teal/{Data error $0$}/{Joint error $0$}}{
\fill[\c!7] (\x-\w/2,-.78) rectangle (\x+\w/2,-1.83);
\draw[\c,line width=1pt] (\x-\w/2,-.78)--(\x+\w/2,-.78);
\node[font=\scriptsize\sffamily,text=\c] at (\x,-1.09) {\uppertext};
\node[font=\scriptsize\sffamily,text=\c] at (\x,-1.54) {\lowertext};}
\end{tikzpicture}
\caption{Reversal at fixed forward call counts ($d\ge3$). Optimal worst-case half diamond errors compare recovery of the data alone with recovery and a fixed pure reset. The middle interval contains $d-2$ counts. Each optimum is taken separately.}

\label{fig:task}
\end{figure}
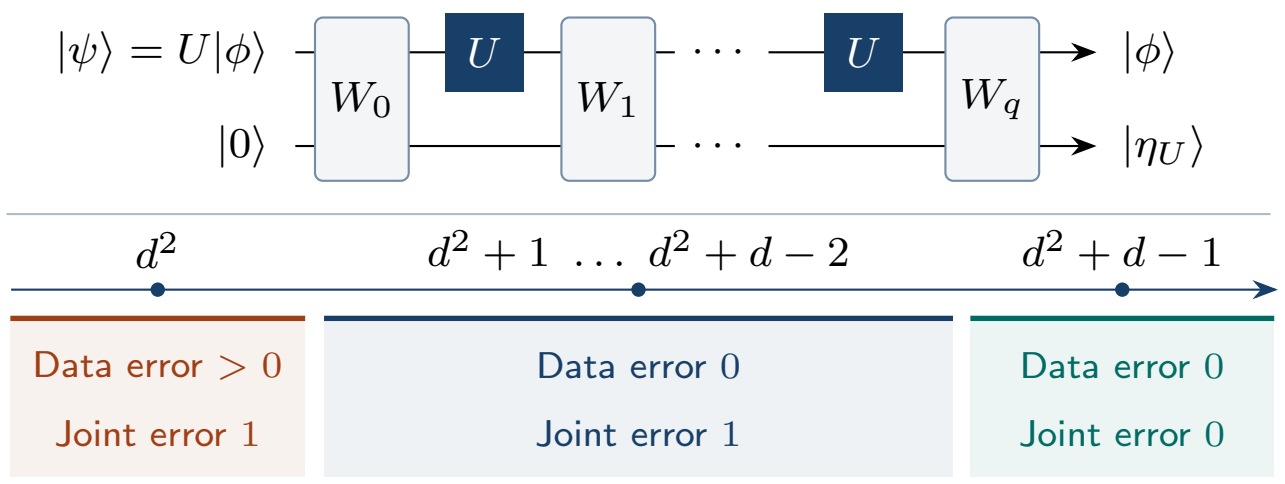

\lead{Designing the decoder first}
Write $\ket\psi=U\ket\phi$, where $\ket\phi$ is the state to recover. This costs no query. Each query changes the encoding $V_n(U)$, starting with $V_1(U)=U$. After $q$ calls, one decoder must map $V_N(U)\ket\phi$ to $\ket\phi\ket{\eta_U}$ for every $U$, where $N=q+1$. Preservation of inner products gives the necessary and sufficient Knill--Laflamme condition~\cite{L-knill-laflamme}
\begin{equation}
 V_N(U)^\dagger V_N(U')=\langle\eta_U|\eta_{U'}\rangle I_d .
 \label{kl}
\end{equation}
For $U'=U$ this checks normalization. For distinct devices, the overlap must act on the data as a scalar equal to the memory overlap. Choosing the record thus fixes the overlaps we must reach, even though we never learn $U$.

Group the $n$ factors of $U$ in $V_n(U)$ by symmetry. The irreducible sectors $U_\lambda$ of $U^{\otimes n}$ have dimensions $D_\lambda$~\cite{L-grinko-combs}. Each sector is labeled by a Young diagram $\lambda$ of $n$ cells in at most $d$ rows of nonincreasing length. Coupling the data to a parent sector $\mu$ adds one cell. We mark this cell to identify the edge $\mu\nearrow\lambda$ through which the data entered.

Our first call acts on half of a Bell pair. Coupling that half to $U\ket\phi$ gives symmetric and antisymmetric sectors. Their marks are $(1,2)$ and $(2,1)$, with probabilities
\begin{equation}
 p_+=\frac{d+1}{2d},\qquad p_-=\frac{d-1}{2d}.
 \label{bell}
\end{equation}
The queried half is maximally mixed, so each weight is the sector dimension divided by $d^2$.

Which weights permit recovery? Write $w_{\lambda\mu}$ for the probability of a marked diagram. Equation~(\ref{kl}) requires every occupied $\lambda$ to have $d$ rows and fixes the conditional probabilities
\begin{equation}
 \frac{w_{\lambda\mu}}{\sum_\nu w_{\lambda\nu}}
       =\frac{D_\mu}{dD_\lambda}.
 \label{terminal}
\end{equation}
Indeed, coupling $\lambda$ to the conjugate data representation gives $dD_\lambda$ dimensions, with each parent occurring once. For fewer than $d$ rows one summand has negative last highest weight and is absent from any polynomial encoding. Conversely, the stated weights allow a fixed basis change to separate data and memory~\cite{L-supp}. Choosing the record fixes the sector totals, so Eq.~(\ref{terminal}) tells us how much weight each parent must supply.

\lead{How one query creates interference}
Each call adds a cell. A mark can stay if removing its cell still leaves a Young diagram. Alternatively, paths with different marks can interfere and transfer the mark to the new cell. Label a cell $(i,j)$ by its diagonal, or \emph{content}, $j-i$. Let $a_\mu$ and $b_\kappa$ denote the contents removed from and added to $\lambda$, respectively. The amplitudes that interfere transform as $y=T_\lambda x$ with
\begin{equation}
 (T_\lambda)_{\kappa\mu}=
 \frac{\sqrt{D_\kappa D_\mu}}{D_\lambda(b_\kappa-a_\mu)}.
 \label{T}
\end{equation}
The denominator comes from swapping the last two registers in the Young basis. The dimensions normalize the amplitudes. Paths with orthogonal memory flags cannot interfere, even if the flags are never read. Paths sharing a flag $e$ add coherently. For their amplitudes $x_e$, the diagonals of $X=\sum_e x_e x_e^\dagger$ and $T_\lambda X T_\lambda^T$ give the incoming and outgoing weights. Since $T_\lambda$ is real, only $\operatorname{Re}X$ matters.

In our qutrit circuits the second call brings both marks to the diagram $(2,1)$ with weights $2/3$ and $1/3$. On the next call, the row $(-3\sqrt2,6)/8$ of $T_\lambda$ gives the following weight at content zero for paths sharing a flag with relative phase $\theta$,
\[
 \left|-\frac{3\sqrt2}{8}\sqrt{\frac23}
       +\frac68\frac{e^{i\theta}}{\sqrt3}\right|^2
 =\frac38(1-\cos\theta).
\]
Distinct flags remove the phase dependence and give $3/8$. Both circuits need $5/8$, obtained with a shared flag and $\cos\theta=-2/3$.

The gates must also preserve coherence with a reference. We implement each step as a change of encoding (Fig.~\ref{fig:execute} in the Supplemental Material~\cite{L-supp}),
\[
 V_{n+1}(U)=W_n^{\rm out}(I\otimes U)W_n^{\rm in}V_n(U).
\]
To implement $W_n^{\rm in}$, factor the Gram matrices into vectors $x_e$. For each occupied edge, divide all outgoing amplitudes by the square root of its weight. The resulting unit vector specifies the superposition of paths and flags to prepare.

In the symmetry decomposition of Grinko \emph{et al.}~\cite{L-grinko-combs}, full paths label multiplicities. For inversion, all paths reaching the same marked edge multiply the same encoded state. Thus $W_n^{\rm out}$ can coherently erase the path history after each query by rotating a known flag vector to a fixed state.

Conversely, expanding any circuit in matrix elements of $U_\lambda$ and using orthogonality gives Eq.~(\ref{bell}) and the same local Gram matrix rule~\cite{L-supp}. Exact inversion with arbitrary finite memory thus reduces to reaching the weights~(\ref{terminal}) on marked edges.
\lead{Counting queries by interference}
The content is an eigenvalue of the sum of swaps of the last factor with all preceding factors~\cite{L-supp}. For the Bell step it is simply the swap parity $\pm1$. Let $M_r$ be its $r$th moment under $w$. Set $A=\operatorname{diag}(a_\mu)$, $B=\operatorname{diag}(b_\kappa)$ and $u_\mu=\sqrt{D_\mu/D_\lambda}$. Then
\begin{equation}
 \widehat T^{\,T} B\widehat T=A+uu^T=:H .
 \label{rank}
\end{equation}
Here $\widehat T$ completes $T_\lambda$ to an orthogonal matrix. For fewer than $d$ rows, append a zero-amplitude input of content $-d$ and complete $u$ to norm $\sqrt d$. To prove Eq.~(\ref{rank}), note that $B\widehat T-\widehat T A$ cancels the denominator in Eq.~(\ref{T}), leaving $vu^T$ with $v_\kappa=\sqrt{D_\kappa/D_\lambda}$. Now multiply by $\widehat T^{\,T}$ and use $\widehat T u=v$~\cite{L-supp}.

An interfering vector changes $M_r$ by $x^\dagger(H^r-A^r)x$. Fixed marks contribute zero. In particular, the mean increases by $|u^\dagger x|^2$. It starts at $1/d$ by Eq.~(\ref{bell}) and must end at $(N-d^2)/d$ by Eq.~(\ref{terminal}). Summing over all diagrams and flags after the Bell step gives every exact inverter the same constraint,
\begin{equation}
 \boxed{\displaystyle q-d^2=d\sum_x|u^\dagger x|^2.}
 \label{budget}
\end{equation}
No later query can undo an increase in the mean. Thus at $q=d^2$ the amplitudes must cancel along $u$ for each flag separately. This cancellation also constrains the higher moments.

\lead{Why only qubits attain equality}
At $q=d^2$, $u^\dagger x=0$ implies $Hx=Ax$. Hence the increments of the next two moments are
\begin{equation}
 \delta_2=0,\qquad \delta_3=|u^\dagger Ax|^2 .
 \label{third}
\end{equation}
Thus $M_2=1$ fixes the terminal diagram. Monotonicity of $M_3$ will rule out reaching it for $d>2$.

At fixed $N$ the conditional second moment in Eq.~(\ref{terminal}) depends on shape only through $d^{-1}\sum_i(\lambda_i-i)^2$~\cite{L-supp}. Moving a cell from a longest to a shortest row decreases this sum if their lengths differ by at least two.

At $N=d^2+1$ the unique minimizer is a square plus one cell, $K=(d+1,d,\ldots,d)$. Its two removable cells have contents $d,0$. The mean $1/d$ fixes the weight at $d$ to $1/d^2$, giving second moment one. Thus all weight must end on $K$.

Trace the last two calls backwards. The last cannot move a mark. An interfering vector would feed only one child, of content $b$, giving $Ax=Hx=bx$ by Eq.~(\ref{rank}). This is impossible since addable and removable contents are disjoint. Only the square parent of $K$ can supply the fixed bottom-right mark, of weight $1-1/d^2$.

That corner is the only removable cell of the square, so the preceding call must have added and marked it. Its parent $C$ is the square missing this corner. Interference at $C$ takes contents $\pm1$ to $0,d$, the only outputs leading to $K$. If the incoming weight is $m$ and the two outgoing weights are $p_0,p_d$, conservation of weight and second moment gives $p_0+p_d=m=d^2p_d$. Since $p_0=1-1/d^2$, we get $m=1$.

Thus two calls before recovery all weight lies on $C$, with marks at $(d-1,d)$ and $(d,d-1)$ on $C$. They have the same contents $\pm1$ as the initial marks but lie farther along the diagonals for $d>2$ [Fig.~\ref{fig:last}(a)]. At both ends $M_3=M_1=1/d$, so Eq.~(\ref{third}) forces $u^\dagger Ax=0$ throughout this interval. At the first attempted move, put $z_\pm=u_\pm x_\pm$. The two cancellations require $z_++z_-=z_+-z_-=0$. Neither mark can move. Only for qubits are both already in place.

\lead{How one more call enables recovery}
An extra call changes the role of $K$. Instead of decoding there, we use it to feed two output sectors. For $d\ge3$ choose the record to be two Choi pairs $\ket{J_U}=(U\otimes I)\ket\Phi$, where $\ket\Phi=d^{-1/2}\sum_i\ket{i,i}$. The $d\times d$ square contributes only $(\det U)^d$. The two remaining cells carry the symmetric and antisymmetric sectors $S,E$ of $U^{\otimes2}$ with weights $p_\pm$. By Eq.~(\ref{terminal}) each needs weight $1/d^2$ from $K$.

\begin{figure}[!t]
\centering
\begin{tikzpicture}[x=1cm,y=1cm,font=\footnotesize\sffamily,>=Stealth]
\node[anchor=west,inner sep=0pt,font=\footnotesize\sffamily\bfseries] at (0,3.18) {(a) At the bound: the marks cannot move};
\foreach \d/\x/\txt/\col in {2/0/match/teal,3/4.15/mismatch/rust}{
\begin{scope}[shift={(\x,2.83)},x=.25cm,y=-.25cm]
\foreach \i in {1,...,\d}
\foreach \j in {1,...,\d}{
\ifnum\i=\d\ifnum\j=\d\else\draw[black!55] (\j,\i) rectangle ++(1,1);\fi
\else\draw[black!55] (\j,\i) rectangle ++(1,1);\fi}
\foreach \a/\b in {1/2,2/1}{\fill[ink] (\a+.5,\b+.5) circle (1.7pt);}
\draw[\col,line width=.9pt] (\d,\d-1) rectangle ++(1,1);
\draw[\col,line width=.9pt] (\d-1,\d) rectangle ++(1,1);
\node[anchor=west,text=\col] at (4.35,2.45) {$d=\d$ \txt};
\end{scope}}
\node[anchor=west,inner sep=0pt,font=\footnotesize\sffamily\bfseries] at (0,1.75) {(b) One more call for a qutrit};
\newcommand{\branchshape}[5]{%
\begin{scope}[shift={(#1,#2)},x=.215cm,y=-.215cm]
\foreach \r/\len in {1/#3,2/#4,3/3}
 \foreach \c in {1,...,\len}
 \draw[black!52,fill=black!3,line width=.3pt] (\c,\r) rectangle ++(1,1);
#5
\end{scope}}
\branchshape{-.14}{1.07}{4}{3}{
\fill[ink] (4,1) rectangle ++(1,1);
\fill[ink] (3,3) rectangle ++(1,1);}
\node at (.50,-.09){$K$};
\branchshape{2.03}{1.61}{5}{3}{\fill[ink] (5,1) rectangle ++(1,1);}
\branchshape{2.03}{.46}{4}{4}{\fill[teal] (4,2) rectangle ++(1,1);}
\draw[ink,->,semithick] (1.03,.53)--(2.12,1.05);
\draw[teal,->,semithick] (1.03,.53)--(2.12,-.08);
\node at (1.70,.49){$U$};
\node[ink] at (3.65,1.07){$S$};
\node[teal] at (3.65,-.06){$E$};
\draw[black!22] (4,-.60)--(4,1.65);
\foreach \y/\lab/\dx in {.93/{Distinct flags}/.33,-.23/{Shared flag}/0}{
\node at (6.27,\y+.46) {\lab};
\fill[ink] (4.29,\y-.15) rectangle (6.27+\dx,\y+.23);
\fill[teal] (6.27+\dx,\y-.15) rectangle (8.25,\y+.23);
\node[white] at (5.24,\y+.04) {$S$};
\node[white] at (7.40,\y+.04) {$E$};}

\draw[white,dashed] (6.27,1.16)--(6.27,.78);
\draw[black!22] (0,-.71)--(8.27,-.71);
\node[anchor=west,inner sep=0pt,font=\footnotesize\sffamily\bfseries] at (0,-1.03) {(c) Qutrits: same recovery, different reset times};
\foreach \x/\lab in {2.12/6,4.76/10,5.42/11,7.40/14}{
\draw[black!22] (\x,-1.57)--(\x,-2.48);
\node at (\x,-1.40) {$\lab$};}
\node[anchor=west] at (0,-1.40) {Calls};
\draw[ink,very thick] (.17,-2.07)--(2.12,-2.07);
\foreach \y/\col/\endx/\lab in {-1.82/ink/7.4/{Square},-2.34/teal/5.42/{Rectangle}}{
\draw[\col,thick] (2.12,-2.07)--(2.54,\y)--(4.76,\y);
\node[fill=white,inner sep=1pt,text=\col] at (3.52,\y) {\lab};
\fill[\col] (4.76,\y) circle(2.2pt);
\draw[\col,thick,dashed] (4.76,\y)--(\endx,\y);
\fill[\col] (\endx,\y) ++(-2pt,-2pt) rectangle ++(4pt,4pt);}
\node[anchor=west,teal] at (5.65,-2.34) {$+1$};
\node[anchor=west,ink] at (7.52,-1.82) {$+4$};
\end{tikzpicture}
\caption{(a) At $d^2$ calls only qubits match initial marks (dots) to required corners (outlines). (b) For $d=3$ and $t=1/(2d^2)$, inputs $(3t,t)$ give $(7t/3,5t/3)$ with distinct flags. A shared flag and a phase yield the target $(2t,2t)$. (c) Both circuits release the data at call ten (dots). Squares mark complete reset.}
\label{fig:last}
\end{figure}
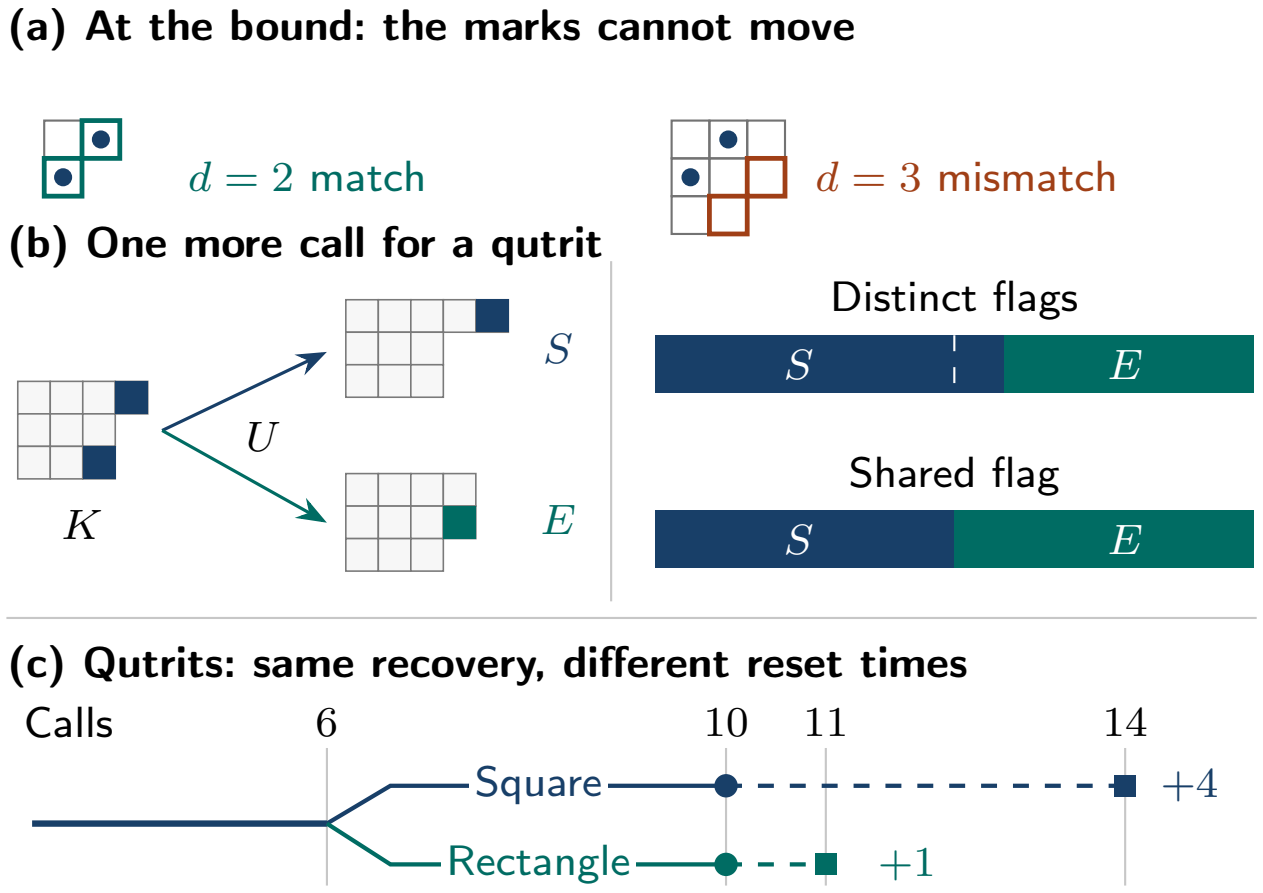

The square circuit uses the first interference on $(2,1)$ to place $5/8$ at content zero and $3/8$ in total at $\pm2$, raising $M_2$ to $3/2$. At $(3,2,1)$ this split allows weighted amplitudes $u_\mu x_\mu$ in the ratio $1:-2:1$ at contents $2,0,-2$~\cite{L-supp}. Their sum vanishes, preserving $M_2$ by Eq.~(\ref{third}). We repeat this cancellation as we grow the square one side at a time (Supplemental Material, Fig.~\ref{fig:square-stage}).

At $K$ only $d$ and zero remain. Thus $M_2=3/2$ fixes the weight at $d$ to $3/(2d^2)$, three quarters of the required $2/d^2$. Take the remaining quarter from content zero. To split the total equally, use the Gram matrix in the basis $(d,0)$\begingroup\setlength{\arraycolsep}{3pt}\thickmuskip=3mu\medmuskip=2mu
\begin{equation}
 X=\sum_e x_e x_e^\dagger
 =\frac1{2d^2}\begin{pmatrix}
 3&-1/\sqrt{d^2-1}\\
 -1/\sqrt{d^2-1}&1
 \end{pmatrix}.
\end{equation}
\endgroup Indeed, Eq.~(\ref{T}) gives $\operatorname{diag}(T_KXT_K^T)=(1,1)/d^2$. A single shared flag suffices. Set $x=(\sqrt3,e^{i\theta})^T/(\sqrt2\,d)$ with $\cos\theta=-1/\sqrt{3(d^2-1)}$. Then $\operatorname{Re}(xx^\dagger)=X$. Distinct flags would lose the cross term that equalizes the outputs [Fig.~\ref{fig:last}(b)]. Send the remaining weight at zero to $S,E$ in amounts $p_\pm-1/d^2$ without moving the mark. Both sectors now admit the same decoder.

The scaled mean $dM_1$ rises from $1$ to $3/2$ at the first interference and from $3/2$ to $2$ at the last. Each contributes half the excess in Eq.~(\ref{budget}). At $K$, the mark of content $d$ carries too much weight for immediate recovery. The final call lets two sectors share that weight, so both satisfy the decoding condition.

\lead{What the apparatus remembers}
Could another optimal circuit leave no record at all?
\begin{letterresult}[Distinguishable records]\label{letter:record}
Suppose a circuit satisfies Eq.~(\ref{inverse}) with $q$ forward calls and $d\nmid(q+1)$. For every $U\in\mathrm U(d)$ there is a $V\in\mathrm U(d)$ with $\langle\eta_U|\eta_V\rangle=0$.
\end{letterresult}
Fix $U$ and write $f(V)=\langle\eta_U|\eta_V\rangle$. Replacing $V$ by $zV$ multiplies the circuit by $z^q$ and the inverse by $z^{-1}$. Hence $f(zV)=z^{q+1}f(V)$ for $|z|=1$. If $f$ never vanished, its phase would wind $q+1$ times along the scalar loop. This loop rotates each of $d$ equivalent coordinate phases once, so its winding must be divisible by $d$~\cite{L-gavorova-topology}.

At $q=Q_{\rm inv}(d)$, Theorem~\ref{letter:record} lets us distinguish a pair of devices perfectly by measuring only the memory. For imperfect inversion the same winding argument applies to the overlap of the actual and ideal outputs on a Bell input with any prescribed pure reset. If $d\nmid(q+1)$, this overlap vanishes for some device, giving unit worst-case joint error [Fig.~\ref{fig:task}]~\cite{L-supp}. Clean inversion requires $d\mid(q+1)$, so Eq.~(\ref{budget}) gives $q\ge d^2+d-1$.

\lead{How to reset in one final call}
To attain this bound we change the record. One call on the second half of the conjugate pair $\ket{J_{\overline U}}$ restores the Bell pair since $(\overline U\otimes U)\ket\Phi=\ket\Phi$. How can forward calls produce $\ket{J_{\overline U}}$?

A $d\times(d+1)$ rectangle missing one corner represents $(\det U)^{d+1}\overline U$. It is the rotated complement of the one-cell diagram. Complementation preserves dimensions, so the initial Bell weights become exactly the weights needed to decode the conjugate pair.

We transpose the amplitude transfer while still calling $U$ forwards. Take the complements along the first half of the path, rotate them by $180^\circ$ and read them backwards. Each step again adds a cell. The contents $a\to b$ become $1-b\to1-a$, preserving the denominator in Eq.~(\ref{T}) and transposing the coupling matrix on the occupied subspace.

The halves meet at the self-complementary staircase $(d,d-1,\ldots,1)$. The central query preserves binomial weights. We reach them from the Bell weights by adding one cell per row at each successive staircase. To find the phases, write the sum in $T_\lambda x$ as a rational function whose residues specify inputs and whose values specify outputs. The interpolant for the squared modulus of its numerator is positive on the real line. Choosing one root per conjugate pair fixes the phases~\cite{L-supp}.

With $L=d(d+1)/2$ staircase cells, recovery takes $1+2(L-2)+1=d^2+d-2$ calls, including the Bell and central calls. Reset takes one more. For qubits recovery occurs at call four, completing Theorem~\ref{letter:exact}.

\begin{table}[!htb]
\caption{Forward calls and logical space~\cite{L-qura,L-supp}. We save $36.3\%$ of QURA's calls asymptotically but use more qubits.}
\label{tab:letter-cost}
\centering\footnotesize\setlength{\tabcolsep}{2pt}
\begin{tabular*}{\columnwidth}{@{\extracolsep{\fill}}lcccl@{}}
\toprule
Circuit & $d=3$ & $d=4$ & Qubits & Record\\
\midrule
QURA (ordinary) &12&24&$O(d\log d)$& Two qudits\\
Square &10&17&$\Theta(d^2)$& Two Choi pairs\\
\midrule
QURA (clean) &14&27&$O(d\log d)$& Fixed\\
Rectangle &11&19&$\Theta(d^2)$& Fixed\\
\bottomrule
\end{tabular*}
\end{table}
\lead{Erasing a particular record}
For $d\ge3$ the minima differ by $d-2$ calls, yet the square circuit needs $2d-2$ calls to erase its two pairs. In general our records at level $N$ cost $dW-N$ calls to erase, where $W$ is the largest diagram width. Completing all diagrams to a common rectangle suffices, and the determinant exponent must be at least $W$~\cite{L-supp}. For qutrits both circuits recover at call ten. The rectangle resets at eleven and the square at fourteen [Fig.~\ref{fig:last}(c)].

\lead{Stopping one call early}
For $d\ge3$, how close can we get to exact recovery with $d^2$ calls? The deviation from Eq.~(\ref{terminal}) has a direct operational meaning. For $q_\lambda=\sum_\mu w_{\lambda\mu}>0$, let $\vartheta_\lambda$ be the angle between the unit vector $(\sqrt{w_{\lambda\mu}/q_\lambda})_\mu$ and the target $(\sqrt{D_\mu/(dD_\lambda)})_\mu$. If a parent is missing, pad the target to unit norm and the actual vector with zero.

\begin{letterresult}[Optimal inversion error]\label{letter:error}
For $d\ge2$ and $q\ge1$, the minimum worst-case half diamond distance to the inverse channel over deterministic fixed-order circuits with $q$ forward calls is
\begin{equation}
 \delta_q(d)=\min_{w\in\mathcal W_{q+1}(d)}
       \sum_\lambda q_\lambda\sin^2\vartheta_\lambda ,
 \label{eq:letter-angle}
\end{equation}
where $\mathcal W_{q+1}(d)$ is the set of reachable weights. For $d\ge3$, $c\,d^{-10}\le\delta_{d^2}(d)\le C\,d^{-2}$ for absolute $c,C>0$.
\end{letterresult}

Apply $U$ and then the inverter to half a Bell pair. A decoder that aligns the parent amplitudes restores the pair with probability $\cos^2\vartheta_\lambda$ in sector $\lambda$. Symmetry makes the residual channel a mixture of the identity and uniform nonidentity Weyl errors. The Bell test distinguishes these alternatives perfectly and hence attains the half diamond error. Conversely, averaging over $U$ and applying Cauchy--Schwarz bounds each sector's contribution to success by $q_\lambda\cos^2\vartheta_\lambda$ for any circuit~\cite{L-supp}.

Stopping the square circuit at $K$ gives weight $3/(2d^2)$ instead of $1/d^2$ at content $d$. Equation~(\ref{eq:letter-angle}) gives error $(\sqrt{3/2}-1)^2/d^2+O(d^{-4})$ for this prefix. Optimizing all nine qutrit calls reduces $0.00650$ to $0.00021446$ (rounded)~\cite{L-supp}.

The lower bound in Theorem~\ref{letter:error} uses a less sensitive test for rare marks far from the diagonal. Replace $a^3$ by $La^2/(L+a)$, $L=128d$. Its increment is $L$ times the mean increment minus a square. Near recovery, reaching the square diagram consumes almost the entire sum of squares, leaving too little to move the initial marks~\cite{L-supp}.

\lead{Reusing the record}
The square circuit ends with two Choi pairs. The next run needs only one of them to skip its first query. Thus $m$ inversions cost $m d^2+1$ calls for $d\ge3$, leaving $m+1$ pairs. One inversion that returns a borrowed pair with clean scratch costs $d^2+d-1$ calls~\cite{L-odake,L-supp}. For $\mathrm{SU}(3)$ Chen uses a different catalyst with three preparation calls and eight per inversion~\cite{L-cat}.

For $1000$ successive qutrit inversions, the optimal nine-call channel with fresh memory at each step gives half diamond error $0.191$ in $9000$ calls [Eq.~(\ref{eq:repeat-error}) in~\cite{L-supp}]. Reuse gives zero error in $9001$ calls without reset.

To control the echo $U^\dagger P U$, apply $U$ and its inverse on both branches and control only the known pulse $P$. Both branches leave the same record. Discarding it preserves control coherence because the record can distinguish devices without distinguishing branches. Reversing the order gives controlled $URU^\dagger$ for known $R$. Both use $d^2+2$ calls for $d\ge3$~\cite{L-supp}.

For $R=2\ket0\!\bra0-I$ this gives the reflection in amplitude amplification. With known $p>0$ and a known good subspace, $m$ reflections cost $m(d^2+1)+1$ calls by reuse. With $m=O(1/\sqrt p)$ this beats $\Theta(1/p)$ independent trials when $p=o(d^{-4})$.

\lead{Discussion}
The $d^2$ lower bound is tight only for qubits. In higher dimensions, saturating it would suppress the interference needed to recover the input. Our circuit uses one extra call, with the first and last interference steps contributing equally to Eq.~(\ref{budget}). The obstruction uses fixed causal order. Could a process without a fixed order invert a qutrit deterministically in nine calls?

Two circuits can produce the same perfect echo and leave very different records. Both qutrit circuits recover the data in ten calls. One leaves a conjugate Choi pair that a single call erases. The other leaves two forward pairs that take four calls to erase. For general $d$, the minimum cost of recovery with reset is $d^2+d-1$ calls.

\rightskip=8pt plus 1fil It remains open whether a single circuit can attain both minima in every dimension~\cite{L-supp}. For repeated inversion, each Choi pair we reuse saves a query, but each run adds a pair to memory. Can we sustain the same rate with fixed memory and no discards? For unitary transposition, one could start from the required memory overlaps and look for an analogue of the rank-one identity in Eq.~(\ref{rank}). We expect these methods to help design quantum algorithms and echo experiments with forward access alone and to clarify the role of memory in higher-order quantum operations.

\par\endgroup
\begingroup\rightskip=10pt plus 1fil\lead{Data and code availability}We supply code and rational certificates for the error bounds at $d=3,4$ upon request.
\lead{AI use}OpenAI Codex assisted with proof derivations and manuscript editing.
\par\endgroup

\clearpage
\onecolumngrid
\clearpage
\begin{center}
\large\bfseries Supplemental Material for\\
Exact Cost of Reversing an Unknown Unitary and Resetting the Memory
\end{center}
\setcounter{section}{0}
\setcounter{figure}{0}
\renewcommand{\thefigure}{S\arabic{figure}}
\renewcommand{\thesection}{\arabic{section}}
\renewcommand{\thesubsection}{\thesection.\arabic{subsection}}
\makeatletter
\renewcommand{\p@subsection}{}
\makeatother
\numberwithin{equation}{section}
\renewcommand{\section}[1]{\par\Needspace{5\baselineskip}\refstepcounter{section}\bigskip\noindent{\large\bfseries\thesection.\quad #1}\par\medskip}
\renewcommand{\subsection}[1]{\par\Needspace{4\baselineskip}\refstepcounter{subsection}\medskip\noindent{\bfseries\thesubsection.\quad #1}\par\smallskip}
\renewcommand{\paragraph}[1]{\par\smallskip\noindent\textit{#1}\quad}
\section{Model and statement of the result}\label{sec:main-results}
The proof of Theorem~\ref{letter:exact} has two parts. Section~\ref{sec:young-circuit} reduces arbitrary fixed-order circuits to a common set of transition rules. Sections~\ref{sec:bounds} and~\ref{sec:algorithms} use the rules to exclude shorter circuits and to construct optimal ones, respectively. The same reduction gives the error bounds in Theorem~\ref{letter:error}. Section~\ref{sec:bounds} also proves the distinguishability result of Theorem~\ref{letter:record}. Section~\ref{sec:representation-reset} determines the cost of erasing the record.
\begin{boxtheorem}[Exact costs of ordinary and clean inversion]\label{thm:optimal-inversion}
Fix $d\ge2$. A single circuit must implement the channel $\rho\mapsto U^\dagger\rho U$ exactly and deterministically on every input for every $U\in\U(d)$. It may interleave unconditional forward calls with known isometries in fixed causal order and use arbitrary finite memory. The minimum query counts are
\begin{equation}\label{eq:optimal-query-counts}
 Q_{\rm inv}(d)=
 \begin{cases}4,&d=2,\\d^2+1,&d\ge3,\end{cases}
 \qquad Q_{\rm clean}(d)=d^2+d-1 .
\end{equation}
$Q_{\rm inv}$ counts calls until the data are recovered. The remaining state may depend on $U$ but must be independent of the input. $Q_{\rm clean}$ counts the entire computation, including restoration of every auxiliary register and the environment to a fixed pure state up to phase.
\end{boxtheorem}

For $d\ge3$ a circuit that releases the data as early as possible needs at least $d-2$ further calls to reset. Whether these calls suffice depends on the state left in memory.

\begin{boxdefinition}[Oracle access and exact inversion]\label{def:model}
For $q\ge1$, a $q$-query circuit on a data register $G\simeq\C^d$ is an isometry
\begin{equation}\label{eq:query-model}
 A_U=W_q(U\otimes I_{M_q})\cdots W_1(U\otimes I_{M_1})W_0
 \colon G\longrightarrow G\otimes E .
\end{equation}
Each $W_j$ is a fixed isometry independent of $U$. $W_0$ initializes the ancillas. Call $j$ applies the same unknown $U\in\U(d)$ to the query register and acts trivially on the finite memory $M_j$. The output $E$ includes all environments. For $q=0$ take $A_U=W_0$.

The circuit is an \emph{exact inverter} if for every $U$ there exists a unit vector $\ket{\eta_U}_E$ such that, for all $\ket\psi_G$,
\begin{equation}\label{eq:inverter}
 A_U\ket\psi=U^\dagger\ket\psi\otimes\ket{\eta_U}.
\end{equation}
It is \emph{clean} if $\ket{\eta_U}=g(U)\ket{\eta_0}$ for a single fixed unit vector $\ket{\eta_0}$ and $|g(U)|=1$.
\end{boxdefinition}

We count every query, including preprocessing. Known gates are free. Parallel calls are included because operations on distinct query registers can be ordered without changing their action. Our reachability proof assumes fixed causal order. The model supplies neither controlled-$U$ nor $U^\dagger$~\cite{no-control,gavorova-topology}. By retaining measurement records in $E$, we include adaptive operations between the fixed query slots. Tensoring Eq.~\eqref{eq:inverter} with the identity preserves entanglement with any reference. Equivalently, the reduced channel on $G$ equals $\mathcal U^{-1}$, where $\mathcal U(\rho)=U\rho U^\dagger$. Indeed, a pure output on each basis state forces a product with the environment, and superpositions force the environment vectors to agree.

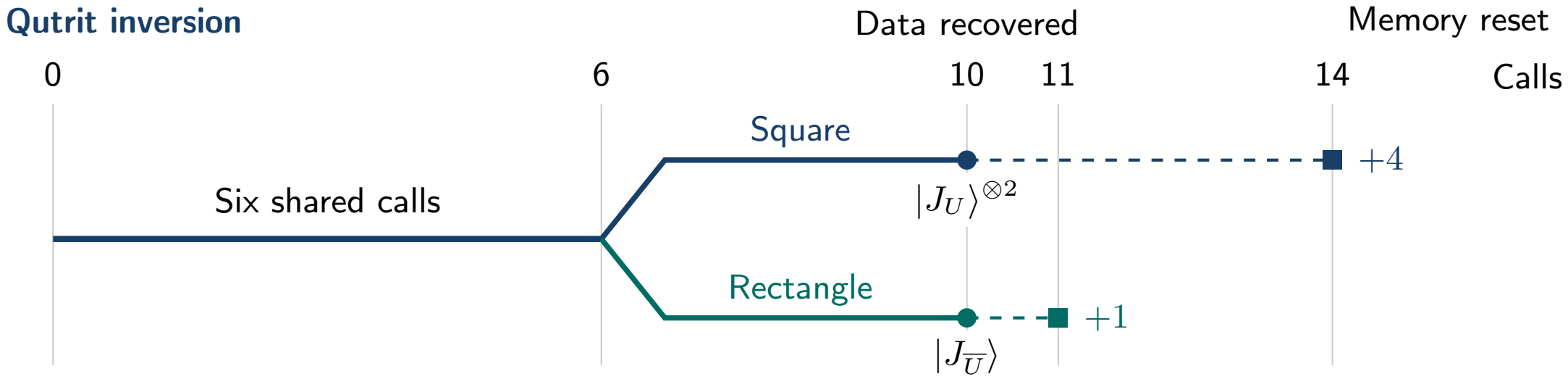
\begin{figure}[!htb]
\centering
\begin{tikzpicture}[font=\small\sffamily,>=Stealth,x=1cm,y=1cm]
\node[anchor=west,ink,font=\bfseries\sffamily] at (0,1.98){Qutrit inversion};
\node at (8.9,1.98){Data recovered};
\node at (13.3,1.98){Memory reset};
\foreach \n in {0,6,10,11,14}{
\pgfmathsetmacro{\p}{.55+.835*\n}
\draw[black!20] (\p,1.23)--(\p,-1.15);
\node at (\p,1.5){\n};}
\node at (14.02,1.49){Calls};
\draw[line width=1.6pt,ink] (.55,0)--(5.56,0);
\node at (3.06,.36){Six shared calls};
\foreach \y/\c/\n/\which/\r/\endx in {.72/ink/4/Square/{\ket{J_U}^{\otimes 2}}/12.24,-.72/teal/1/Rectangle/{\ket{J_{\overline U}}}/9.735}{
\draw[\c,line width=1.4pt] (5.56,0)--(6.14,\y)--(8.9,\y);
\node[above,\c] at (7.38,\y){\which};
\draw[thick,\c,dashed] (8.9,\y)--(\endx,\y);
\fill[\c] (8.9,\y) circle (2.5pt);
\fill[\c] (\endx,\y) ++(-2.5pt,-2.5pt) rectangle ++(5pt,5pt);
\node[anchor=west,\c] at (\endx+.12,\y){$+\n$};
\node[below,fill=white,inner sep=2pt] at (8.90,\y-.11){$\r$};}
\end{tikzpicture}
\caption{Both circuits recover $U^\dagger\ket\psi$ at call 10 (dots). The states shown below the dots retain different information about $U$. Resetting two forward Choi pairs takes four additional calls, whereas one call resets the conjugate pair (squares).}
\label{fig:two-clocks}
\end{figure}

\paragraph{The cost of resetting memory.}
Figure~\ref{fig:two-clocks} compares two qutrit circuits that both release the data after ten calls. Write $\ket{J_V}=(V\otimes I)\ket{\Phi_d}$, where $\ket{\Phi_d}=d^{-1/2}\sum_i\ket{i,i}$, and abbreviate $\ket{\Phi_d}$ to $\ket\Phi$. One circuit leaves $\ket{J_{\overline U}}$. A single call on the second half erases this record since $(\overline U\otimes U)\ket\Phi=\ket\Phi$. The other leaves $\ket{J_U}^{\otimes2}$ and takes four more calls to reset.
\paragraph{Relation to earlier methods.}
A sequential inversion circuit is a quantum comb with the same device in every slot~\cite{comb08,comb09,guide}. Grinko \emph{et al.}~\cite{grinko-combs} decompose symmetric processes into representation paths and report numerical qutrit optimizations through seven queries. In the inversion circuit we construct, a known rotation clears the path register coherently after each query. The last edge and a local Gram matrix suffice to update the encoding, even when the original circuit stores no representation labels. Theorem~\ref{norm:theorem} proves both directions. We extract weights from arbitrary circuits and compile feasible weights into gates (Fig.~\ref{fig:execute}).

\section{Exact inversion as a reachability problem}\label{sec:young-circuit}
Write the supplied input as $\ket\psi=U\ket\phi$. Each query adds a factor of $U$. To recover the input before the evolution, we must transfer all dependence on $U$ to memory. We therefore seek an encoding with the following fixed decoder.
\[
 U\ket\phi
 \xrightarrow{\;q\ \text{forward queries}\;}
 V_{q+1}(U)\ket\phi
 \xrightarrow{\;\text{fixed decoder}\;}
 \ket{\eta_U}\otimes\ket\phi .
\]

The reparametrization $\ket\psi=U\ket\phi$ simply ranges over all inputs and costs no call. Both minima are unchanged on $\mathrm{SU}(d)$. Write $U=zV$ with $V\in\mathrm{SU}(d)$. A fixed $q$-call circuit acquires $z^q$ while the inverse acquires $z^{-1}$. For ordinary inversion the memory vector absorbs $z^{q+1}$. For clean inversion only the global phase changes, $g(U)=z^{q+1}g(V)$, and the reset vector stays fixed. Choosing another root replaces $V$ by $\omega V$ with $\omega^d=1$ and $z$ by $z/\omega$. Since $g(\omega V)=\omega^{q+1}g(V)$, the phase on $U$ is well defined. No controlled inverse follows.

\subsection{Encoding the data and initializing the weights}\label{sec:marked-initialization}
For a qubit, querying a basis state gives only one column of $U$. To retain both columns with their labels, prepare a Bell pair $\ket{\Phi_2}_{RQ}=(\ket{11}+\ket{22})/\sqrt2$ and query $Q$. The queried register $Q$ and the supplied register $G$ now transform together under $U\otimes U$. For $\ket\phi=\alpha\ket1+\beta\ket2$, the component along the antisymmetric state $\ket{-}=(\ket{12}-\ket{21})/\sqrt2$ on $QG$ is
\[
 \frac{\det U}{2}(\beta\ket1-\alpha\ket2)_R\otimes\ket{-}_{QG}.
\]
On this branch, all dependence on $U$ has reduced to a phase. Both data amplitudes are in $R$, where the known map $\ket1\mapsto\ket2$, $\ket2\mapsto-\ket1$ recovers $\ket\phi$. The difficulty is that the branch has probability only $1/4$. The symmetric branch carries the remaining weight $3/4$, and $U\otimes U$ acts on it by a three-dimensional matrix. We keep the two branches in superposition so that later queries can change their weights.

In general dimension, the same idea leads us to group the amplitudes according to how $U$ acts on them. Let the level $n$ count the factors of $U$ in each amplitude, including the one in the supplied input. After $n-1$ queries the state is $V_n(U)\ket\phi$, and the final level is $N=q+1$. To pass from one level to the next, we seek known gates $W_n^{\rm in}$ and $W_n^{\rm out}$ that prepare the query register and change basis after the call, respectively, so that
\begin{equation}\label{eq:prl-query-invariant}
 W_n^{\rm out}(I\otimes U)W_n^{\rm in}V_n(U)=V_{n+1}(U).
\end{equation}
We may enlarge the memory to extend known isometries to unitaries. All conjugations and transposes refer to fixed bases.

In the qubit example, the symmetric and antisymmetric subspaces arise by decomposing $U^{\otimes 2}$ into its two irreducible summands. At level $n$, the irreducible representations occurring in $U^{\otimes n}$ are indexed by Young diagrams $\lambda$ with $n$ cells and at most $d$ rows. Each diagram is a left-justified array of cells whose row lengths decrease weakly from top to bottom. Appendix~\ref{app:representation-theory} illustrates the decomposition and the marking convention for three qutrits. Write $U_\lambda$ for the action on $\mathcal H_\lambda$ and $D_\lambda=\dim\mathcal H_\lambda$. The diagram identifies the action of $U$, but we also need to record how the data register was coupled to the representation.

Write $\mu\nearrow\lambda$ if adding one cell to $\mu$ gives $\lambda$. By the branching rule~\cite{grinko-combs}, $\mathcal H_\mu\otimes\mathbb C^d$ contains one copy of each such child $\mathcal H_\lambda$. Fix real Clebsch--Gordan isometries for these inclusions,
\[
 C_{\lambda\mu}\ket b=\sum_{m,i}(C_{\lambda\mu})_{mi,b}\ket m\ket i,
 \qquad (U_\mu\otimes U)C_{\lambda\mu}=C_{\lambda\mu}U_\lambda .
\]
Here $i$ is the data index, and column $b$ of $C_{\lambda\mu}$ expresses a basis vector of the child in the product basis. Different parents of the same child give different inclusions. Marking the cell $\lambda\setminus\mu$ identifies the parent and hence the inclusion. We call the pair $(\lambda,\mu)$ an edge and list the child first.

To see how the mark enters the encoding, return to the Bell pair. Both halves of the pair carry the same basis label $m$ in each summand. When we apply $C^\dagger$ to the queried half and the data, the other half retains $m$ as a reference. For input $\ket i$, the coefficient of $\ket m\ket b$ before the action of $U_\lambda$ is proportional to $(C_{\lambda\mu})_{mi,b}$, since $C$ is real. The representation $U_\lambda$ maps the column index $b$ to the output index $a$.

\Needspace{13\baselineskip}
\begin{boxdefinition}[Coherent encoding on marked diagrams]\label{def:encoding}
Fix a level $n\ge1$ and a probability distribution $w^{(n)}$ on edges $(\lambda,\mu)$ with $|\lambda|=n$ and $\mu\nearrow\lambda$. The edge isometry $E_{\lambda\mu}(U)\colon\C^d\to\overline{\mathcal H_\mu}\otimes\mathcal H_\lambda$ and the corresponding marked encoding $V_n(U)$ are
\begin{align}
 [E_{\lambda\mu}(U)]_{ma;i}
   &=\sqrt{\frac d{D_\lambda}}\sum_b(U_\lambda)_{ab}
                    (C_{\lambda\mu})_{mi,b},\label{eq:young-encoding}\\
 V_n(U)\ket\phi
   &=\sum_{\substack{\mu\nearrow\lambda\\|\lambda|=n}}\sqrt{w^{(n)}_{\lambda\mu}}\,
       \ket{\lambda,\mu}\,E_{\lambda\mu}(U)\ket\phi .
       \label{eq:algorithm-sector-state}
\end{align}
The labels $\ket{\lambda,\mu}$ are orthogonal. The weights specify squared amplitudes, independent of $U$ and $\phi$. No label is measured.
\end{boxdefinition}
At level one the parent is empty and $V_1(U)=U$ up to its fixed label.
For the weights to describe branch probabilities independently of the data, each edge map must be an isometry. Trace the projector $C_{\lambda\mu}C_{\lambda\mu}^\dagger$ over $\mathcal H_\mu$. The partial trace commutes with the defining representation and is therefore a scalar multiple of the identity. Since its trace is $D_\lambda$, it equals $(D_\lambda/d)I_d$. With the normalization in Eq.~\eqref{eq:young-encoding}, this gives $E_{\lambda\mu}(U)^\dagger E_{\lambda\mu}(U)=I_d$.

We can now compute the initial weights in any dimension. Apply $U$ to one half of a Bell pair and couple that half to the supplied $U\ket\phi$. The two children of $(1)$ are the symmetric diagram $(2)$ and the antisymmetric diagram $(1,1)$. The corresponding projectors have partial traces $(d+1)I_d/2$ and $(d-1)I_d/2$. Since the queried half of the Bell pair is maximally mixed, dividing by $d$ gives
\begin{equation}\label{eq:young-initial}
 w^{(2)}_{(2),(1)}=\frac{d+1}{2d},\qquad
 w^{(2)}_{(1,1),(1)}=\frac{d-1}{2d}.
\end{equation}
For $d=2$ we recover the probabilities $3/4$ and $1/4$ from the opening example. In both constructions the mark now occupies $(1,2)$ or $(2,1)$. We will track its position and its \emph{content} $c(\lambda/\mu)=j-i$, the column minus the row of the marked cell. The two initial contents are $+1$ and $-1$.

\subsection{How a forward query changes the weights}\label{sec:marked-transition}
On each edge $(\lambda,\mu)$, Eq.~\eqref{eq:young-encoding} fixes the dependence on $U$ and $\ket\phi$. To realize Eq.~\eqref{eq:prl-query-invariant}, we must determine which edges a query can reach and which incoming amplitudes interfere.

The reference register gives us a way to prepare the next query. Choose a child $\nu$ of $\mu$ and use the same Clebsch--Gordan coefficients as in the encoding, now with $m$ as the input and $(b,j)$ as the output. The resulting map
\[
 F_{\nu\mu}:\overline{\mathcal H_\mu}\longrightarrow
 \overline{\mathcal H_\nu}\otimes\mathbb C^d,\qquad
 [F_{\nu\mu}]_{bj,m}=\sqrt{\frac{D_\mu}{D_\nu}}\,(C_{\nu\mu})_{mj,b}
\]
leaves $b$ as the new reference and supplies $j$ as the query register. Tracing $C_{\nu\mu}C_{\nu\mu}^\dagger$ over the data gives $(D_\nu/D_\mu)I$ on the parent, so $F_{\nu\mu}$ is an isometry. For fixed $\nu$, the ranges for distinct parents are orthogonal by Schur's lemma (Appendix~\ref{app:decoder-construction}). Thus we can choose the child coherently and combine inputs from several parents without losing information.

After the call, the unknown action is $U_\lambda\otimes U$. The blocks $C_{\kappa\lambda}^\dagger$ decompose it into the actions $U_\kappa$. For the resulting branch to have the form $E_{\kappa\nu}(U)\ket\phi$, the new diagram $\kappa$ must also be a child of $\nu$. A transition from $(\lambda,\mu)$ to $(\kappa,\nu)$ therefore compares two orders of coupling the data and query registers,
\[
 \mu\nearrow\lambda\nearrow\kappa
 \qquad\text{and}\qquad
 \mu\nearrow\nu\nearrow\kappa .
\]
The old mark is $\lambda\setminus\mu$ and the new one is $\kappa\setminus\nu$. The two cases $\lambda\ne\nu$ and $\lambda=\nu$ have different consequences for the mark.

When $\lambda\ne\nu$, the common parent and child, if they exist, are uniquely determined by $\mu=\lambda\cap\nu$ and $\kappa=\lambda\cup\nu$. Since $\kappa\setminus\nu=\lambda\setminus\mu$, the mark stays in its original cell while the diagram grows. For example, if $\mu=(1)$, $\lambda=(2)$ and $\nu=(1,1)$, then $\kappa=(2,1)$. The query adds cell $(2,1)$ to $\lambda$ while the mark stays at $(1,2)$. The normalized transition has modulus one. We call it a \emph{scalar route} and correct its known phase on a register that records the route.

When $\nu=\lambda$, the new mark is the cell added by the query. Several parents of $\lambda$ can now contribute to the same output edge, so their amplitudes can interfere. Write $a_\mu=c(\lambda/\mu)$ for the removable contents and $b_\kappa=c(\kappa/\lambda)$ for the addable contents. The two coupling orders differ by exchanging the last two fundamental factors. To find the amplitude of staying on the same path, let $s_n=(n,n+1)$ and recall that $J_k=\sum_{i<k}(i,k)$ acts in Young's orthogonal basis by the content of cell $k$. Conjugating $J_n$ by $s_n$ replaces $n$ by $n+1$ in every summand. The missing term in $J_{n+1}$ is $s_n$ itself. Thus $J_{n+1}s_n=s_nJ_n+I$. On $\mu\nearrow\lambda\nearrow\kappa$ the diagonal entry gives
\[
 b_\kappa\langle s_n\rangle=a_\mu\langle s_n\rangle+1 .
\]
The query preparation contributes $\sqrt{D_\mu/D_\lambda}$, and replacing the input normalization in Eq.~\eqref{eq:young-encoding} by the output normalization contributes $\sqrt{D_\kappa/D_\lambda}$. Multiplying the two factors by $\langle s_n\rangle$ gives the \emph{conversion} matrix
\begin{equation}\label{eq:cauchy-transport}
 (T_\lambda)_{\kappa\mu}
    =\frac{\sqrt{D_\kappa D_\mu}}{D_\lambda(b_\kappa-a_\mu)},
 \qquad T_\lambda^T T_\lambda=I .
\end{equation}
Appendix~\ref{app:compiler} gives the contraction and proves the isometry identity.

A circuit can split the weight of an incoming edge among a conversion and several scalar routes. The weights alone do not specify the outcome of a conversion, since two amplitudes of the same magnitude can reinforce or cancel each other. To record which amplitudes interfere, we use an auxiliary register with orthogonal states labeled by a flag $e$. For fixed $(\lambda,\nu)$, let $x^{\lambda\nu}_{e,\mu}$ be the amplitude allocated from parent $\mu$ to flag $e$. Amplitudes assigned to the same flag interfere, whereas different flags contribute separate probabilities.

For fixed $(\lambda,\nu)$, define the Gram matrix $X^{(n)}_{\lambda\nu}=\sum_e x_e^{\lambda\nu}(x_e^{\lambda\nu})^\dagger$ on their common parents. Its diagonal records the probabilities assigned to the route. Its off-diagonal entries retain the relative phases that can affect the next query.

\begin{boxdefinition}[Feasible weights after one query]\label{def:transition}
For each pair $\lambda,\nu$ of $n$-cell diagrams with a common parent, index the columns of $\mathcal T_{\lambda\nu}$ by common parents and its rows by common children. For $\lambda=\nu$ use $T_\lambda$ from Eq.~\eqref{eq:cauchy-transport}. Otherwise the route is scalar. Absorb its known phase into the flag so that $\mathcal T_{\lambda\nu}=1$. Thus the transpose below is also the adjoint, even when the Gram matrices are complex. A transition $w^{(n)}\to w^{(n+1)}$ is \emph{feasible} if there are Hermitian matrices $X^{(n)}_{\lambda\nu}\succeq0$ on the common parents satisfying
\begin{align}
 w^{(n)}_{\lambda\mu}
 &=\sum_{\nu:\mu\nearrow\nu}(X^{(n)}_{\lambda\nu})_{\mu\mu},
 \label{eq:physical-allocation}\\
 w^{(n+1)}_{\kappa\nu}
 &=\sum_{\lambda:\lambda\nearrow\kappa}
 (\mathcal T_{\lambda\nu}X^{(n)}_{\lambda\nu}\mathcal T_{\lambda\nu}^T)_{\kappa\kappa}.
 \label{eq:physical-propagation}
\end{align}
For $N\ge2$, let $\mathcal W_N(d)$ be the set of level-$N$ distributions reachable from the Bell weights~\eqref{eq:young-initial} by $N-2$ feasible transitions.
\end{boxdefinition}

To implement a transition, factor each $X$ and use one flag for each vector in the factorization. Equation~\eqref{eq:physical-allocation} normalizes the input amplitudes. At the output the amplitudes are $A^{\kappa\nu}_{\lambda e}=(\mathcal T_{\lambda\nu}x^{\lambda\nu}_e)_\kappa$. Thus Eq.~\eqref{eq:physical-propagation} reads $w^{(n+1)}_{\kappa\nu}=\sum_{\lambda,e}|A^{\kappa\nu}_{\lambda e}|^2$. The sum over parents occurs inside each squared modulus.
To iterate this rule, we must return to the encoding of Eq.~\eqref{eq:algorithm-sector-state} with no record of the route. For a fixed output edge, all labels $(\lambda,e)$ multiply the same vector $E_{\kappa\nu}(U)\ket\phi$. A known rotation can therefore send the flag vector $\sum_{\lambda,e} A^{\kappa\nu}_{\lambda e}\ket{\lambda,e}$ to its norm times $\ket0$. This erases the labels coherently and leaves $V_{n+1}(U)\ket\phi$. Appendix~\ref{app:compiler} gives the gates explicitly.

The first interference step in the qutrit circuit illustrates what we gain by controlling the relative phases. Starting from Eq.~\eqref{eq:young-initial}, use one scalar route on each branch to reach $(2,1)$ without moving either mark. To reach $(3,2,1)$ we must add one cell in each of three rows, at contents $2,0,-2$. On the first of these three calls, the clean construction assigns both incoming amplitudes to the same flag. The mark then enters a superposition over the three possible new cells.

Order the parent contents as $(1,-1)$ and the child contents as $(2,0,-2)$. The middle row of the matrix in Eq.~\eqref{eq:cauchy-transport} is then $(-3\sqrt2,6)/8$. Since the input probabilities are fixed at $(2/3,1/3)$, we can adjust only the relative phase. For input $(\sqrt{2/3},e^{i\theta}/\sqrt3)^T$ the middle amplitude is $\sqrt3(e^{i\theta}-1)/4$. Take the middle weight $10/16$ required by the clean circuit. Then
\[
 \tfrac38(1-\cos\theta)=\tfrac58,\qquad \cos\theta=-\tfrac23.
\]
Choose opposite half-angles on the two inputs. Since $\tan^2(\theta/2)=5$, the full matrix and one solution are
\begin{equation}\label{eq:qutrit-column-amplitudes}
 T=\frac18\begin{pmatrix}3\sqrt5&\sqrt{10}\\-3\sqrt2&6\\-1&-3\sqrt2\end{pmatrix},
 \qquad
 \mathbf x=\begin{pmatrix}(1+i\sqrt5)/3\\(1-i\sqrt5)/(3\sqrt2)\end{pmatrix}.
\end{equation}
The three output probabilities are $(5,10,1)/16$. Keeping distinguishable parent flags would give $(25/48,3/8,5/48)$ instead. The shared flag therefore transfers exactly $1/4$ of the probability to the middle cell, with no change in the input weights or the number of queries. On each resulting branch of the coherent circuit, two scalar routes add the other two cells while preserving the mark. We call this growth from one staircase to the next a \emph{column}. Section~\ref{sec:clean-algorithm} uses this principle in every dimension.

\subsection{Which weights allow exact recovery?}\label{sec:marked-recovery}
For any fixed $U$, the identity $V_N(U)^\dagger V_N(U)=I_d$ already guarantees that we can undo the encoding if we know the device. A single decoder that works for every device must also preserve inner products between states produced by \emph{different} unitaries.

The qubit example in Section~\ref{sec:marked-initialization} shows why this distinction matters. Consider the two inputs $(U,\ket\phi)=(I,\ket1)$ and $(U',\ket{\phi'})=(V,\ket2)$ with $V=\tfrac1{\sqrt2}\bigl(\begin{smallmatrix}1&1\\-1&1\end{smallmatrix}\bigr)$. After the Bell query their overlap is $(\Tr V/2)\bra1 V\ket2=1/2$. The antisymmetric components are orthogonal, so the normalized symmetric components have overlap $(1/2)/(3/4)=2/3$. A fixed gate cannot take these two symmetric components to outputs with orthogonal data.

In general, a fixed gate can decode $V_N(U)\ket\phi$ as $\ket{\eta_U}\otimes\ket\phi$ for all $U,\phi$ exactly when
\begin{equation}\label{eq:prl-common-decoder}
 V_N(U)^\dagger V_N(U')=\alpha(U,U')I_d\qquad\text{for all }U,U'.
\end{equation}
Necessity follows because the overlap of two decoded states equals the overlap of their data multiplied by $\langle\eta_U|\eta_{U'}\rangle$. Conversely, fix a unit vector $\phi_0$ and take $\ket{\eta_U}=V_N(U)\ket{\phi_0}$. Under the displayed condition, these vectors have Gram matrix $\alpha$, and the map $V_N(U)\phi\mapsto\eta_U\otimes\phi$ is an isometry on the span of all encoded inputs. This is the Knill--Laflamme criterion for the family of encodings~\cite{knill-laflamme}.

For the marked encoding, this test fixes the relative probabilities of the marks in every occupied diagram. The total probability sets the amplitude of its normalized Choi state $\ket{J_{U_\lambda}}$, defined as in Section~\ref{sec:main-results} with $d$ replaced by $D_\lambda$. To apply the same test to circuits with no physical label register, consider any encoded isometry with a coefficient expansion
\begin{equation}\label{norm:expansion}
 L_n(U)=\sum_{\substack{\mu\nearrow\lambda\\|\lambda|=n}}\sqrt{D_\lambda D_\mu}\,
 B_{\lambda\mu} E_{\lambda\mu}(U),\qquad
 w^{(n)}_{\lambda\mu}=\|B_{\lambda\mu}\|_{\mathrm{HS}}^2 .
\end{equation}
Here $B_{\lambda\mu}$ maps the reference and representation registers into the workspace and is independent of $U$. For the marked encoding, $B_{\lambda\mu}$ is the isometry attaching the edge label times $\sqrt{w^{(n)}_{\lambda\mu}/(D_\lambda D_\mu)}$. Different coefficients in a general expansion may have overlapping ranges.

\Needspace{12\baselineskip}
\begin{qphighlight}
\begin{boxproposition}[Parent weights required by a common decoder]\label{prop:canonical-decoder}
Let $L_N(U)$ be an isometry with expansion~\eqref{norm:expansion}, and put $q_\lambda=\sum_{\mu\nearrow\lambda}w^{(N)}_{\lambda\mu}$. \emph{Necessity.} If one $U$-independent isometry recovers $\ket\phi$ from $L_N(U)\ket\phi$ for every $U$ and every input, then
\begin{equation}\label{eq:young-terminal}
 w^{(N)}_{\lambda\mu}=q_\lambda\,\frac{D_\mu}{dD_\lambda},
 \qquad q_\lambda=0\quad\text{if }\lambda_d=0.
\end{equation}
\emph{Sufficiency for the marked encoding.} If these conditions hold for $V_N(U)$, a single fixed isometry can return $\ket\phi$ and leave the program $\bigoplus_\lambda\sqrt{q_\lambda}\ket{J_{U_\lambda}}$.
\end{boxproposition}
\end{qphighlight}

\paragraph{What the decoder leaves free.}
The circuit designer may choose the total weight $q_\lambda$ of each full diagram. Once that choice is made, the decoder fixes every parent weight. In fact, the parent spaces must fill a space of dimension $dD_\lambda$, and their prescribed probabilities are exactly their shares of this dimension. The resulting change of basis separates the data from the program (Appendix~\ref{app:decoder-weight-proof}).

The distinction between decodability and reachability already arises for a qubit after two queries. At level three, only $(2,1)$ has the two rows required by Proposition~\ref{prop:canonical-decoder}. The second query cannot produce the weights this decoder requires. A conversion of mass $t$ at $(2)$ would send $8t/9$ to the forbidden diagram $(3)$ by Eq.~\eqref{eq:cauchy-transport}, so $t=0$. The entire symmetric weight $3/4$ must then follow a scalar route to $((2,1),(1,1))$, where Eq.~\eqref{eq:young-terminal} allows only $1/4$.

\subsection{Why the same rules apply to arbitrary circuits}\label{sec:normal}
We can extract weights directly from the amplitudes of any circuit, whether or not it stores diagrams. They are squared norms of coefficients in Eq.~\eqref{norm:expansion} and obey exactly the transition rules of the marked encoding.
\Needspace{16\baselineskip}
\begin{boxtheorem}[A reachability criterion for exact inversion]\label{norm:theorem}
Fix $d\ge2$, $q\ge1$ and $N=q+1$. Writing the input as $U\ket\phi$ accounts for one factor of $U$ without spending a query.

\emph{From circuits to weights.} Every fixed-order circuit with $q$ unconditional calls has an expansion~\eqref{norm:expansion} on this input whose weights belong to $\mathcal W_N(d)$.

\emph{From weights to circuits.} For each $w\in\mathcal W_N(d)$, known gates and $q$ calls prepare $V_N(U)\ket\phi$ with weights $w$ for every $U,\phi$.

\emph{Decision criterion.} Exact deterministic inversion of all $U\in\U(d)$ is possible with $q$ calls if and only if $\mathcal W_N(d)$ contains a distribution supported on $d$-row diagrams with conditional parent probabilities $D_\mu/(dD_\lambda)$.
\end{boxtheorem}

We can thus decide whether inversion is possible before choosing a memory dimension or a gate sequence. Factoring a feasible set of Gram matrices supplies the gates. Infeasibility rules out every fixed-order circuit in the model.

\paragraph{Proof idea.}
Change basis on the parent and query indices of each coefficient. Parseval's identity gives the input allocation. At the output, amplitudes from parents sharing a flag add coherently, while distinct previous diagrams give orthogonal columns. Taking norms yields the transition rule even for overlapping memory states. In particular, the first call gives the Bell weights whether or not the circuit prepares a Bell pair. Appendix~\ref{app:extraction} proves both directions.

\begin{table}[!htb]\centering\small
\caption{Notation for one step. The level includes the input factor in $U\ket\phi$.}\label{tab:notation}
\begin{tabular}{@{}ll@{}}\toprule
Symbol & Meaning \\ \midrule
$n, N$ & Level after $n-1$ queries and final level $N=q+1$\\
$\mu\nearrow\lambda$, $D_\lambda$ & Add one cell to $\mu$ to obtain $\lambda$ of representation dimension $D_\lambda$\\
$w_{\lambda\mu}^{(n)}$, $q_\lambda$ & Edge weight and total terminal weight of $\lambda$\\
$\nu,\kappa$ & Parent and diagram on the output edge $(\kappa,\nu)$\\
$X_{\lambda\nu}^{(n)}$, $x_e$ & Positive allocation matrix and its factors $X=\sum_e x_e x_e^\dagger$\\
$a_\mu,b_\kappa$ & Contents of a removable and an addable cell of $\lambda$\\
$T_\lambda$, $M_r$ & Conversion matrix and $r$th raw moment of the content\\ \bottomrule
\end{tabular}
\end{table}

\section{Why only qubits attain the quadratic bound}\label{sec:bounds}\label{sat:section}
Content identifies a diagonal of a diagram but cannot distinguish cells along it. At $q=d^2$, tracking the first three moments over successive queries constrains even motion along a diagonal. These constraints rule out equality in every dimension above two.

\subsection{A local identity for the moments}
For a feasible sequence of weights, sample an edge $(\lambda,\mu)$ at level $n$ with probability $w^{(n)}_{\lambda\mu}$. Write $M_r(n)$ for the $r$th moment of its content,
\[
 M_r(n)=\sum_{\lambda,\mu}w^{(n)}_{\lambda\mu}\,c(\lambda/\mu)^r.
\]
This is a statistic of the encoding. The circuit never measures the edge.
A scalar route keeps the marked cell fixed. For a conversion on $\lambda$, take one Gram factor $x$ and write $y=T_\lambda x$. On the input and output spaces let $\mathsf A$ and $\mathsf B$ be the diagonal matrices of removable and addable contents, respectively. Set $u_\mu=\sqrt{D_\mu/D_\lambda}$. If $\lambda$ has fewer than $d$ rows, append a formal parent of content $-d$. Set its amplitude to zero and choose its positive $u$ coordinate so that $\|u\|^2=d$. Lemma~\ref{lem:rank-one-transport} proves that the completed conversion $\widehat T$ is orthogonal and that
\begin{equation}\label{sat:moments}
 y=\widehat T x,\qquad
 \widehat T^T\mathsf B\widehat T=\mathsf A+uu^T=:H .
\end{equation}
Thus this vector contributes $\delta_r=x^\dagger(H^r-\mathsf A^r)x$ to the change of $M_r$. In particular, $\delta_1=|u^\dagger x|^2$. If it vanishes, $Hx=\mathsf A x$, so
\begin{equation}\label{eq:cubic}
 \delta_2=0,\qquad
 \delta_3=(\mathsf A x)^\dagger(H-\mathsf A)(\mathsf A x)
          =|u^\dagger\mathsf A x|^2.
\end{equation}

\begin{qphighlight}
\begin{boxlemma}[When the marked cell cannot move]\label{lem:odd}
Consider any sequence of feasible transitions whose initial marks have contents in $\{-1,1\}$. If $M_1$ returns to its initial value and $M_3$ returns to its own initial value, every conversion has zero weight at every step. Each occupied route preserves the cell itself, even when other cells share its diagonal.
\end{boxlemma}
\end{qphighlight}
\begin{proof}
The total change in $M_1$ is a sum of nonnegative terms $|u^\dagger x|^2$ and is zero. Thus $u^\dagger x=0$ for each conversion vector $x$. Applying Eq.~\eqref{eq:cubic} to $M_3$ now gives $u^\dagger\mathsf A x=0$ for every $x$. At the first nonzero conversion let $a_+$ and $a_-$ be the contributions $u_\mu x_\mu$ of the two contents, setting absent terms to zero. The two vanishing squares require
\[
 a_++a_-=0,\qquad a_+-a_-=0.
\]
A diagram has at most one removable cell of each content and $u_\mu>0$. Thus $x=0$, a contradiction. The remaining scalar routes preserve the cells.
\end{proof}

Content alone cannot distinguish $(1,2)$ from $(2,3)$, since both lie on the same diagonal. Under the lemma's hypotheses, even this displacement is forbidden. We will use this fact to compare the cells selected by the first query with those required just before decoding.

\subsection{What the decoder fixes}
At the terminal level $N=q+1$ let $Z$ denote the content of a random mark, conditional on an occupied diagram $\lambda$. Put $s_i=\lambda_i-i$. All rows are nonempty by Proposition~\ref{prop:canonical-decoder}. Substituting the decoder weights into the Weyl dimension formula gives
\begin{equation}\label{eq:terminal-parent-resolvent}
 1-d\,\mathbb E[(z-Z)^{-1}\mid\lambda]
 =\prod_{i=1}^d\left(1-\frac1{z-s_i}\right).
\end{equation}
Comparing the coefficients of $z^{-2}$ and $z^{-3}$ gives
\begin{align}
 d\,\mathbb E[Z\mid\lambda]
 &=\sum_i s_i-\binom d2=N-d^2,\label{eq:decoder-mean}\\
 d\,\mathbb E[Z^2\mid\lambda]
 &=\sum_i s_i^2-(d-1)\sum_i s_i+\binom d3.\label{sat:terminal-moment}
\end{align}
Indeed, at third order the pair terms contain $s_i+s_j$, so each $s_i$ occurs $d-1$ times. The mean depends only on size. The second moment distinguishes shapes.

\begin{boxproposition}[The excess query count is a sum of squares]\label{prop:quadratic-bound}\label{prop:canonical-query-budget}
Let $w^{(2)},\ldots,w^{(N)}$ be a feasible sequence from the Bell weights to an exact decoder in dimension $d$, with $N=q+1$. For each conversion, factor $X^{(n)}_{\lambda\lambda}=\sum_e x_{n,\lambda,e}x_{n,\lambda,e}^\dagger$ and put $(u_\lambda)_\mu=\sqrt{D_\mu/D_\lambda}$ on its physical parents. Then
\begin{equation}\label{sat:budget}
 q-d^2=d[M_1(N)-M_1(2)]
 =d\sum_{n=2}^{N-1}\sum_{\lambda,e}|u_\lambda^\dagger x_{n,\lambda,e}|^2 .
\end{equation}
Every exact inverter thus uses at least $d^2$ calls. Equality holds precisely when each $x_{n,\lambda,e}$ is orthogonal to $u_\lambda$. In that case $M_1(n)=1/d$ and $M_2(n)=1$ at every level $2\le n\le N$.
\end{boxproposition}
\begin{proof}
A fixed channel cannot invert all $U$, so $q\ge1$. Apply Theorem~\ref{norm:theorem}. The Bell distribution~\eqref{eq:young-initial} has mean $1/d$ and second moment one. Subtract its mean from Eq.~\eqref{eq:decoder-mean} divided by $d$ and telescope the local increments. At equality each first-moment increment vanishes, and Eq.~\eqref{eq:cubic} preserves the second moment.
\end{proof}

At the lower bound, each flag must cancel its own contribution to the mean. No later query can compensate for a failed cancellation. One additional query permits a total increase of $1/d$ in the mean, which is precisely the freedom used by the ordinary inverter in Section~\ref{unif:construction}.

\subsection{The last two calls at equality}
\begin{boxtheorem}[Only qubits attain the quadratic bound]\label{sat:strict}
For $d\ge2$, a deterministic fixed-order circuit can invert every $U\in\U(d)$ exactly with $d^2$ unconditional forward queries if and only if $d=2$. This remains true with arbitrary finite memory and no requirement to reset it.
\end{boxtheorem}

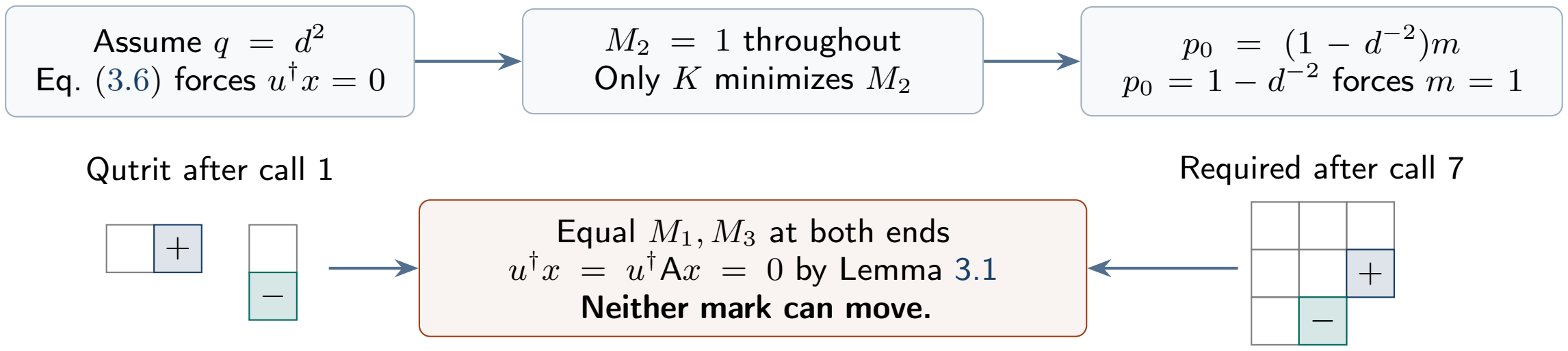
\begin{figure}[!htb]
\centering
\begin{tikzpicture}[x=1cm,y=1cm,font=\small\sffamily,>=Stealth,
 item/.style={draw=QPedge!55,fill=QPwash,rounded corners=3pt,inner sep=5pt,align=center},
 link/.style={->,draw=QPedge,thick}]
\node[item,text width=3.6cm] (a) at (2,0) {Assume $q=d^2$\\Eq.~\eqref{sat:budget} forces $u^\dagger x=0$};
\node[item,text width=4.1cm] (b) at (7.25,0) {$M_2=1$ throughout\\Only $K$ minimizes $M_2$};
\node[item,text width=4.3cm] (c) at (12.75,0) {$p_0=(1-d^{-2})m$\\$p_0=1-d^{-2}$ forces $m=1$};
\draw[link] (a)--(b);\draw[link] (b)--(c);
\begin{scope}[shift={(1.0,-1.58)},x=.46cm,y=-.46cm]
\draw[gray] (0,0) rectangle (1,1);
\filldraw[fill=QPblue!14,draw=QPblue] (1,0) rectangle (2,1);
\node at (1.5,.5) {$+$};
\draw[gray] (3,0) rectangle (4,1);
\filldraw[fill=QPgreen!16,draw=QPgreen] (3,1) rectangle (4,2);
\node at (3.5,1.5) {$-$};
\end{scope}
\node at (2.0,-1.05) {Qutrit after call 1};
\node at (12.75,-1.05) {Required after call 7};
\begin{scope}[shift={(12.07,-1.36)},x=.46cm,y=-.46cm]
\foreach \r/\n in {0/3,1/3,2/2}
 {\foreach \c in {1,...,\n} {\draw[gray] (\c-1,\r) rectangle ++(1,1);}}
\filldraw[fill=QPblue!14,draw=QPblue] (2,1) rectangle (3,2);
\node at (2.5,1.5) {$+$};
\filldraw[fill=QPgreen!16,draw=QPgreen] (1,2) rectangle (2,3);
\node at (1.5,2.5) {$-$};
\end{scope}
\node[item,fill=QPfocuswash,draw=QPfocus,text width=6.1cm] (d) at (7.25,-2)
 {Equal $M_1,M_3$ at both ends\\$u^\dagger x=u^\dagger\mathsf A x=0$ by Lemma~\ref{lem:odd}\\\textbf{Neither mark can move.}};
\draw[link] (3.15,-2)--(d.west);
\draw[link] (11.94,-2)--(d.east);
\end{tikzpicture}
\caption{Why nine qutrit queries fail. The top row forces all weight through $C=(3,3,2)$ at call seven. The two possible marks have the same probabilities as at call one ($+$ with $2/3$, $-$ with $1/3$) but must each move down a diagonal. Lemma~\ref{lem:odd} forbids either move.}
\label{fig:proof-framework}
\end{figure}

Figure~\ref{fig:proof-framework} illustrates the obstruction for a qutrit. After seven calls the two initial contents must have their original weights, but both marks would have to move along their diagonals. Allowing the apparatus to keep an arbitrary record of $U$ cannot resolve this conflict.

\begin{proof}
Suppose $q=d^2$. We first identify the only possible terminal diagram, then determine the weights two calls earlier.

\emph{The unique endpoint.}
At fixed $N$ the only shape-dependent term in Eq.~\eqref{sat:terminal-moment} is $\sum_i s_i^2$. This is minimized uniquely when the row lengths differ by at most one. Indeed, if the longest and shortest rows differ by at least two, move a cell from the last longest row $i$ to the first shortest row $j$. The result is a partition and the sum decreases by $2(s_i-s_j-1)>0$.
At $N=d^2+1$ the minimizing shape is therefore $K=(d+1,d^{d-1})$, where an exponent denotes repeated rows. Its two removable contents are $0,d$, so its conditional mean $1/d$ gives second moment one. Since $M_2(N)=1$, every occupied shape must attain this minimum.

\emph{The last call.}
No nonzero conversion can send its mass to one child at equality. Indeed $u^\dagger x=0$ implies $\mathsf B y=\widehat T\mathsf A x$ by Eq.~\eqref{sat:moments}. If $y$ is supported at content $b$, then $\mathsf A x=bx$, impossible for nonzero $x$ because the removable and addable contents are disjoint. Separate flags contribute nonnegative weights, so this reasoning applies to each flag.

Deleting the corner of content $d$ gives the square $A=(d^d)$, and deleting the corner of content zero gives $B=(d+1,d^{d-2},d-1)$. The mean $1/d$ assigns these parents probabilities $1/d^2$ and $1-1/d^2$, respectively.

The last call must end on $K$, so it uses only scalar routes. Such a route uses two distinct parents of $K$, one before and one after the call. Since $A$ and $B$ have the unique common parent $C=(d^{d-1},d-1)$, the only routes are
\[
 (A,C)\longrightarrow(K,B),\qquad (B,C)\longrightarrow(K,A).
\]
The first route preserves the corner of content zero, so $(A,C)$ must already have weight $1-1/d^2$ just before the last call.

\emph{The penultimate call.} A scalar route into $(A,C)$ would require a second parent of $A$. Since $C$ is its only parent, every contribution to $(A,C)$ must come from the conversion at $C$.

Let $m$ be the weight entering this conversion. Its input contents $+1,-1$ both square to one. Only $(A,C)$ and $(B,C)$ can carry output weight, with contents zero and $d$, respectively. Write $p_0,p_d$ for the contributions of this conversion alone to the two edges. Conservation of weight and of the second moment gives
\[
 p_0+p_d=m,\qquad d^2p_d=m .
\]
Hence $p_0=(1-1/d^2)m$. Since $p_0=1-1/d^2$, we obtain $m=1$. Thus \emph{all} weight at level $N-2=d^2-1$ lies on $C$. Its removable cells $(d-1,d)$ and $(d,d-1)$ have contents $+1,-1$. The mean $1/d$ fixes the weights of the corresponding parents $C_+=C-e_{d-1}$ and $C_-=C-e_d$,
\begin{equation}\label{sat:forced-prefix}
 w^{(N-2)}_{C,C_+}=\frac{d+1}{2d},\qquad
 w^{(N-2)}_{C,C_-}=\frac{d-1}{2d}.
\end{equation}

\emph{The intervening calls.}
At levels $2$ and $N-2$ the only contents are $\pm1$ with identical weights. Thus $M_1=M_3=1/d$ at both ends. Lemma~\ref{lem:odd} leaves only scalar routes, which preserve the actual cells. The cells $(1,2),(2,1)$ coincide with $(d-1,d),(d,d-1)$ only for $d=2$.

\emph{The qubit case.}
For $d=2$ the Bell query and one scalar step bring the weights to $C=(2,1)$. The parents $C_+,C_-$ have dimensions $1,3$ and weights $3/4,1/4$, respectively. To construct a circuit, allocate both weights to a single flag. Up to a common phase its input is $x=(\sqrt3,e^{i\theta})^T/2$. Equality forces $u^Tx=0$, or $\sqrt3(1+e^{i\theta})=0$, fixing the sign. Equation~\eqref{eq:cauchy-transport} now gives $T_Cx=(1/2,-\sqrt3/2)^T$ in child order $(3,1),(2,2)$. The last scalar routes give the decoder weights at $(3,2)$, attaining four calls~\cite{yoshida}.
\end{proof}

\subsection{The phase of a clean inverter}\label{sec:clean-inversion}

Exact recovery leaves the program free to depend on the oracle. Clean inversion confines that dependence to a phase. Counting the degree of that phase gives the additional queries required for reset.

\begin{boxproposition}[A clean circuit has a quantized phase exponent]\label{prop:clean-inversion}
Let $d\ge2$. If a fixed-order circuit inverts every $U\in\U(d)$ exactly with $q$ forward queries and returns all memory to a fixed pure state, the phase in Definition~\ref{def:model} satisfies $g(U)=c(\det U)^s$ for a fixed $|c|=1$ and a positive integer $s$. Thus $q+1=ds$. In particular,
\begin{equation}\label{eq:clean-inversion-bound}
 q\ge d^2+d-1 .
\end{equation}
\end{boxproposition}

\begin{proof}
On input $U\ket\phi$, a clean inverter returns $g(U)\ket\phi\ket{\eta_0}$. Taking the overlap with the fixed output for a fixed unit vector $\phi$ shows that $g$ is a homogeneous polynomial of degree $q+1$ and unit modulus. On $V(I-P+zP)$, for a rank-one projector $P$ and unitary $V$, this polynomial is a monomial in $z$. Otherwise the product of its highest and lowest coefficients (one conjugated) would give a nonzero Fourier coefficient of its squared modulus. The exponent equals the logarithmic derivative at $z=1$. It is continuous in $(V,P)$ and integer-valued, hence constant since the space of such pairs is connected. Applying this fact along an eigenbasis yields $g(U)=c(\det U)^s$ and $q+1=ds$.

Since $q\ge d^2$, the first allowed multiple of $d$ for $q+1$ is $d(d+1)$. Theorem~\ref{thm:uniform-inversion} attains this bound.
\end{proof}

Clean inversion therefore has a discrete constraint on its cost. After the first admissible count, the next possible count is $d$ calls later. This spacing is attainable because $d$ forward calls on the fully antisymmetric state multiply it by $\det U$ and leave its ray unchanged.

\begin{boxproposition}[Two tests on a common Bell input]\label{prop:record}
Let $A_U$ be a fixed-order isometry as in Eq.~\eqref{eq:query-model} with exactly $q$ forward calls and $d\nmid(q+1)$. Fix a pure reset state $\xi$ and a normalized Bell input. For some device the joint output is orthogonal to the ideal inverted Bell state tensored with $\xi$. Thus the worst-case joint half diamond error is one.

Let $\epsilon$ be the worst-case half diamond error on the data alone and $\sigma_U=\operatorname{Tr}_G[A_U(I/d)A_U^\dagger]$ the full memory, including every environment. Then for each unit vector $\xi$ and, separately, for each $U$,
\[
 \min_V\langle\xi|\sigma_V|\xi\rangle\le\epsilon,\qquad
 \max_V\tfrac12\|\sigma_U-\sigma_V\|_1\ge1-2\epsilon .
\]
\end{boxproposition}
\begin{proof}
Keep one half of $\ket\Phi$ as a reference. For device $V$ the ideal data and reference state is $\ket{\phi_V}=(V^\dagger\otimes I)\ket\Phi$. Reordering registers, decompose the actual output as
\[
 (A_V\otimes I)\ket\Phi=\ket{\phi_V}\ket{b_V}+\ket{r_V},
 \qquad (\bra{\phi_V}\otimes I)\ket{r_V}=0 .
\]
Here $b_V$ is unnormalized. The test projecting onto $\phi_V$ fails with probability at most $\epsilon$. Tracing out data and reference removes the cross terms, so $\sigma_V=\ket{b_V}\bra{b_V}+\tau_V$ with $\tau_V\succeq0$ and $\operatorname{Tr}\tau_V\le\epsilon$.

For fixed $\xi$ the joint overlap $f(V)=\langle\xi|b_V\rangle$ is continuous. Under $V\mapsto zV$ the ket of the actual output contributes $z^q$ and the ideal bra contributes $z$. A nowhere-zero $f$ would give a continuous circle-valued function $f/|f|$ of degree $q+1$ under this phase action, contrary to the homogeneous circle-map lemma of Gavorov\'a, Seidel, and Touati~\cite{gavorova-topology}. At a zero, the joint outputs are orthogonal and only $\tau_V$ contributes to the reset probability.

For $\epsilon<1/2$, take $\xi=b_U/\|b_U\|$. Testing this projector on memory succeeds with probability at least $1-\epsilon$ for $U$ and at most $\epsilon$ at a zero $V$. The difference bounds the trace distance from below. For $\epsilon\ge1/2$ the distance bound is automatic.
\end{proof}
With equal priors the pair can be distinguished with probability at least $1-\epsilon$ using the full memory. The pair and test can depend on the circuit. No guarantee follows for an accessible subset of memory.

\paragraph{Which assumptions force a record?}
The proof of Proposition~\ref{prop:record} uses only a continuous family of isometries with $A_{zU}=z^q A_U$ for $|z|=1$, a common environment and access to that entire environment in the joint test. Any implementation with these properties obeys the same obstruction. The argument alone does not imply the bound on data recovery, which uses the ordered query decomposition.

\paragraph{Exactly versus at most $q$ calls.}
Let $\Delta_q(d)$ be the infimum, over circuits using exactly $q$ calls, of the worst-case half diamond distance to inversion with a fixed pure reset of every auxiliary system. For $d\ge2$ and $q\ge d^2$,
\[
 \Delta_q(d)=
 \begin{cases}
 0 & d\mid(q+1),\\
 1 & d\nmid(q+1).
 \end{cases}
\]
The first admissible count in this range is $d^2+d-1$. The clean construction and antisymmetric padding above attain every subsequent admissible count. Proposition~\ref{prop:record} handles the other counts. For data alone one can spend any surplus calls on fresh registers. This proves the middle row of Fig.~\ref{fig:task}. For a budget of \emph{at most} $q$ calls one minimizes over shorter circuits too, so the joint optimum cannot increase with the budget.

\section{Two optimal inversion circuits}\label{sec:algorithms}
\begin{figure}[!htb]
\centering
\begin{tikzpicture}[font=\small\sffamily,>=Stealth,
 box/.style={draw=ink!70,rounded corners=2pt,align=center,minimum height=1.09cm,fill=ink!4,inner sep=3pt},
 wire/.style={->,draw=ink,thick}, gate/.style={box,fill=teal!5,draw=teal}]
\node[anchor=west,text=ink] at (0,1.02){\textbf{A\quad Design the known gates}\qquad Computed before querying $U$};
\node[box,text width=3.6cm] (goal) at (1.92,0) {Choose the final memory\\$\ket{J_U}^{\otimes2}$ or $\ket{J_{\overline U}}$};
\node[box,text width=5.2cm] (target) at (7.35,0) {Set the decoder weights\\$w_{\lambda\mu}=q_\lambda D_\mu/(d D_\lambda)$};
\node[box,text width=3.9cm] (schedule) at (13.02,0) {Find feasible transitions\\and factor $X=\sum_e x_e x_e^\dagger$};
\draw[wire](goal)--(target);\draw[wire](target)--(schedule);
\node[anchor=west,text=teal] at (0,-1.24){\textbf{B\quad Execute one step}\qquad Repeat for $n=2,\ldots,N-1$};
\node[gate,text width=3.4cm] (prep) at (4.13,-2.32){Prepare $Q$ and flags\\$W_n^{\rm in}$};
\node[box,text width=1.65cm,fill=ink,text=white] (query) at (7.47,-2.32){Apply $U$\\once on $Q$};
\node[gate,text width=3.7cm] (restore) at (10.95,-2.32){Recouple and clear flags\\$W_n^{\rm out}$};
\node (in) at (.91,-2.32){$V_n(U)\ket\phi$};
\node (out) at (14.34,-2.32){$V_{n+1}(U)\ket\phi$};
\draw[wire](in)--(prep);\draw[wire](prep)--(query);\draw[wire](query)--(restore);\draw[wire](restore)--(out);
\node[anchor=west,text=ink] at (0,-3.57){\textbf{C\quad Decode once}\qquad $V_N(U)\ket\phi\longmapsto\ket{\eta_U}\otimes\ket\phi$};
\node[align=center,fill=ink!5,text width=14.9cm,inner sep=5pt] at (7.59,-4.45)
{\textbf{Square}\quad $d^2+1$ calls to recover\qquad\quad\textbf{Rectangle}\quad $d^2+d-2$ to recover, one more to reset};
\end{tikzpicture}
\caption{Circuit design and execution for $d\ge3$. The first query prepares a Choi pair and a known coupling gives $V_2(U)\ket\phi$. Each subsequent query uses the factors from A to prepare the flags in B. A rotation conditioned on the output label clears those flags without measuring the data. The memory chosen in A remains after decoding in C.}
\label{fig:execute}
\end{figure}
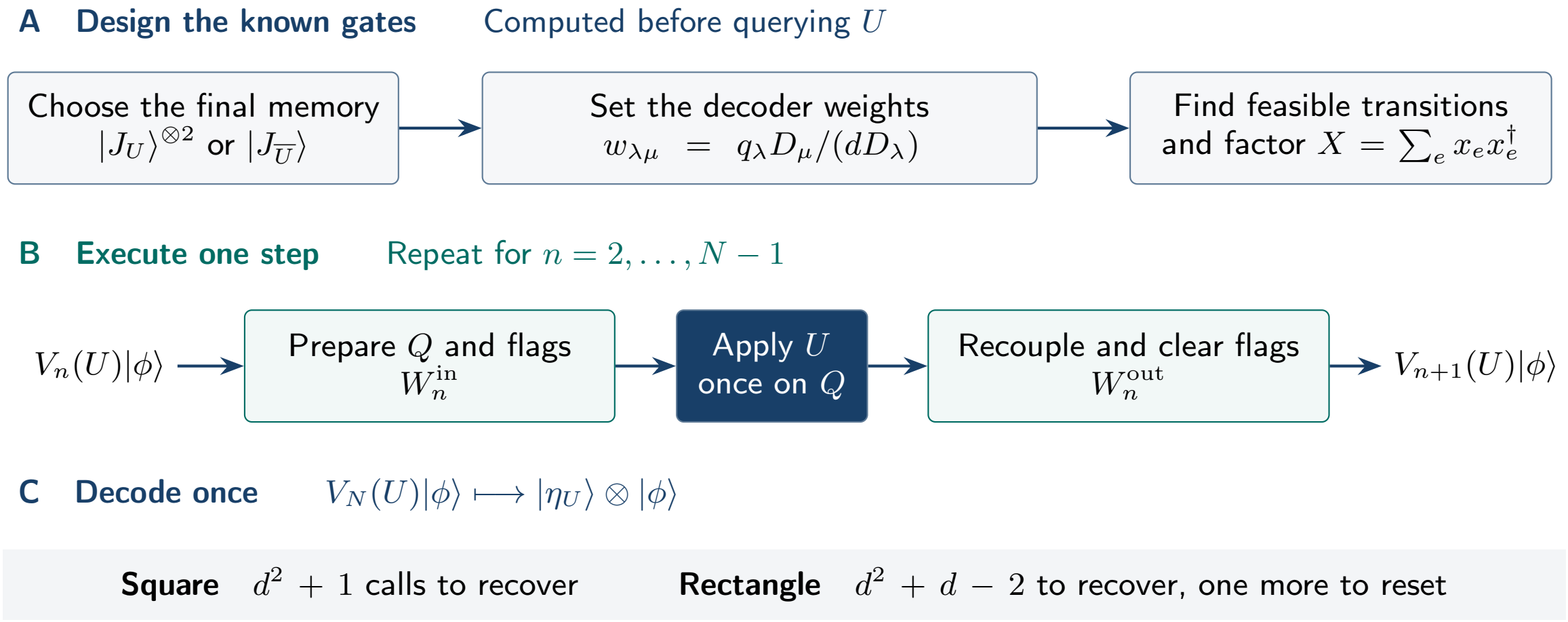

We design both circuits backwards from the desired memory state (Fig.~\ref{fig:execute}). This state specifies the terminal representations and their probabilities. Proposition~\ref{prop:canonical-decoder} then fixes the incoming edge weights. We construct a sequence of forward queries that reaches them from the Bell query.

\paragraph{What must be stored between calls?}
The circuit carries a coherent superposition of marked diagrams between calls. The gate $W_n^{\rm in}$ splits each occupied amplitude among allowed routes according to Eq.~\eqref{eq:young-known-isometry}. For a given output edge the query leaves a superposition of routes multiplying the same encoded vector. This factorization lets $W_n^{\rm out}$ clear the route register without access to the unknown state. The temporary flags can be reused immediately, whereas clearing the final record costs queries (Section~\ref{sec:representation-reset}).

\subsection{Ordinary inversion with two Choi states}\label{unif:construction}
For $d\ge3$ we seek a circuit that uses just one query more than the quadratic lower bound. With $d^2+1$ calls the terminal diagram has $d^2+2$ cells. A $d\times d$ square uses all but two and contributes only a determinant phase. We choose the two remaining cells to carry $U^{\otimes2}$, so that the decoder leaves two copies of $\ket{J_U}$. For $d=2$ the clean construction in Section~\ref{sec:clean-algorithm} recovers the data after four calls.

\begin{boxtheorem}[Optimal recovery leaving two forward Choi pairs]\label{unif:upper}
For each $d\ge3$, one fixed-order circuit uses $d^2+1$ unconditional forward calls and acts on arbitrary data as
\begin{equation}\label{unif:two-choi-output}
 \ket\psi\ket0\longmapsto
 (\det U)^d\,U^\dagger\ket\psi\otimes\ket{J_U}^{\otimes2}
\end{equation}
for every $U\in\U(d)$, with all other registers fixed. Either copy of $\ket{J_U}$ can seed the next run on the same device. The routing weights and the dimension-weighted Gram matrices specifying its known gates can be computed from $d$ by rational arithmetic.
\end{boxtheorem}

The two Choi pairs explain what the extra query accomplishes. At $d^2$ calls the circuit would have to decode on $K$ itself. With one more call it can use $K$ as an intermediate diagram and distribute its weight between the symmetric and antisymmetric parts of the two pairs.

\paragraph{The final two diagrams.}
Couple the output halves of $\ket{J_U}^{\otimes2}$ and apply the conjugate basis change to the reference halves. This gives a coherent superposition of the Choi states of $\operatorname{Sym}^2 U$ and $\bigwedge^2 U$. Their probabilities are the dimensions of the two subspaces divided by $d^2$,
\begin{equation}\label{unif:choi-weights}
 p_S=\frac{d+1}{2d},\qquad p_E=\frac{d-1}{2d}.
\end{equation}
Multiplication by $(\det U)^d$ adds a $d\times d$ square to both diagrams. The two resulting diagrams and their common parent are
\[
 S=(d+2,d^{d-1}),\qquad E=(d+1,d+1,d^{d-2}),\qquad K=(d+1,d^{d-1}),
\]
where exponents denote repeated rows. Since $D_K=d$ and $p_\lambda=D_\lambda/d^2$ for $\lambda=S,E$, Eq.~\eqref{eq:young-terminal} assigns weight $1/d^2$ to each of the edges $(S,K)$ and $(E,K)$.

The decoder would require weight $1/d^2$ at content $d$ on $K$, which Section~\ref{sat:section} excluded. Our first conversion raises the second moment from $1$ to $3/2$. Preserving that value until we reach $K$ fixes the weight we can supply instead.

\begin{boxlemma}[The state one query before ordinary recovery]\label{lem:square-prefix}
For $d\ge3$, a prefix of $d^2$ forward calls, including the Bell query, prepares $V_{d^2+1}(U)\ket\phi$ on input $U\ket\phi$. All weight lies on $K=(d+1,d^{d-1})$. The marks of contents $d$ and $0$ have probabilities $3/(2d^2)$ and $1-3/(2d^2)$, respectively. The dimension-weighted Gram matrices can be chosen rational.
\end{boxlemma}

The two target edges from $K$ need a total weight $2/d^2$. The mark at $d$ supplies exactly three quarters of this amount. The remaining quarter must come from content zero. This fixes the diagonal of the last conversion matrix before we choose its interference term.

\paragraph{How the square grows.}
Write $p_s$ for the total probability of marks of absolute content $s$. In our construction the first conversion feeds the closing step at $T_3=(3,2,1)$. There the dimension-weighted amplitudes in ratio $1,-2,1$ require $9p_0=15p_2$. Thus $p_2=3/8$ and $M_2=4p_2=3/2$. We keep this value as we grow the square. After closing side $M$, the inner marks have contents $\pm1$ and the outer marks $\pm M$. If $m_M$ is the total weight on the outer pair, then
\[
 1-m_M+M^2m_M=3/2,\qquad m_M=\frac{1}{2(M^2-1)}.
\]
To pass to the next side, move the outer marks inward along the new row and column. At each meeting with the inner pair, choose the phases so that their contributions to the change in mean cancel. The closing conversion uses the diagram $T_M=(M^{M-2},M-1,M-2)$. At every side the three weighted amplitudes at $2,0,-2$ have the same ratio $1,-2,1$ and hence sum to zero.

At side $d$ only the contents $0,d$ remain after collection. Thus $d^2w(d)=3/2$. For $d=3,4$ the resulting weights at $d$ are $1/6$ and $3/32$, respectively. One last query splits the interfering part equally as in Fig.~\ref{fig:last}. Appendix~\ref{app:ordinary-growth} proves that the intermediate weights are nonnegative and gives the phases and routes.

\begin{proof}[Proof of Theorem~\ref{unif:upper}]
Use Lemma~\ref{lem:square-prefix}. The mark at $d$ ceases to be removable in both $S$ and $E$, so it must enter the conversion. Choose the off-diagonal entry to equalize the two output weights. In parent order $(d,0)$ and child order $(S,E)$ the matrices are
\[
 T_K=\frac1{\sqrt{2d}}\begin{pmatrix}\sqrt{d+1}&\sqrt{d-1}\\
       -\sqrt{d-1}&\sqrt{d+1}\end{pmatrix},
 \qquad
 X_K=\frac1{2d^2}\begin{pmatrix}3&-1/\sqrt{d^2-1}\\
                         -1/\sqrt{d^2-1}&1\end{pmatrix}.
\]
Direct multiplication gives $\diag(T_KX_KT_K^T)=(1,1)/d^2$, and $4d^4\det X_K=3-1/(d^2-1)>0$. In the same query send the remaining weight at zero along scalar routes to $S,E$ in amounts $p_S-1/d^2,p_E-1/d^2$. For $d\ge3$ the cell $(d,d)$ remains removable in each child and supplies its only other parent edge. Both decoder distributions are now complete. Applying Eq.~\eqref{eq:young-exact-output} and undoing the symmetric--antisymmetric basis change gives Eq.~\eqref{unif:two-choi-output} after $d^2+1$ calls.
\end{proof}
\paragraph{What the final query corrects.}
On $K$ the desired probabilities are $(1/d^2,1-1/d^2)$, while Lemma~\ref{lem:square-prefix} supplies $(3/(2d^2),1-3/(2d^2))$. Appendix~\ref{app:early} proves that the reciprocal decoder is already optimal for this encoding. To improve on it at the same query count, one must change the earlier gates. The last query changes the available sectors so that the two conditional distributions can both be realized exactly.

\subsection{Clean inversion with one interference step per column}\label{sec:clean-algorithm}

The two forward Choi states are expensive to erase. For clean inversion we choose a single conjugate pair $\ket{J_{\overline U}}$, which one forward call resets. To attain the clean bound we must therefore produce this pair and release the data one call before that bound.

\begin{boxtheorem}[A conjugate Choi pair permits reset in one call]\label{thm:uniform-inversion}
For each $d\ge2$ there is a fixed-order circuit $C_d(U)$ using $d^2+d-2$ unconditional forward calls to $U$ such that
\begin{equation}\label{eq:inversion-output}
 C_d(U)\ket0_A\ket\psi_G
 = (\det U)^{d+1}\ket{J_{\overline U}}_{A_1A_2}
     \otimes\ket0_{A'}\otimes U^\dagger\ket\psi_G
\end{equation}
for all $U\in\U(d)$ and all inputs on $G$. Here $A=A_1A_2A'$ is the auxiliary register. The data are already recovered. One call on $A_2$ sends $\ket{J_{\overline U}}$ to $\ket\Phi$ because $(\overline U\otimes U)\ket\Phi=\ket\Phi$. Undoing the known Bell preparation gives clean inversion in
\begin{equation}\label{eq:uniform-inversion-bound}
 Q_{\rm clean}(d)=d^2+d-1
\end{equation}
queries.
\end{boxtheorem}

The circuit separates recovery from reset by exactly one query in every dimension. For qubits and qutrits it also releases the data as early as possible. For $d\ge4$ it releases them $d-3$ calls later than the ordinary optimum. This delay motivates the joint optimization in Section~\ref{sec:representation-reset}.

\paragraph{Complementary paths.}
The conjugate representation has highest weight $(0,\ldots,0,-1)$. Twisting by $(\det U)^m$ gives $(m,\ldots,m,m-1)$, the complement of a single cell in a $d$-row rectangle of width $m$. Since this diagram has $dm-1$ cells, decoding takes $dm-2$ queries, followed by one for reset. The quadratic lower bound on inversion requires $dm-2\ge d^2$, so we choose the smallest admissible width $m=d+1$. For this choice the rectangle also determines the second half of the circuit.

Let $2L=d(d+1)$ be the area of the rectangle. Write $\lambda^c$ for the complement rotated through $180^\circ$, so $\lambda_i^c=d+1-\lambda_{d+1-i}$. Complementation reverses inclusion. An edge $(\lambda,\mu)$ at level $n$ becomes $(\mu^c,\lambda^c)$ at level $2L+1-n$, since $|\mu|=n-1$. In particular, the initial Bell edges $(\tau,(1))$ at level $2$ become the terminal edges $(\Lambda,\tau^c)$ at level $2L-1$. Their probabilities already agree with those required by the decoder,
\[
 \Lambda=(1)^c=((d+1)^{d-1},d),\qquad
 \frac{D_\tau}{d^2}=\frac{D_{\tau^c}}{dD_\Lambda}
 \quad(\tau=(2),(1,1)).
\]
Here $D_{\lambda^c}=D_\lambda$ and $D_\Lambda=d$.

Reversing the order of the complemented steps gives a sequence of forward queries. Scalar routes preserve the rotated mark. A conversion with contents $a\to b$ becomes $1-b\to1-a$, so its Cauchy denominator remains $b-a$ and its dimension factors exchange places. Write $S$ for the rows inside the rectangle and $O$ for the omitted rows. The reflected query acts by $S^T$ on the retained labels. For each occupied amplitude vector $x$, the requirement of zero probability outside the rectangle gives $Ox=0$. Hence
\[
 S^T(Sx)=(I-O^TO)x=x.
\]
The recovered component already has the full norm, so the reflected query cannot leak outside the rectangle either. This reverses a change of amplitudes with another forward use of $U$ (Proposition~\ref{prop:rectangle-reflection}).

\paragraph{The central query.}
A prefix ending at level $L$ has a reversed complement starting at level $L+1$. To join them in one conversion, choose a diagram that equals its own complement. It suffices to take a staircase, since its opposite row lengths $d+1-i$ and $i$ sum to $d+1$. Thus $\sigma=\sigma_d=(d,d-1,\ldots,1)$ has $L$ cells and $\sigma^c=\sigma$. For the two halves to match, each parent $\mu_i=\sigma-e_i$ obtained by removing the last cell of row $i$ must have the same weight as its complementary child,
\begin{equation}\label{eq:rectangle-central-match}
 w^{(L+1)}_{\mu_i^c,\sigma}=w^{(L)}_{\sigma,\mu_i}
 \qquad(1\le i\le d).
\end{equation}
Equality of these probabilities suffices, since a known diagonal gate can set the phases on the outgoing edges. Label each input and its complementary output by the same $i$. Their contents are $c_i=d+1-2i$ and $1-c_i$, respectively. With $\rho_i=D_{\mu_i}/D_\sigma$, Eq.~\eqref{eq:cauchy-transport} gives
\begin{equation}\label{eq:staircase-involution}
 (\mathsf T_d)_{ij}=\frac{\sqrt{\rho_i\rho_j}}{1-c_i-c_j},
 \qquad \mathsf T_d^T=\mathsf T_d,\qquad \mathsf T_d^2=I.
\end{equation}

A real symmetric orthogonal matrix has eigenvalues in $\{1,-1\}$. Preparing one of its eigenvectors ensures that the output weights agree with the input weights. We choose a vector whose squared entries follow the same binomial rule as the initial Bell weights.

\begin{boxproposition}[Binomial weights at the central query]\label{prop:staircase-center}
For $d\ge2$, index the parents of the staircase $(d,d-1,\ldots,1)$ by the row $i$ of the removed cell, of content $c_i=d+1-2i$. The vector $v$ defined by
\begin{equation}\label{eq:overview-binomial}
 w_d(c_i)=\frac{\binom{2d-1}{2i-1}}{2^{2d-2}},\qquad
 v_i=(-1)^{i-1}\sqrt{w_d(c_i)}
\end{equation}
has unit norm and satisfies $\mathsf T_d v=(-1)^{d-1}v$. Thus with these relative signs, one query sends the full amplitude vector to itself up to a global sign in the complementary ordering. Each child receives the weight of its complementary parent.
\end{boxproposition}

Only a prefix now needs to be designed. Once it prepares $w_d$, a known phase gate supplies the signs of $v$, the central query preserves the weights, and complementation supplies the rest of the circuit. The alternating signs arise as residues of $1/\prod_i(z-c_i)$ (Appendix~\ref{sec:rectangle-reflection}).

\paragraph{Preparing the distribution one column at a time.}
The central query specifies a target distribution on the staircase with $d$ rows. To find distributions on smaller staircases, keep $d$ fixed and write $b(c)=\binom{2d-1}{d-c}$. At the center $d-c_i=2i-1$, so the weights are proportional to $b(c_i)$. At the other end, $b(1)/b(-1)=(d+1)/(d-1)$ is exactly the Bell ratio. This suggests using the same function on every intermediate staircase $\sigma_k=(k,k-1,\ldots,1)$. Its removable contents form the window $\mathcal C_k=\{k-1,k-3,\ldots,1-k\}$. For $2\le k\le d$ we therefore choose
\begin{equation}\label{win:weights}
 w_k(c)=\frac{\binom{2d-1}{d-c}}{\displaystyle\sum_{a\in\mathcal C_k}\binom{2d-1}{d-a}} .
\end{equation}
At $k=d$ this is Eq.~\eqref{eq:overview-binomial}. At $k=2$ the weights
at $\pm1$ are $(d\pm1)/(2d)$, prepared by Bell initialization and one
scalar step to $(2,1)$. Each subsequent \emph{column} takes
$\sigma_{k-1}$ to $\sigma_k$ by adding one cell in each of the first $k$ rows.

Fix $3\le k\le d$ and write $\lambda=\sigma_{k-1}$. The contents of the cells we can add to $\lambda$ are precisely the removable contents of $\sigma_k$. The first call can therefore select the final mark, provided we choose the phases of the incoming amplitudes so that this one conversion gives all the required probabilities.

For this calculation let $m=k-1$ denote the number of input marks. The parent contents $\mathcal O=\mathcal C_{k-1}$ and child contents $\mathcal E=\mathcal C_k$ interlace and together fill $-m,\ldots,m$. Denote the corresponding parents by $\mu_a$ and children by $\kappa_b$.

\Needspace{12\baselineskip}
\begin{qphighlight}
\begin{boxlemma}[Adding a staircase column in $k$ calls]\label{win:phase-lemma}
Fix $3\le k\le d$. Starting at the staircase $\sigma_{k-1}$ with weights $w_{k-1}$ of Eq.~\eqref{win:weights}, the first query uses a single coherent conversion with phases depending only on $d,k$ to produce the distribution $w_k$ on the new marks. Another $k-1$ forward queries complete $\sigma_k$ by scalar routes that preserve each mark. The total cost is $k$ queries.
\end{boxlemma}
\end{qphighlight}

Thus only $d-2$ conversions are needed to grow the entire staircase from $\sigma_2$ to $\sigma_d$. The remaining calls in these columns add cells without changing the chosen mark.

\paragraph{How to choose the phases.}
Both ends of the conversion are determined by one polynomial. With $A(z)=\prod_{a\in\mathcal O}(z-a)$, the weighted input amplitudes are the residues of $h(z)/A(z)$ at the old contents. Evaluating that same function at the new contents gives the outputs after dimension normalization. Thus both sets of probabilities prescribe values of $F(t)=|h(t)|^2$ on interlacing nodes. The binomial weights make the interpolant positive on the entire real line. Taking one root from each conjugate pair supplies $h$ and therefore all the phases. Appendix~\ref{app:window-phases} proves positivity and gives the normalization.

For $d=4$ the first column takes weights $(5,3)/8$ at contents $(1,-1)$ to $(3,5,1)/9$ at $(2,0,-2)$. One choice is $h(z)=(\sqrt7\,z-i\sqrt{20})/\sqrt{3240}$. The remaining two queries simply add the other two cells (Fig.~\ref{fig:algorithm-framework}).


\begin{figure}[!htbp]
\centering
\newcommand{\windowdiagram}[3]{%
 \begin{tikzpicture}[x=.315cm,y=-.315cm,baseline=(current bounding box.center)]
  \foreach \r/\len in {#1}{
    \foreach \c in {1,...,\len}{
      \draw[gray!75,line width=.35pt] ({\c-1},{\r-1}) rectangle ++(1,1);}}
  \filldraw[fill=teal,draw=teal,line width=.65pt]
    ({#3-1},{#2-1}) rectangle ++(1,1);
 \end{tikzpicture}}
\renewcommand{\arraystretch}{1.25}\begin{tabular}{@{}c@{\qquad}c@{\qquad}c@{\qquad}c@{\qquad}c@{}}
\toprule
Row extended first & Weight & After step 1 & After step 2 & After step 3 \\
\midrule
$1$ & $1/3$ & \windowdiagram{1/3,2/1}{1}{3} & \windowdiagram{1/3,2/2}{1}{3} & \windowdiagram{1/3,2/2,3/1}{1}{3} \\[2pt]
$2$ & $5/9$ & \windowdiagram{1/2,2/2}{2}{2} & \windowdiagram{1/3,2/2}{2}{2} & \windowdiagram{1/3,2/2,3/1}{2}{2} \\[2pt]
$3$ & $1/9$ & \windowdiagram{1/2,2/1,3/1}{3}{1} & \windowdiagram{1/3,2/1,3/1}{3}{1} & \windowdiagram{1/3,2/2,3/1}{3}{1} \\
\bottomrule
\end{tabular}
\caption{Three queries extend $(2,1)$ to $(3,2,1)$ for $d=4$. The first distributes the mark (solid cell) coherently among three positions. The next two add the missing cells without moving the mark. The final shapes coincide, but the three couplings remain distinct.}
\Description{Each row follows one branch through three successive queries. The occupied mark stays in row one, two, or three on its respective branch.}
\label{fig:algorithm-framework}
\end{figure}









\begin{proof}[Proof of Theorem~\ref{thm:uniform-inversion}]
Every diagram of the prefix lies inside $\sigma_d$, since each transition adds a single cell and the prefix ends at $\sigma_d$. Apply the signs of Eq.~\eqref{eq:overview-binomial} and make the central query. Proposition~\ref{prop:staircase-center} allows us
to follow the reversed complement of the prefix back to $\Lambda$.
Its parent weights are the required $D_\tau/d^2$. Since
$U_\Lambda\simeq(\det U)^{d+1}\overline U$, the program in the common
decoder~\eqref{eq:young-exact-output} is
\begin{equation}\label{eq:rectangle-program-output}
 \ket{J_{U_\Lambda}}\simeq(\det U)^{d+1}(\overline U\otimes I)\ket\Phi .
\end{equation}
This gives Eq.~\eqref{eq:inversion-output}. After Bell initialization the prefix takes $s_d=1+\sum_{k=3}^d k=L-2$ calls, including the scalar step to $\sigma_2$. Adding the calls for initialization, the prefix, the central query and the reversed complement gives
\begin{equation}\label{eq:sm-rectangle-query-count}
 1+s_d+1+s_d=d^2+d-2 .
\end{equation}
Of these, $2(d-2)+1=2d-3$ are interference steps, one per column in each direction and one at the center. For $d=2$ the column sum is empty and $s_2=1$. One additional call returns the pair to $\ket\Phi$, attaining the lower bound of Proposition~\ref{prop:clean-inversion}.
\end{proof}

\begin{proof}[Proof of Theorem~\ref{thm:optimal-inversion}]
Proposition~\ref{prop:quadratic-bound} and Theorem~\ref{sat:strict} give the ordinary lower bound, attained by Theorem~\ref{sat:strict} for qubits and Theorem~\ref{unif:upper} otherwise. Theorem~\ref{thm:uniform-inversion} attains the clean bound of Proposition~\ref{prop:clean-inversion}.
\end{proof}
\section{Releasing the data and resetting the memory}\label{sec:representation-reset}

The qutrit circuits in Fig.~\ref{fig:two-clocks} use the same first six queries and both release the data after ten (Appendix~\ref{app:shared}). Resetting the memory takes four calls in one circuit and only one in the other. The difference comes from the representations of the device that remain in memory.

\begin{boxdefinition}[Reset without access to the recovered data]\label{def:reset}
For a family of pure memory states $\{\ket{\eta_U}\}_{U\in\U(d)}$, let $r_{\rm reset}(\eta)$ be the least $r\ge0$ for which an $r$-query circuit $B_U$ and a fixed unit vector $\ket\xi$ satisfy
\[
 B_U\ket{\eta_U}=e^{i\theta(U)}\ket\xi\qquad\text{for all }U\in\U(d).
\]
$B_U$ uses only the supplied memory, fresh ancillas and unconditional forward calls. The fixed output includes all scratch registers and environments. Set $r_{\rm reset}(\eta)=\infty$ if no such circuit exists.
\end{boxdefinition}

\subsection{The width of a program}
The decoder in Eq.~\eqref{eq:young-exact-output} leaves a superposition of normalized Choi states on orthogonal labels,
\begin{equation}\label{eq:representation-program}
 \ket{p_U}=\bigoplus_{\lambda}\sqrt{q_\lambda}\ket{p_U^\lambda},
 \qquad \ket{p_U^\lambda}=\ket{J_{U_\lambda}}
 =(U_\lambda\otimes I)\ket{\Phi_{D_\lambda}}.
\end{equation}
The representation on each branch has degree $N=q+1$. The reset must eliminate the dependence on $U$ without leaving relative phases between branches.
\Needspace{12\baselineskip}
\begin{qphighlight}
\begin{boxproposition}[Exact reset cost of a coherent Choi program]\label{prop:representation-reset}
Consider the program $\ket{p_U}$ of Eq.~\eqref{eq:representation-program}, with orthogonal branch labels, fixed known probabilities $q_\lambda$ and the same polynomial degree $N$ on every branch. Let $W=\max_{q_\lambda>0}\lambda_1$ be the largest first-row length. Then
\begin{equation}\label{eq:representation-reset-cost}
 r_{\rm reset}(p)=dW-N .
\end{equation}
For a general normalized memory vector $\eta_U$ whose entries are homogeneous degree-$N$ polynomials in $U$, let $W$ be the largest first-row length in its irreducible support. Then $r_{\rm reset}(\eta)\ge dW-N$. The equality above concerns the Choi program.
\end{boxproposition}
\end{qphighlight}

\paragraph{Why a small component can determine the entire cost.}
At fixed degree, even a branch of arbitrarily small positive weight raises the reset cost by $d$ calls if it increases the maximum width by one. Exact reset must work coherently on the entire support.
To erase the program, complete every diagram to the same $d\times W$ rectangle. The remaining representation on each branch is the common scalar $(\det U)^W$. Conversely, even a reset mixing all labels must have a determinant phase. If the phase is proportional to $(\det U)^s$, conjugating a supported representation and multiplying by this phase gives last highest-weight entry $s-\lambda_1$. Polynomiality requires $s\ge\lambda_1$ on every branch. Appendix~\ref{app:reset} gives the argument.

If an ordinary inverter recovers data in $q$ calls and its program can be reset in a further $r$ calls, their composition is clean. Consequently
\begin{equation}\label{eq:prl-reset-tradeoff}
 q+r\ge d^2+d-1.
\end{equation}

For the canonical decoder $N=q+1$, so $q+r_{\rm reset}(p)=dW-1$. The two forward Choi pairs have $W=d+2$ and require $2d-2$ further calls. The single conjugate pair has $W=d+1$ at level $d(d+1)-1$ and requires only one.

\subsection{A criterion for two prescribed query counts}
The bound~\eqref{eq:prl-reset-tradeoff} applies to any circuit. Attaining it requires a suitable program at release. We can now test whether a pair of prescribed query counts can occur in the same circuit.
\Needspace{12\baselineskip}
\begin{boxtheorem}[Joint feasibility of release and reset times]\label{thm:two-stage}
Fix integers $d\ge2$, $q\ge1$, $r\ge0$ and set $N=q+1$. Require a single fixed-order circuit to release $U^\dagger\ket\psi$ after exactly $q$ forward calls for all $U\in\U(d)$ and all inputs. It must then restore the entire memory to a fixed pure state up to phase in exactly $r$ further calls without touching the data.

Such a circuit exists if and only if both of the following conditions hold.
\begin{enumerate}
\item $s=(N+r)/d$ is an integer.
\item Some $w\in\mathcal W_N(d)$ satisfies the decoder condition~\eqref{eq:young-terminal} and is supported on diagrams with $\lambda_1\le s$.
\end{enumerate}
In particular, suppose release at $q$ is feasible. Let $W_{\min}$ be the smallest possible maximum first-row length among reachable distributions satisfying~\eqref{eq:young-terminal}. The minimum number of further calls, optimized over all circuits releasing at $q$, is $dW_{\min}-N$.
\end{boxtheorem}
\begin{proof}
For necessity the full circuit is clean, so Proposition~\ref{prop:clean-inversion} gives the congruence. At release the actual program is homogeneous of degree $N$ on input $U\phi$. Proposition~\ref{prop:representation-reset} bounds its width by $s$. Equation~\eqref{norm:program} identifies its irreducible support with the occupied diagrams in the extracted weights.

For sufficiency compile these weights and use the decoder~\eqref{eq:young-exact-output}. Complete every diagram to the same rectangle of width $s$, using the construction of Proposition~\ref{prop:representation-reset}. Each complement has $ds-N=r$ cells, so all branches use exactly $r$ calls.
\end{proof}

\paragraph{The cost of requiring the earliest release.}
For $d\ge3$, fix $q=d^2+1$ and let $Q$ be the minimum total number of calls including reset without further access to the data. Then
\(Q\in\{d^2+d-1,d^2+2d-1\}\).
Indeed, clean optimality gives the lower endpoint and $d\mid(Q+1)$. The square circuit leaves two forward Choi pairs. Erasing them in $2d-2$ calls attains the upper endpoint, and the congruence rules out every intermediate total.

For $d=4$, Theorem~\ref{thm:two-stage} reduces $Q=19$ to reaching the decoding weights~\eqref{eq:young-terminal} at level $18$ with width at most five. Two cells are missing from a $4\times5$ rectangle. They must both come from the last row or one each from the last two rows. Thus it suffices to test feasibility with terminal support contained in $\{(5,5,5,3),(5,5,4,4)\}$. The restriction applies only at release, but it already constrains the preceding query.

\paragraph{How much weight must leave the square construction?}
Suppose $d\ge3$ and a single circuit attains both minima. Let $h$ be the total weight outside $K$ after $d^2$ calls. Then
\[
 h\ge \tfrac23\delta_{d^2}(d).
\]
Indeed the width at release is at most $d+1$, so of the two children of $K$ only $E$ is allowed. Write $p=1-h$ for the mass on $K$ and $a$ for the final mass on $E$. Then $p\le a\le1$. The terminal edge $(E,K)$ requires $ta$ with $t=D_K/(dD_E)=2/[d(d-1)]$. Let $b$ be the contribution to that edge from outside $K$, so $0\le b\le h$.

All conversion vectors at $K$ are proportional to the $E$ row of the orthogonal matrix $T_K$, since no weight may reach the other child. The mark of content $d$ cannot stay fixed on the way to $E$. Its incoming mass $w$ thus obeys
\[
 w=(ta-b)|(T_K)_{E,d}|^2=\frac{a}{d^2}-\frac{d-1}{2d}b,
 \qquad |w-p/d^2|\le h/2 .
\]
For the last inequality the two nonnegative terms in the difference are bounded by $h/d^2$ and $(d-1)h/(2d)$. Decode one call early using Theorem~\ref{thm:angle}. On $K$ the two conditional distributions have total variation $|w/p-1/d^2|$ for $p>0$. For binary probabilities $x,y$, the squared sine of the angle between their square-root vectors satisfies
\[
 (\sqrt{x(1-y)}-\sqrt{y(1-x)})^2\le |x-y|,
\]
since the square of a difference of nonnegative numbers is at most the absolute difference of their squares. The contribution of $K$ is therefore at most $|w-p/d^2|$, also when $p=0$. Even counting all other diagrams as failures gives $\delta_{d^2}(d)\le h+h/2$.

\subsection{Reusing a forward Choi state}

The first call in Theorem~\ref{unif:upper} prepares $\ket{J_U}$ independently of the data. The same circuit returns two such pairs, factored from the output by Eq.~\eqref{unif:two-choi-output}. Keeping one for the next input saves a call on every run after the first. Thus $m\ge1$ successive inversions of the same $U$ use $(d^2+1)+(m-1)d^2=md^2+1$ calls for $d\ge3$, even on entangled inputs. Each run after the first consumes one pair and produces two. 
\paragraph{How much space does the record occupy?}
Keeping every surplus pair leaves $n=m+1$ copies of $\ket{J_U}$ up to phase. The minimum number of qubits for reversible storage of this particular record, with no other information about $U$ retained, is
\[
 \left\lceil\log_2 \binom{n+d^2-1}{d^2-1}\right\rceil .
\]
Indeed, the copies lie in $\operatorname{Sym}^n(\C^{d^2})$. They span it. To see this, any vector in that space orthogonal to all copies defines a homogeneous polynomial $p(M)$ by taking its inner product with $[(M\otimes I)\ket\Phi]^{\otimes n}$. For unitary $V$ and Hermitian $H$, the entire function $z\mapsto p(Ve^{izH})$ vanishes on the real axis. Evaluating at $-i$ and using polar decomposition shows that $p$ vanishes on every invertible matrix, hence everywhere. Its coefficients in the monomial basis then force the vector to vanish. An isometry must preserve this span, and a known basis change achieves the stated dimension.

At fixed $d$ this costs only $\Theta(\log m)$ record qubits. One can extract a pair for the next run directly by the inclusion of the symmetric space into one pair tensored with the symmetric space of the remaining pairs, expressed in the compressed bases. This counts storage with unrestricted known gates. The bound concerns this record alone. Its dependence on the device survives compression.

\begin{boxproposition}[Returning a borrowed Choi pair with clean scratch]\label{prop:single-pair}
Let $d\ge3$. Supply one copy of $\ket{J_U}$ for free. In the fixed-order model the minimum number of forward calls needed to implement
\[
 \ket\psi\ket{J_U}\ket0\longmapsto
 e^{i\theta(U)}U^\dagger\ket\psi\ket{J_U}\ket0
\]
for all $U\in\U(d)$ and all inputs is $d^2+d-1$. The last register includes the entire environment. Thus borrowing the pair does not reduce the clean query count when it must be returned intact.
\end{boxproposition}
\begin{proof}
Let the circuit use $q$ calls. Preparing the pair in one call turns it into an ordinary inverter, so $q+1\ge d^2+1$ by Theorem~\ref{thm:optimal-inversion}. Now erase the returned pair using $d-1$ additional calls. Indeed, $\bigwedge^{d-1}U$ implements $(\det U)\overline U$ in a fixed basis. Applying it to the reference half returns the pair to $\ket\Phi$ up to phase, after which a known gate restores the scratch. The resulting clean inverter uses $q+d$ calls. Proposition~\ref{prop:clean-inversion} gives $d\mid q+d+1$, hence $d\mid q+1$. The least $q\ge d^2$ in this congruence class is $d^2+d-1$. Leaving the pair untouched and running the clean inverter attains it.
\end{proof}
The argument uses the strict ordinary bound for $d\ge3$. It does not constrain arbitrary catalyst states or protocols that retain additional device-dependent records.

\subsection{Coherent control with a common memory state}\label{sec:shared-record}

A memory that retains information about $U$ need not reveal which branch of a superposition was taken. To separate these issues, suppose a circuit sends $\ket j\ket\psi$ to $\ket j V_j\ket\psi\ket{\eta_j}$ with normalized memory states. Discarding memory multiplies the $(j,k)$ block of the desired output density operator by $\langle\eta_k|\eta_j\rangle$. Thus the specified controlled unitary is exact for all inputs precisely when these overlaps are one. Even phases matter if they depend on the branch.

For comparison, suppose an additional resource coherently selects different devices $U_j$ on different branches. Write $s_{kj}=|\Tr(U_k^\dagger U_j)|/d$. The normalized Choi inner product gives
\[
 |\langle\eta_k|\eta_j\rangle|=
 \begin{cases}
 s_{kj}^2 & \text{for two forward pairs},\\
 s_{kj} & \text{for one conjugate pair},\\
 1 & \text{after clean inversion}.
 \end{cases}
\]
For trace-orthogonal devices either unreset record removes the entire off-diagonal block upon tracing out memory. Clean inversion preserves its magnitude, but the phase $(\det U_j)^{d+1}$ of our clean circuit can still depend on $j$. Coherent selection of devices and a phase convention are extra assumptions. The following construction uses the same device on every branch.

\begin{boxproposition}[Coherent selection with a common memory record]\label{prop:select}
Let $\{R_j\}$ be a finite family of known unitaries on $\C^d$. Given a $q$-query exact inverter, one can implement the controlled unitary
\[
 \sum_j\ket j\!\bra j\otimes U R_j U^\dagger
\]
with $q+1$ unconditional forward queries. The same device acts on all branches. The final memory is the inverter's record, independent of $j$, so a clean inverter also gives a clean implementation.

If the inverter is approximate, the same construction has half diamond distance from the displayed unitary channel equal to that of the inverter from $\mathcal U^{-1}$, separately for each $U$.
\end{boxproposition}
\begin{proof}
Apply the inverter independent of $j$, then the known multiplexed gate $\sum_j\ket j\!\bra j\otimes R_j$, then one forward query on the data. With exact inversion the result on an arbitrary input is
\[
 \sum_j\ket j\ket{\psi_j}\ \longmapsto\
 \left(\sum_j\ket j\,U R_j U^\dagger\ket{\psi_j}\right)\otimes\ket{\eta_U}.
\]
This factorization for exact inversion holds with an inaccessible reference by linearity.

For a possibly imperfect data channel $\mathcal C_U$, let $\mathcal R$ denote conjugation by the known multiplexed gate and $\mathcal I$ the identity channel on the control. The implemented and ideal channels differ by
\[
 (\mathcal I\otimes\mathcal U)\circ\mathcal R\circ
   [\mathcal I\otimes(\mathcal C_U-\mathcal U^{-1})].
\]
Postcomposition by a unitary channel and tensoring with an identity channel preserve the diamond norm. This proves equality even for inputs entangled across the control, data and reference.
\end{proof}

For $R_0=I$ and $R_1=2\ket0\!\bra0-I$, the target is the controlled reflection about $U\ket0$. The unknown global phase cancels in the conjugation. For $d\ge3$ the ordinary construction uses $d^2+2$ queries, while the clean construction uses $d^2+d$. With one fewer query than the ordinary construction, the error $\delta_{d^2}(d)$ of Theorem~\ref{thm:angle} is attainable for the controlled reflection. These are upper bounds for this application. The inversion lower bound does not establish optimality for reflections.

\section{Space and gate costs}\label{sec:practice}\label{sec:discussion}
The off-diagonal entries of a Gram matrix specify how paths interfere, and $u^\dagger X u$ measures the resulting increase in mean content. To estimate the implementation cost, we count the registers needed to label these paths and the gates needed to mix them.

\begin{boxproposition}[Logical storage and the cost of approximating known gates]\label{prop:space}
\emph{Logical registers.} For the square and rectangular inverters, compact indexing of the active representation, query and route registers uses $\Theta(d^2)$ logical qubits at the peak, excluding arithmetic and synthesis ancillas.

\emph{Gate synthesis.} Fix $0<\epsilon<1$. With a Gelfand--Tsetlin basis encoding, the known operations can be implemented to total operator-norm error at most $\epsilon$ on the initialized subspace with $\operatorname{poly}(d,\log(1/\epsilon))$ elementary gates, classical preprocessing time and total workspace. The number of forward queries is unchanged.
\end{boxproposition}

Both circuits save an asymptotic fraction $1-2/\pi\simeq36.3\%$ of QURA's queries (Table~\ref{tab:query-comparison}) at the expense of more live qubits. The staircase encoding alone requires $d(d-1)+\lceil\log_2 d\rceil$ qubits even after lossless compression. This bound applies to that encoding. A different circuit could use less space. Appendix~\ref{app:gate-detail} gives the proof and the qutrit dimensions (Table~\ref{tab:active}).

\begin{table}[!htb]
\centering\small\setlength{\tabcolsep}{8pt}\renewcommand{\arraystretch}{1.18}
\caption{Resources for one inversion, with $t_d=\lceil\pi/(2\arcsin(1/d))\rceil$. QURA counts are from Ref.~\cite{qura}, Theorem~1 and Remark~6. Qubits use the rectangle for both tasks, with release at four and reset at five. The register estimates exclude gate synthesis.}
\label{tab:query-comparison}
\begin{tabular}{@{}lccccl@{}}\toprule
Circuit & Calls for $d\ge3$ & $d=3$ & $d=4$ & Logical qubits & Memory at output\\ \midrule
QURA, ordinary & $d(t_d-1)$ &12&24& $O(d\log d)$ & Two qudits\\
QURA, clean & $dt_d-1$ &14&27& $O(d\log d)$ & Fixed\\
Square & $d^2+1$ &10&17& $\Theta(d^2)$ & Two Choi pairs\\
Rectangle & $d^2+d-1$ &11&19& $\Theta(d^2)$ & Fixed\\ \bottomrule
\end{tabular}
\end{table}

The $O(d^3)$ fundamental couplings in Appendix~\ref{app:gate-detail} are only part of the gate cost. The circuit must also rotate the label registers.
\FloatBarrier
\setcounter{section}{0}\renewcommand{\thesection}{\Alph{section}}

\section{Representation theory for the inversion circuits}\label{app:representation-theory}

For three qutrits, the diagram $(2,1)$ labels an eight-dimensional representation that occurs twice. The three cells count factors of $U$. The dimension fixes the normalization. Marking a cell distinguishes the two ways of coupling the last qutrit.

\subsection{Irreducible blocks of a tensor power}

Let $H=\C^d$. On $H\otimes H$, the swap commutes with $U\otimes U$ for every $U\in\U(d)$. Its two eigenspaces are the symmetric and antisymmetric subspaces, of dimensions $d(d+1)/2$ and $d(d-1)/2$. Each is irreducible, meaning that no proper nonzero subspace is invariant under every $U\otimes U$. Their diagrams are $(2)$ and $(1,1)$, respectively.

On $n$ registers, every permutation commutes with $U^{\otimes n}$. Schur--Weyl duality~\cite{bacon-schur} gives a fixed change of basis in which
\[
 H^{\otimes n}\simeq\bigoplus_{\lambda}\mathcal H_\lambda\otimes\C^{f_\lambda},
 \qquad
 U^{\otimes n}\simeq\bigoplus_{\lambda} U_\lambda\otimes I_{f_\lambda}.
\]
The sum runs over diagrams with row lengths $\lambda_1\ge\cdots\ge\lambda_d\ge0$ and $|\lambda|=\sum_i\lambda_i=n$. The action $U_\lambda$ on $\mathcal H_\lambda$ occurs $f_\lambda$ times. Permutations act on the space $\C^{f_\lambda}$ of copies.

Number rows and columns from one. A cell $(i,j)$ has \emph{content} $c(i,j)=j-i$. Its hook length $h_{ij}$ counts the cell itself, the cells to its right in the same row, and those below it in the same column. Weyl's dimension formula and the hook-content formula give
\begin{equation}\label{eq:rep-dimension-formulas}
 D_\lambda=\dim\mathcal H_\lambda
 =\prod_{1\le i<j\le d}\frac{\lambda_i-\lambda_j+j-i}{j-i}
 =\prod_{(i,j)\in\lambda}\frac{d+c(i,j)}{h_{ij}} .
\end{equation}
For $(2,1)$ the contents are $0,1,-1$ and the hook lengths are $3,1,1$. Thus $D_{(2,1)}=3\cdot4\cdot2/3=8$ when $d=3$.

Two consequences of irreducibility recur in the proofs. By Schur's lemma, a map $A$ satisfying $A U_\lambda=U_\gamma A$ for every $U$ vanishes if $\lambda\ne\gamma$ and is scalar if $\lambda=\gamma$. This fixes the form of the partial traces in Section~\ref{sec:marked-initialization}. For normalized Haar measure on $\U(d)$, Schur orthogonality gives
\[
 \int_{\U(d)}(U_\lambda)_{ab}\,\overline{(U_\gamma)_{ce}}\,dU
 =\frac{\delta_{\lambda\gamma}\delta_{ac}\delta_{be}}{D_\lambda}.
\]
In Section~\ref{sec:normal} we therefore collect contributions from all copies of each $U_\lambda$ before comparing coefficients entry by entry.

\subsection{Paths, marked cells, and the exchange of two registers}

By the branching rule~\cite{bacon-schur,grinko-combs}, coupling one more register to a fixed copy of $\mathcal H_\mu$ gives one copy of each child $\mathcal H_\lambda$,
\[
 \mathcal H_\mu\otimes H\simeq
 \bigoplus_{\lambda:\,\mu\nearrow\lambda}\mathcal H_\lambda .
\]
Here $\mu\nearrow\lambda$ means that $\lambda$ is obtained from $\mu$ by adding one cell within the first $d$ rows. The Clebsch--Gordan isometry $C_{\lambda\mu}$ in Eq.~\eqref{eq:young-encoding} embeds the child into this product. Iterating the rule from the empty diagram shows that $f_\lambda$ counts paths to $\lambda$. Writing the step number in each new cell gives a \emph{standard Young tableau}, with entries increasing along rows and down columns.

\Needspace{4\baselineskip}
There are two paths to $(2,1)$. Removing the shaded cell gives the parent $\mu$ in each case.


\begin{center}
\begin{tikzpicture}[x=.46cm,y=-.46cm,font=\small]
  \fill[qurateal!18] (1,0) rectangle (2,1);
  \draw (0,0) -- (2,0) -- (2,1) -- (1,1) -- (1,2) -- (0,2) -- cycle;
  \draw (1,0) -- (1,1) -- (0,1);
  \node at (.5,.5) {$1$};
  \node at (.5,1.5) {$2$};
  \node at (1.5,.5) {$3$};
  \node[anchor=west] at (2.35,1) {$\mu=(1,1),\quad c=1$};
  \begin{scope}[xshift=6cm]
    \fill[qurateal!18] (0,1) rectangle (1,2);
    \draw (0,0) -- (2,0) -- (2,1) -- (1,1) -- (1,2) -- (0,2) -- cycle;
    \draw (1,0) -- (1,1) -- (0,1);
    \node at (.5,.5) {$1$};
    \node at (1.5,.5) {$2$};
    \node at (.5,1.5) {$3$};
    \node[anchor=west] at (2.35,1) {$\mu=(2),\quad c=-1$};
  \end{scope}
\end{tikzpicture}
\end{center}
The two copies account for $16$ of the $27$ dimensions of three qutrits. The other diagrams, $(3)$ and $(1,1,1)$, account for $10$ and $1$. Here the mark happens to determine the entire tableau. In general it records just the last step, which suffices to specify the inclusion $C_{\lambda\mu}$ used to couple the data.

In Young's orthogonal basis, the Jucys--Murphy operator $J_k=\sum_{r<k}(r,k)$ acts on a tableau $T$ by the content $c_T(k)$ of the cell containing $k$. In this basis the swap $s_n=(n,n+1)$ has diagonal entry~\cite[Sec.~6]{vershik-okounkov}
\[
 \bra T s_n\ket T=\frac{1}{c_T(n+1)-c_T(n)} .
\]
For example, extend either tableau above by putting $4$ in cell $(2,2)$. Its content is zero, so the two diagonal entries of $s_3$ are $-1$ and $1$, respectively. Multiplying by the dimension factors in Eq.~\eqref{eq:cauchy-transport} gives $(-3\sqrt2,6)/8$, the middle row of the qutrit conversion in Eq.~\eqref{eq:qutrit-column-amplitudes}.

\subsection{Conjugate representations and rectangular complements}

The reference register in Section~\ref{sec:marked-transition} carries the conjugate representation $\overline{U_\lambda}$. To realize this action with forward queries, we can multiply it by a determinant phase. The diagram tells us which phases suffice.

Irreducible representations of $\U(d)$ have highest weights $\alpha_1\ge\cdots\ge\alpha_d$ with integer entries. On a highest-weight vector, $\diag(z_1,\ldots,z_d)$ acts by $\prod_i z_i^{\alpha_i}$. The representations in tensor powers of $H$ have nonnegative entries, precisely the row lengths of their diagrams. Conjugation reverses and negates the highest weight, and multiplication by $(\det U)^W$ adds $W$ to every entry. Hence for $W\ge\lambda_1$,
\begin{equation}\label{eq:rep-rectangle}
 \lambda^c=(W-\lambda_d,\ldots,W-\lambda_1),
 \qquad U_{\lambda^c}\simeq(\det U)^W\overline{U_\lambda}.
\end{equation}
Geometrically, $\lambda^c$ is the complement of $\lambda$ in a rectangle of height $d$ and width $W$, rotated by half a turn. It has the same representation dimension as $\lambda$ and $dW-|\lambda|$ cells. This is the query count for completing the rectangle in Proposition~\ref{prop:representation-reset}.

For the decoder, take $W=\lambda_1$. Removing a cell from $\lambda$ adds one to $\lambda^c$ inside the rectangle. If $\lambda_d=0$, the first row of $\lambda^c$ already has length $W$, so extending it gives a summand of $\overline{U_\lambda}\otimes U$ with no corresponding parent of $\lambda$. The dimension of this extra summand is exactly the deficit $dD_\lambda-\sum_{\mu\nearrow\lambda}D_\mu$ in the recovery test of Section~\ref{sec:marked-recovery}.

\section{Encoding, decoding, and compiling a query}\label{app:compiler}
Theorem~\ref{norm:theorem} requires two directions. To build a circuit we factor each local Gram matrix into amplitudes and implement the resulting isometries. For the converse we must recover the same constraints from a circuit whose memory has no prescribed basis. The link between the two directions is the inner product of encoded inputs for two different devices.

\subsection{Dimension factors and the reciprocal coupling}\label{app:decoder-construction}\label{sec:common-decoder}
The real Clebsch--Gordan isometries $C_{\lambda\mu}$ used in Eq.~\eqref{eq:young-encoding} satisfy
$(U_\mu\otimes U)C_{\lambda\mu}=C_{\lambda\mu}U_\lambda$.
Consequently both partial traces of $C_{\lambda\mu}C_{\lambda\mu}^\dagger$ are scalar on their respective irreducible spaces. The projector has trace $D_\lambda$, so the scalars are $D_\lambda/d$ on the data register and $D_\lambda/D_\mu$ on $\mathcal H_\mu$. The latter identity makes $F_{\lambda\mu}$ in Eq.~\eqref{eq:young-final-decoder} an isometry. To identify the representation carried by its range, multiply the intertwining relation for $C$ on the left by $U_\mu^\dagger\otimes I$ and on the right by $U_\lambda^\dagger$. This gives
\[
 (I\otimes U)C_{\lambda\mu}U_\lambda^\dagger=(U_\mu^\dagger\otimes I)C_{\lambda\mu}
 \quad\Longrightarrow\quad
 (\overline U_\lambda\otimes U)F_{\lambda\mu}=F_{\lambda\mu}\overline U_\mu .
\]
To obtain the second identity, exchange the row index $m$ with the column index $b$. This transposes both adjoints. Thus $F_{\lambda\mu}^\dagger F_{\lambda\mu'}$ intertwines the dual parent representations. By Schur's lemma, this product vanishes for distinct parents. The dual branching rule decomposes $\overline{\mathcal H_\lambda}\otimes\mathbb C^d$ into these ranges when $\lambda_d>0$. If $\lambda_d=0$, the tensor product also contains the dual of the representation with highest weight $\lambda-e_d$.

On a full-row diagram, the decoding gate acts by
\[
 \ket{\lambda,\mu;m,a}
 \longmapsto \sum_{b,i}[F_{\lambda\mu}]_{bi,m}\ket{\lambda;a,b}_A\ket{i}_L .
\]
Taking overlaps in Eq.~\eqref{eq:young-exact-output} gives
$\alpha(U,U')=\sum_\lambda(q_\lambda/D_\lambda)\Tr[(U^\dagger U')_\lambda]$.

\subsection{Gate matrices for one query}
For two diagrams $\lambda,\nu$ of size $n$, let
$I_{\lambda\nu}=\{\mu:\mu\nearrow\lambda,\ \mu\nearrow\nu\}$.
The normalized recoupling from common parents $\mu$ to common children $\kappa$ is
\begin{equation}\label{eq:physical-recoupling}
 (\mathcal T_{\lambda\nu})_{\kappa\mu}
 =\sqrt{\frac{D_\kappa D_\mu}{D_\nu D_\lambda}}
   \tau_{\kappa;\lambda\nu,\mu}.
\end{equation}
Here $\tau$ is the contraction coefficient in Eq.~\eqref{eq:young-CG-contraction}. The factors $\sqrt{D_\mu/D_\nu}$ and $\sqrt{D_\kappa/D_\lambda}$ come respectively from preparing the query and renormalizing the output edge.

\paragraph{Relation to the dimension-weighted coordinates.}
The diagonal of $X$ measures physical weight. To obtain the simpler rational coefficients used in the residue formulas and exact certificates, scale each parent amplitude by $\sqrt{D_\mu}$, giving
\begin{equation}\label{eq:physical-gram-coordinates}
 \begin{gathered}
 \mathcal D_{\lambda\nu}=\diag(D_\mu)_{\mu\in I_{\lambda\nu}},\qquad
 Y^{(n)}_{\lambda\nu}
 =\mathcal D_{\lambda\nu}^{1/2}X^{(n)}_{\lambda\nu}
    \mathcal D_{\lambda\nu}^{1/2},\\
 \ell^{\lambda\nu}_{e\mu}=\sqrt{D_\mu}\,x^{\lambda\nu}_{e\mu}.
 \end{gathered}
\end{equation}
This invertible congruence preserves positivity. In these coordinates, Eq.~\eqref{eq:physical-allocation} becomes
\begin{equation}\label{eq:young-TP}
 \sum_{\nu:\mu\nearrow\nu}(Y^{(n)}_{\lambda\nu})_{\mu\mu}
 =D_\mu w^{(n)}_{\lambda\mu}.
\end{equation}
To recover the physical weight from a diagonal entry of $Y$, divide by $D_\mu$.

For the rational form, set $r_{\kappa\lambda\mu}=c(\kappa/\lambda)-c(\lambda/\mu)$. The matrix entries of the adjacent transposition in Young's orthogonal basis give

\begin{equation}\label{eq:young-recoupling}
 \tau_{\kappa;\lambda\lambda,\mu}=\frac1{r_{\kappa\lambda\mu}},
 \qquad
 |\tau_{\kappa;\lambda\nu,\mu}|^2
 =1-\frac1{r_{\kappa\lambda\mu}^2}\quad(\lambda\ne\nu).
\end{equation}

Substituting Eqs.~\eqref{eq:physical-recoupling} and~\eqref{eq:physical-gram-coordinates} into Eq.~\eqref{eq:physical-propagation} gives

\begin{equation}\label{eq:young-propagation}
 w^{(n+1)}_{\kappa\nu}
 =\sum_{\lambda:\lambda\nearrow\kappa}
 \frac{D_\kappa}{D_\nu D_\lambda}
 \sum_{\mu,\mu'\in I_{\lambda\nu}}
 \tau_{\kappa;\lambda\nu,\mu}
 \tau_{\kappa;\lambda\nu,\mu'}
 (Y^{(n)}_{\lambda\nu})_{\mu\mu'}.
\end{equation}

All coefficients in Eq.~\eqref{eq:young-propagation} are rational. A scalar route contributes only $|\tau|^2$, and a conversion contributes products of signed reciprocals of integer content differences. Since the recoupling vectors are real, only $\operatorname{Re}Y$ contributes. Averaging $Y$ with its complex conjugate gives this real matrix and preserves both positivity and the diagonal allocation. Thus even when a circuit uses complex amplitude factors, its weight sequence admits real Gram data. Theorem~\ref{norm:theorem} extends this conclusion to every achievable inversion query count.

\Needspace{12\baselineskip}
\begin{boxlemma}[From feasible Gram matrices to an exact circuit]\label{lem:young-circuit-compiler}
Let $N\geq d\geq2$ be integers. Suppose positive semidefinite matrices $X^{(n)}_{\lambda\nu}$ satisfy~\eqref{eq:physical-allocation} and~\eqref{eq:physical-propagation} for $n=2,\ldots,N-1$, starting with the Bell weights~\eqref{eq:young-initial}. Suppose the final weights satisfy~\eqref{eq:young-terminal} for some $q_\lambda\geq0$ summing to one.
Then known finite-dimensional isometries and $N-1$ unconditional forward calls implement exact deterministic inversion of every $U\in\U(d)$. The interleaving isometries and decoder are independent of $U$. The first call prepares the Bell weights, and each of the $N-2$ transitions uses one call. Equivalently, the hypotheses may be checked using positive semidefinite $Y$ matrices and Eqs.~\eqref{eq:young-TP} and~\eqref{eq:young-propagation}.
\end{boxlemma}
\begin{proof}
\emph{Allocate amplitudes.} Factor $X_{\lambda\nu}=\sum_e x^{\lambda\nu}_e(x^{\lambda\nu}_e)^\dagger$. On an occupied edge, apply the known map
\begin{equation}\label{eq:young-known-isometry}
 \ket{\lambda,\mu;m,a}\longmapsto
 \sum_{\nu,e,b,j}
 \sqrt{\frac{D_\mu}{D_\nu}}\,
 \frac{x^{\lambda\nu}_{e\mu}}{\sqrt{w^{(n)}_{\lambda\mu}}}
 (C_{\nu\mu})_{mj,b}
 \ket{\lambda,\nu,e;b,a}\ket j_Q.
\end{equation}
The identity
$\Tr_{\C^d}(C_{\nu\mu}C_{\nu\mu}^\dagger)=D_\nu I_{\mathcal H_\mu}/D_\mu$
cancels the dimension factors, so Eq.~\eqref{eq:physical-allocation} makes this map an isometry. Cross terms between distinct $\mu$ vanish by Schur's lemma. If an incoming weight is zero, positivity and the allocation condition force the corresponding rows of every $X$ block to vanish. After padding, map an orthonormal basis of the unused subspace to orthonormal vectors perpendicular to the image already specified.

\emph{Query and interfere.} Apply $U$ to $Q$, then apply the known Clebsch--Gordan transform to $\mathcal H_\lambda\otimes Q$. The recoupling identity is
\begin{equation}\label{eq:young-CG-contraction}
 \sum_{m,a,j}(C_{\nu\mu})_{mj,b}
                  (C_{\lambda\mu})_{mi,a}
                  (C_{\kappa\lambda})_{aj,c}
 =\tau_{\kappa;\lambda\nu,\mu}(C_{\kappa\nu})_{bi,c}.
\end{equation}
The left side intertwines $\mathcal H_\kappa$ with $\mathcal H_\nu\otimes\C^d$. By the branching rule the target contains one copy of $\mathcal H_\kappa$ if $\nu\nearrow\kappa$ and none otherwise. Thus the contraction is proportional to $C_{\kappa\nu}$ in the first case and vanishes in the second. The two paths through $\lambda$ and $\nu$ couple the last two fundamental factors in opposite orders. Their overlap $\tau_{\kappa;\lambda\nu,\mu}$ is the corresponding matrix element of the transposition $s_n=(n,n+1)$. Section~\ref{sec:young-circuit} derives its diagonal entry $1/(b-a)$. The squared modulus of the off-diagonal entry in Eq.~\eqref{eq:young-recoupling} then follows from $s_n^2=I$, since there are at most two paths from $\mu$ to $\kappa$. The intertwining identities pass $U_\lambda\otimes U$ through the known transform as $U_\kappa$. Substitution into the normalized edge encoding gives exactly $\mathcal T_{\lambda\nu}x^{\lambda\nu}_e$ in Eq.~\eqref{eq:physical-propagation}.

\emph{Uncompute the route.} For each output edge $(\kappa,\nu)$, the contraction factors the state as
\begin{equation}\label{eq:algorithm-flag-reset}
 \left(\sum_{\lambda,e}A^{\kappa\nu}_{\lambda e}\ket{\lambda,e}\right)
       \otimes E_{\kappa\nu}(U)\ket\phi
 \ \longmapsto\
 \sqrt{w^{(n+1)}_{\kappa\nu}}\ket0
       \otimes E_{\kappa\nu}(U)\ket\phi.
\end{equation}
Equation~\eqref{eq:physical-propagation} gives the squared norm of the known flag vector. A known rotation controlled by $(\kappa,\nu)$ therefore implements this map for every $U,\phi$, including entangled logical inputs. In the resulting encoding $V_{n+1}(U)$, only the factors $E_{\kappa\nu}(U)$ depend on the oracle. Since each operation is an isometry, total weight is preserved at every step.

\emph{Initialize and decode.} Prepare a normalized Bell pair $RQ$ and query $Q$ once. Write the input state as $\ket\psi=U\ket\phi$. The joint state is
$(I_R\otimes U_Q\otimes U_G)(\ket\Phi_{RQ}\otimes\ket\phi_G)$.
A known Clebsch--Gordan transform on $QG$ gives $V_2(U)\ket\phi$ with weights~\eqref{eq:young-initial}. In this expression $U_G\ket\phi$ denotes the supplied input. The $N-2$ transitions produce $V_N(U)\ket\phi$, and the fixed decoder~\eqref{eq:young-final-decoder} separates $\phi=U^\dagger\psi$ from its normalized program. The total query count is $1+(N-2)=N-1$. All known isometries extend to fixed unitaries on a common padded workspace.
\end{proof}

The flag rotation is what makes the construction iterable. It returns the route register to a fixed state without learning which parent contributed. A measurement of that register before interference could change the next distribution.

\paragraph{Replacing two flags by a phase.}
The gate construction admits a simplification whenever the mixing matrix $T$ is real. Consider a single conversion block and take two real flag vectors $a,b$. Assign the complex vector $x=a+ib$ to one flag instead. Componentwise,
\[
 |x_j|^2=a_j^2+b_j^2,\qquad |(Tx)_k|^2=(Ta)_k^2+(Tb)_k^2 .
\]
The relative phase $\pi/2$ cancels the cross term both before and after mixing. The output flag rotation must be recomputed for the new vector. It then returns exactly the same canonical encoding, including its coherence with any reference.

In particular, a prescribed real part $R=\operatorname{Re}X$ of rank $r$ needs exactly $\lceil r/2\rceil$ complex flag vectors in this block. Pair the columns of a real factorization of $R$, leaving one unpaired if necessary. Conversely each complex vector contributes rank at most two to $R$. This count fixes $R$ and applies locally. A different $R$ may produce the same two diagonals, and the circuit still needs registers for other routes.

For example, $X_K$ in the proof of Theorem~\ref{unif:upper} has rank two. For $x=(\sqrt3,e^{i\theta})^T/(\sqrt2\,d)$ its required off-diagonal element reads
\[
 \operatorname{Re}(x_1\overline{x_2})=\frac{\sqrt3\cos\theta}{2d^2}
 =-\frac{1}{2d^2\sqrt{d^2-1}}.
\]
This fixes a phase for the last conversion. The rational description of the schedule can still store the original dimension-weighted real Gram matrix.
\subsection{Content amplitudes before and after a query}
For a conversion, all the interference amplitudes depend on differences of box contents. The entries of the resulting Cauchy matrix specify the transitions in both circuits of Section~\ref{sec:algorithms}. Applying this matrix to the diagonal matrix of contents gives the moment identity used in Section~\ref{sat:section}.

Fix a partition $\lambda$ and put $P_\lambda(z)=\prod_{i=1}^d(z-\lambda_i+i)$. Its polynomial parents $\mu$ and children $\kappa$ have contents $a_\mu=c(\lambda/\mu)$ and $b_\kappa=c(\kappa/\lambda)$, and dimension ratios $\rho_\mu=D_\mu/D_\lambda$ and $\sigma_\kappa=D_\kappa/D_\lambda$.

To obtain a square matrix, we include every summand of the dual branching rule. If $\lambda_d=0$, this adds the dominant integral weight $\lambda-e_d$ of content $-d$, where $e_d$ is the last coordinate vector. Its representation is nonpolynomial, with positive dimension given by the same Weyl product. We set the amplitude of this extra coordinate to zero. If $\lambda_d>0$, all parents already occur. Write $\widehat{\mathcal P}_\lambda$ for the resulting parent set, which has the same size as the child set.

Weyl's formula, after cancelling noncorner factors, gives
\begin{equation}\label{eq:young-dimension-resolvent}
 1-\sum_{\mu\in\widehat{\mathcal P}_\lambda}\frac{\rho_\mu}{z-a_\mu}
 =\frac{P_\lambda(z-1)}{P_\lambda(z)},\qquad
 1+\sum_\kappa\frac{\sigma_\kappa}{z-b_\kappa}
 =\frac{P_\lambda(z)}{P_\lambda(z-1)}.
\end{equation}
In particular $\sum_\mu\rho_\mu=\sum_\kappa\sigma_\kappa=d$.

\begin{boxlemma}[A query changes the content operator by a rank-one term]\label{lem:rank-one-transport}
Fix a diagram $\lambda$ with at most $d$ rows. Use the parent and child dimension ratios $\rho_\mu,\sigma_\kappa$ of Eq.~\eqref{eq:young-dimension-resolvent}, including the formal parent at $-d$ when $\lambda_d=0$. Define
\[
 \mathsf A_\lambda=\diag(a_\mu),\qquad \mathsf B_\lambda=\diag(b_\kappa),\qquad
 (u_\lambda)_\mu=\sqrt{\rho_\mu},\qquad
 (\widehat T_\lambda)_{\kappa\mu}
 =\frac{\sqrt{\sigma_\kappa\rho_\mu}}{b_\kappa-a_\mu}.
\]
Then $\widehat T_\lambda$ is real orthogonal and
\begin{equation}\label{eq:rank-one-transport}
 \widehat T_\lambda^T\mathsf B_\lambda\widehat T_\lambda
 =\mathsf A_\lambda+u_\lambda u_\lambda^T.
\end{equation}
Restricting $\widehat T_\lambda$ to polynomial parent columns gives the physical isometry $T_\lambda$ of Eq.~\eqref{eq:cauchy-transport}. For a conversion vector $x$ extended by zero on any formal parent, the change in its contribution to mean content is $|u_\lambda^\dagger x|^2$.
\end{boxlemma}
\begin{proof}
At a child content $b_\kappa$, the first rational function in Eq.~\eqref{eq:young-dimension-resolvent} vanishes and its reciprocal has residue $\sigma_\kappa$. Hence
\[
 \sum_\mu\frac{\rho_\mu}{b_\kappa-a_\mu}=1,
 \qquad
 \sum_\mu\frac{\rho_\mu}{(b_\kappa-a_\mu)^2}=\frac1{\sigma_\kappa}.
\]
The first identity implies
$\widehat T_\lambda(\mathsf A_\lambda+u_\lambda u_\lambda^T)
 =\mathsf B_\lambda\widehat T_\lambda$.
The second gives unit norm for each row of $\widehat T_\lambda$. The rows are eigenvectors of the same real symmetric matrix. Their eigenvalues, the child contents, are distinct, so the rows are orthonormal. The complete parent and child spaces have equal size, giving the asserted orthogonal change of basis. Restricting to physical input columns preserves the isometry.
\end{proof}

Only the component along $u_\lambda$ can increase the mean content. This is why the same matrix that implements interference also supplies a lower bound on the number of queries.

When $\lambda_d=0$, $T_\lambda$ is rectangular. To take powers or resolvents of the content operator, use the orthogonal matrix $\widehat T_\lambda$ first and restrict its input to physical amplitudes afterwards. The extra parent carries zero input amplitude and plays no role in the decoder.

For a conversion, Eq.~\eqref{eq:physical-recoupling} has $\nu=\lambda$ and $\tau_{\kappa;\lambda\lambda,\mu}=1/(b_\kappa-a_\mu)$, so it is precisely $T_\lambda$. Thus the physical Gram block $X=X^{(n)}_{\lambda\lambda}$ obeys
\[
 \text{input weights}=\diag X,\qquad
 \text{output weights}=\diag(T_\lambda XT_\lambda^T).
\]
The isometry preserves their sum. For a pure amplitude vector $x$, extended by zero on any completed parent, Eq.~\eqref{eq:rank-one-transport} gives the mean-content increment $|u_\lambda^Tx|^2$.

A block with $\lambda\ne\nu$ is a \emph{scalar route}. Its only possible parent is $\mu=\lambda\cap\nu$, and its only possible child is $\kappa=\lambda\cup\nu$. Put $r_{\kappa\lambda\mu}=c(\kappa/\lambda)-c(\lambda/\mu)$. Substitution of the Weyl dimension ratios gives the identity
\[
 \frac{D_\kappa}{D_\nu D_\lambda}\left(1-\frac1{r_{\kappa\lambda\mu}^2}\right)=\frac1{D_\mu}
\]
which, together with Eq.~\eqref{eq:young-recoupling}, shows that the sole entry of $\mathcal T_{\lambda\nu}$ has modulus one. The route transports its scalar weight $X^{(n)}_{\lambda\nu}$ unchanged. The marked cell is preserved because $\kappa\setminus\nu=\lambda\setminus\mu$. In the dimension-weighted coordinates this same weight is $Y^{(n)}_{\lambda\nu}/D_\mu$.

\subsection{Proof of Proposition~\ref{prop:canonical-decoder}}\label{app:decoder-weight-proof}

\begin{proof}
The same maps that prepare a query can separate the logical input from the unknown matrix. Recall that
\begin{equation}\label{eq:young-final-decoder}
 [F_{\lambda\mu}]_{bi,m}
   =\sqrt{D_\mu/D_\lambda}\,(C_{\lambda\mu})_{mi,b}.
\end{equation}
For fixed $\lambda$ their ranges are orthogonal. They span the entire space of pairs $(b,i)$ exactly when $\lambda_d>0$. Indeed, in a $d$-row rectangle of width $\lambda_1$, rotating the complement sends parents to children and preserves dimensions. All children of the complement fit except for one outside the first row when $\lambda_d=0$. Thus $\sum_\mu D_\mu\le dD_\lambda$, with equality precisely for full rows (Appendix~\ref{app:representation-theory}).

\emph{A decoder.}
Fix an occupied diagram and a row $a$ of $U_\lambda$. Conditioned on this diagram, the vector we want has coordinates $z_{bi}=(U_\lambda)_{ab}\phi_i/\sqrt{D_\lambda}$. Substituting Eq.~\eqref{eq:young-terminal} into Eq.~\eqref{eq:young-encoding} gives the actual vector on the parent registers as $(F_{\lambda\mu}^\dagger z)_\mu$. Applying the concatenated unitary $[F_{\lambda\mu}]_\mu$ returns $z$. Leaving $a$ and the diagram label untouched gives
\begin{equation}\label{eq:young-exact-output}
 V_N(U)\ket\phi\ \longmapsto
 \left(\bigoplus_\lambda\sqrt{q_\lambda}\ket{J_{U_\lambda}}\right)\otimes\ket\phi .
\end{equation}

\emph{Why every decoder forces these weights.}
Absorb the decoding isometry into the $B$'s. This preserves their norms. Since the output is $\eta_U\otimes\phi$, one diagonal data entry expresses $\eta_U$ as a homogeneous polynomial of degree $N$. Expand it in the matrix coefficients of $U^{\otimes N}$ and collect repeated copies of each irreducible block,
\[
 \eta_U=\sum_{\lambda,a,b}(U_\lambda)_{ab}v_{\lambda ab},\qquad
 R_{\lambda a}\ket{b,i}=v_{\lambda ab}\otimes\ket i .
\]
Let $B_{\lambda\mu,a}$ be the columns with the row index $a$ fixed. By Schur orthogonality the functions $(U_\lambda)_{ab}$ are linearly independent. Equating their coefficients in Eq.~\eqref{norm:expansion} gives
\begin{equation}\label{norm:terminal}
 R_{\lambda a}=\sqrt{dD_\lambda}
 \sum_{\mu\nearrow\lambda} B_{\lambda\mu,a} F_{\lambda\mu}^\dagger .
\end{equation}
Orthogonality permits us to take the squared Hilbert--Schmidt norm of the whole row or to project onto one parent. The first calculation gives
\begin{equation}\label{norm:program}
 q_\lambda=\frac{\sum_a\|R_{\lambda a}\|_{\mathrm{HS}}^2}{dD_\lambda}
 =\frac{\sum_{a,b}\|v_{\lambda ab}\|^2}{D_\lambda}.
\end{equation}
For the second, write $F=F_{\lambda\mu}$ and let $\Gamma_{\lambda a}$ be the Gram matrix of the vectors $v_{\lambda ab}$ over $b$. Then $R_{\lambda a}^\dagger R_{\lambda a}=\Gamma_{\lambda a}\otimes I_d$. Since $C_{\lambda\mu}^\dagger C_{\lambda\mu}=I$, Eq.~\eqref{eq:young-final-decoder} gives $\Tr_{\C^d}(FF^\dagger)=(D_\mu/D_\lambda)I$. Hence
\[
 dD_\lambda\|B_{\lambda\mu,a}\|_{\mathrm{HS}}^2
 =\|R_{\lambda a}F\|_{\mathrm{HS}}^2
 =\Tr[(\Gamma_{\lambda a}\otimes I_d)FF^\dagger]
 =\frac{D_\mu}{D_\lambda}\Tr \Gamma_{\lambda a}.
\]
Summing over $a$ gives the weight formula. Summing that formula over $\mu$ excludes every diagram with $\sum_\mu D_\mu<dD_\lambda$.
\end{proof}

\subsection{Proof of Theorem~\ref{norm:theorem}}\label{app:extraction}

\begin{proof}
\emph{Realization.} For any $w\in\mathcal W_N(d)$, start with the Bell query. For each transition use the allocation, coupling and flag rotation in the proof of Lemma~\ref{lem:young-circuit-compiler}. These operations produce $V_N(U)$ before decoding and require no condition on the terminal weights. If $w$ satisfies Eq.~\eqref{eq:young-terminal}, Proposition~\ref{prop:canonical-decoder} then gives a decoder.

\emph{Extraction.} Purify the circuit. Let $L_n(U)$ denote its isometry on $\phi$ after $n-1$ forward calls with supplied input $U\phi$. At level one $L_1(U)=U$ before the first known isometry. Thus in Eq.~\eqref{norm:expansion} the only coefficient is $B_{(1),\varnothing}=I_d/\sqrt d$, of squared norm one. We prove inductively that the expansion persists, with weights obeying the two transition rules. Known isometries acting on the left preserve the coefficient norms.

We expand the circuit amplitudes as polynomials in $U$. The representation labels index the coefficients of this expansion, so the circuit need never store or measure them. The first change of basis preserves the norm assigned to each parent. The second separates orthogonal contributions to a given output.

\emph{Allocation before a call.}
Let $W$ be the known isometry preparing the memory and query registers with indices $f$ and $j$. In the old edge map the input index $i$ is coupled to $m$ by $C_{\lambda\mu}$. To leave $i$ free for the next edge map, couple $m$ instead to the new index $j$. This means changing basis on the pair $(m,j)$ of $WB_{\lambda\mu}$ for fixed $f,a$,
\begin{equation}\label{norm:before}
 (W B_{\lambda\mu})_{fj;ma}
 =\sum_{\nu:\mu\nearrow\nu}\sum_b
 (C_{\nu\mu})_{mj,b}\,x^{\lambda\nu}_{fba,\mu}.
\end{equation}
Summing Parseval's identity over $f,a$ gives $\sum_{\nu,f,b,a}|x^{\lambda\nu}_{fba,\mu}|^2=w^{(n)}_{\lambda\mu}$. For fixed $\lambda,\nu$ and $e=(f,b,a)$, form a vector $x^{\lambda\nu}_e$ with one entry for each common parent $\mu$. Then $X^{(n)}_{\lambda\nu}=\sum_e x^{\lambda\nu}_e(x^{\lambda\nu}_e)^\dagger$ is positive semidefinite. The identity just proved is precisely the allocation rule~\eqref{eq:physical-allocation} for its diagonal entries.

\emph{Propagation through the call.}
The query takes $j$ to $k$. Coupling $U_\lambda\otimes U$ gives a new diagram $\kappa$ with index $c$. Equation~\eqref{eq:young-CG-contraction} couples $i$ to $b$ in the new edge map. To see which labels can interfere, first fix the output indices $c,k$. The input index $i$ remains free, and the three contracted indices are the parent index $m$, query index $j$ and old representation column. The remaining factor $(C_{\kappa\lambda})_{ak,c}$ supplies the orthogonal columns of $F_{\kappa\lambda}$ indexed by $(\lambda,a)$. With $y^{\lambda\nu}_{e,\kappa}=(\mathcal T_{\lambda\nu}x^{\lambda\nu}_e)_\kappa$, the new map $(I\otimes U)WL_n(U)$ therefore has the form~\eqref{norm:expansion} with
\begin{equation}\label{norm:after}
 (B'_{\kappa\nu})_{fk;bc}
 =\sum_{\lambda:\lambda\nearrow\kappa}\sum_a
 (F_{\kappa\lambda})_{ck,a}\,y^{\lambda\nu}_{fba,\kappa}.
\end{equation}
Incompatible labels contribute zero. Appendix~\ref{app:normal-form} gives the contraction explicitly. Now fix $f,b$. In the pair of indices $(c,k)$ the columns of $F_{\kappa\lambda}$ indexed by $(\lambda,a)$ are orthonormal by Eq.~\eqref{eq:young-final-decoder}. Column orthogonality suffices even if the columns do not span the whole space. Taking the squared norm and summing over $f,b$ gives
\[
 w^{(n+1)}_{\kappa\nu}=\|B'_{\kappa\nu}\|_{\mathrm{HS}}^2
 =\sum_{\lambda,e}|y^{\lambda\nu}_{e,\kappa}|^2 .
\]
This is the propagation rule~\eqref{eq:physical-propagation}. The parents within each $y$ can interfere, while terms with distinct $(\lambda,e)$ add as probabilities. Each $\mathcal T_{\lambda\nu}$ is an isometry, so the total weight remains one.

In particular, the first call has only $\lambda=\nu=(1)$ and $\mu=\varnothing$. Allocation therefore fixes the sole Gram entry at one. Equation~\eqref{eq:cauchy-transport} gives weight $D_\kappa/d^2$ on each of $\kappa=(2),(1,1)$. Thus even an arbitrary first query yields the Bell weights in this expansion.

\emph{Recovery.}
Include the last known isometry in $L_N$. If the circuit is exact, its output is $\eta_U\otimes\phi$ up to a fixed swap, so the coefficient test in Proposition~\ref{prop:canonical-decoder} gives the terminal weights. By Eq.~\eqref{norm:program}, the occupied diagrams are precisely those with a nonzero coefficient in $\eta_U$.
\end{proof}
\subsection{Coefficient contraction for one query}\label{app:normal-form}
We verify Eq.~\eqref{norm:after} directly for the original circuit. The output of the known isometry $W$ has a query index $j$ and a memory index $f$. Substituting Eqs.~\eqref{eq:young-encoding} and~\eqref{norm:before} into Eq.~\eqref{norm:expansion} gives
\[
 \big[(I\otimes U)WL_n(U)\big]_{fk,i}
 =\sum_{\lambda,\mu,\nu}\sqrt{dD_\mu}
 \sum_{m,j,a,b,r}
 x^{\lambda\nu}_{fba,\mu}
 (C_{\nu\mu})_{mj,b}(C_{\lambda\mu})_{mi,r}
 (U_\lambda)_{ar}U_{kj}.
\]
The tensor product in the last two factors decomposes as
\[
 (U_\lambda)_{ar}U_{kj}
 =\sum_{\kappa,c,h}
 (C_{\kappa\lambda})_{ak,c}(U_\kappa)_{ch}
 (C_{\kappa\lambda})_{rj,h}.
\]
The contraction over $m,j,r$ vanishes unless $\nu\nearrow\kappa$. For a common child, Eq.~\eqref{eq:young-CG-contraction} gives
$\tau_{\kappa;\lambda\nu,\mu}(C_{\kappa\nu})_{bi,h}$. At level $n+1$ the coefficient of $(U_\kappa)_{ch}(C_{\kappa\nu})_{bi,h}$ is $\sqrt{dD_\nu}(B'_{\kappa\nu})_{fk;bc}$. The remaining factors satisfy
\[
 \sqrt{\frac{D_\mu}{D_\nu}}
 (C_{\kappa\lambda})_{ak,c}\,\tau_{\kappa;\lambda\nu,\mu}
 =(F_{\kappa\lambda})_{ck,a}(\mathcal T_{\lambda\nu})_{\kappa\mu}
\]
by Eqs.~\eqref{eq:young-final-decoder} and~\eqref{eq:physical-recoupling}. Summing first over $\mu$ gives $y^{\lambda\nu}_{fba,\kappa}$ and a subsequent sum over $\lambda,a$ yields Eq.~\eqref{norm:after}. The two norm calculations in the proof use orthogonality in $(m,j)$ before the call and $(c,k)$ after it. The ranges of the coefficient maps may overlap throughout.
\subsection{The best decoder and the best circuit}\label{app:early}

Fix the circuit through its first $q$ calls and optimize only the decoder. The residual channel is $\mathcal C_U\circ\mathcal U$, where $\mathcal C_U$ is the circuit's data channel and $\mathcal U$ acts by conjugation with $U$. Test it on half of a normalized Bell pair. The probability of recovering that pair is the entanglement fidelity.

\begin{boxtheorem}[Optimal decoding and optimal inversion at fixed query count]\label{thm:angle}
Fix $d\ge2$ and $q\ge1$. Let $\delta_q(d)$ be the minimum, over deterministic fixed-order circuits with $q$ unconditional forward calls, of
\[
 \sup_{U\in\U(d)}\tfrac12\|\mathcal C_U-\mathcal U^{-1}\|_\diamond .
\]
Here $\mathcal C_U$ is the data channel after tracing out memory. For a marked encoding, $F(w)$ below is the largest Bell recovery probability a decoder can guarantee for every $U$. Set $N=q+1$ and $r_{\lambda\mu}=D_\mu/(dD_\lambda)$. Then
\begin{equation}\label{eq:decoder-error}
 \delta_q(d)=1-\max_{w\in\mathcal W_N(d)} F(w),\qquad
 F(w)=\sum_\lambda\left(\sum_{\mu\nearrow\lambda}\sqrt{w_{\lambda\mu}r_{\lambda\mu}}\right)^2 .
\end{equation}
For a fixed marked encoding with weights $w$, the minimum worst-case error over decoders alone is $1-F(w)$. A single reciprocal decoder attains this value for every $U$. Optimizing the earlier queries amounts to maximizing $F$ over the reachable weights.
\end{boxtheorem}

\begin{proof}
\emph{A bound for any circuit.}
Include the final isometry in Eq.~\eqref{norm:expansion}. For fixed $\lambda,a$, the coefficient $R_{\lambda a}$ of the row $(U_\lambda)_{ab}$ is given by Eq.~\eqref{norm:terminal} even without exact recovery. Contracting the input and output data indices against the Bell pair gives $Z_{\lambda a}/d$, where $Z_{\lambda a}=\Tr_{\rm data} R_{\lambda a}$. Haar orthogonality therefore gives the average success probability
\[
 \overline F=\sum_{\lambda,a}\frac{\|Z_{\lambda a}\|_{\rm HS}^2}{d^2D_\lambda}.
\]
For a test matrix $V$ of unit Hilbert--Schmidt norm from the $b$ register to the environment, the partial trace in Appendix~\ref{app:decoder-weight-proof} gives
$\|(V\otimes I)F_{\lambda\mu}\|_{\rm HS}^2=D_\mu/D_\lambda$.
Pair Eq.~\eqref{norm:terminal} with $V\otimes I$, maximize over $V$, then take the Euclidean norm over $a$. The triangle inequality gives
\[
 \frac{(\sum_a\|Z_{\lambda a}\|_{\rm HS}^2)^{1/2}}{d\sqrt{D_\lambda}}
 \le\sum_\mu\sqrt{r_{\lambda\mu}}\,
        \left(\sum_a\|B_{\lambda\mu,a}\|_{\rm HS}^2\right)^{1/2}
 =\sum_\mu\sqrt{r_{\lambda\mu}w_{\lambda\mu}} .
\]
Thus $\overline F\le F(w)$. The failure probability of this one test, averaged over devices, lower bounds the worst-case half diamond distance. A known readout preserves the coefficient norms.

\emph{A matching channel without averaging.}
Condition on a diagram of mass $q_\lambda>0$. Write $p_\mu=w_{\lambda\mu}/q_\lambda$, $D=D_\lambda$ and $f_\lambda=\sum_\mu\sqrt{p_\mu r_{\lambda\mu}}$. Apply the concatenated isometry $[F_{\lambda\mu}]_\mu$ as in Eq.~\eqref{eq:young-exact-output}. Even for fewer than $d$ rows its columns are orthonormal. Omitting $U_\lambda$ on the discarded register $A$, the residual isometry is
\[
 \ket\phi\longmapsto (I_A\otimes H_{BG})\ket{\Phi_D}_{AB}\ket\phi_G,\qquad
 H=\sum_\mu\sqrt{p_\mu/r_{\lambda\mu}}\,F_{\lambda\mu}F_{\lambda\mu}^\dagger .
\]
Indeed each parent amplitude rescales the corresponding orthogonal projection. The omitted complement has amplitude zero. Irreducibility gives $\Tr_G H/d=f_\lambda I_B$, so projecting the data and reference onto the Bell state leaves $f_\lambda\ket{\Phi_D}_{AB}$. This gives Bell-test success $f_\lambda^2$ on the data and reference. In fact, the residual noise is isotropic. By Appendix~\ref{app:decoder-construction}, $H$ commutes with $\overline V_\lambda\otimes V$ for every $V\in\U(d)$. The input on $B$ is maximally mixed, so the residual channel commutes with every conjugation. Its normalized Choi state is scalar on the Bell line and on its orthogonal complement, the irreducible traceless subspace. Summing over the orthogonal diagram labels gives
\[
 J_{\rm res}=F(w)\Phi+\frac{1-F(w)}{d^2-1}(I-\Phi),\qquad
 \Phi=\ket{\Phi_d}\!\bra{\Phi_d}.
\]
The two terms describe a mixture of the identity and a uniform nonidentity Weyl error, since the $d^2$ Weyl operators generate an orthonormal Bell basis. The Bell test distinguishes those alternatives perfectly. Convexity therefore gives the matching upper bound $1-F(w)$. Theorem~\ref{norm:theorem} realizes every feasible $w$. The feasible blocks form a compact set since they are positive with total trace one per level.
\end{proof}

\paragraph{Repeated use of a fixed decoder.}
Suppose the same $d$-dimensional data register undergoes $m$ inversions of the same device, with arbitrary unitary gates on that register between inversions. We use the same intervening gates in both circuits and count their costs separately. Each invocation of the decoder above uses fresh memory, and the record is traced out. Write $e=1-F(w)$ and $a=1-d^{-2}$. The half diamond error relative to the ideal sequence is exactly
\begin{equation}\label{eq:repeat-error}
 e_m=a\left[1-\left(1-\frac{e}{a}\right)^m\right].
\end{equation}
Indeed the normalized Choi state above equals $\lambda\Phi+(1-\lambda)I/d^2$ with $\lambda=1-e/a$. Thus the implemented inverse is the ideal inverse followed by $X\mapsto\lambda X+(1-\lambda)\operatorname{Tr}(X)I/d$. This channel commutes with every unitary conjugation on the data. On the traceless part of the input the $m$ noise channels therefore act by multiplication by $\lambda^m$. The same Bell test gives Eq.~\eqref{eq:repeat-error}.

For $0\le e\le a$ we have $a(1-\exp(-me/a))\le e_m\le me$. In particular, the optimal single-use decoder of Theorem~\ref{thm:angle} at $q=d^2$ gives $e_m=\Theta(\min\{m\delta_{d^2}(d),1\})$ under fresh repetition as $d$ grows. Thus a fixed small error tolerance permits at most $O(d^{10})$ repetitions of this scheme, by the lower bound below.

At $d=3$, substituting the two certified endpoints below for $e=\delta_9(3)$ puts $e_{1000}$ between $0.19056$ and $0.19058$. The exact circuit in Section~\ref{sec:representation-reset} uses one additional call over the entire sequence if we keep the forward pairs. That comparison allows different memory use and counts no final reset. Equation~\eqref{eq:repeat-error} is specific to the stated implementation. It need not hold for correlated memory, extra interacting registers or a jointly optimized circuit.

For example, consider ordinary amplitude amplification with $m$ reflections about $U\ket0$ on the data register, each synthesized as $U(2\ket0\!\bra0-I)U^\dagger$. Let $\Pi_{\rm good}$ be the known success projector of rank $k$ and let $P_m$ be the ideal success probability. With fresh approximate inversions the observed probability is $k/d+\lambda^m(P_m-k/d)$, since only the traceless part changes. Using the exact circuit with a retained pair instead gives $P_m$ in $m(d^2+1)+2$ forward calls for $d\ge3$, counting the initial preparation, $m$ forward gates and $md^2+1$ calls for inversion. The repeated $d^2$-call implementation needs just one fewer call overall. These are costs of the two implementations, not lower bounds for amplitude amplification.

\paragraph{The last call changes the encoding.}
In each diagram the target amplitudes form a unit vector once we include the missing parent of content $-d$ with probability $1-\sum_\mu r_{\lambda\mu}$ if needed. The actual amplitude there is zero. The error is the average squared sine of the angle to this target. At $K$ the two amplitudes are fixed by Lemma~\ref{lem:square-prefix}. Writing $t=1/d^2$, the best error for this particular prefix is
\begin{equation}\label{eq:prefix-price}
 e_K(d)=1-\left(\sqrt{3/2}\,t+\sqrt{(1-t)(1-3t/2)}\right)^2
 =(\sqrt{3/2}-1)^2t+O(t^2).
\end{equation}
A change of basis at readout cannot close this angle. The extra call opens two output diagrams, each with its own target. If the call is unavailable, one should optimize the earlier interference for the stopping time.

\paragraph{How much does redesign help?}
We can optimize Eq.~\eqref{eq:decoder-error} over feasible weights by semidefinite programming. For each diagram include in the objective the term $v_\lambda^T Z_\lambda v_\lambda$, where $v_{\lambda\mu}=\sqrt{r_{\lambda\mu}}$, $Z_\lambda\succeq0$ and $\diag Z_\lambda=w_{\lambda\cdot}$. Positivity bounds each entry by the geometric mean of its diagonal entries, and the outer product of the square roots attains all bounds at once. At $q=d^2$ the following intervals use rational certificates. The final two columns are rounded. The similar ratios at $d=3,4$ do not determine the asymptotic exponent.
\begin{center}
\begin{tabular}{@{}c@{\qquad}l@{\qquad}c@{\qquad}c@{}}
\toprule
$d$ & Certified interval for $\delta_{d^2}(d)$ & $e_K(d)$ & $e_K(d)/\delta_{d^2}(d)$\\
\midrule
3 & $(0.000214457588,\,0.000214457594)$ & $0.006498$ & $30.30$\\
4 & $(0.000108108143,\,0.000108108465)$ & $0.003419$ & $31.62$\\
\bottomrule
\end{tabular}
\end{center}
The accompanying file \texttt{last.json} gives feasible allocations and a real potential $h_{\lambda\mu}$ on every edge. For the upper bound on fidelity check
\[
 \diag h_{\lambda\cdot}\succeq v_\lambda v_\lambda^T\quad(n=N),\qquad
 \diag_{\mu} h_{\lambda\mu}\succeq
 \mathcal T_{\lambda\nu}^T(\diag_{\kappa} h_{\kappa\nu})\mathcal T_{\lambda\nu}
 \quad(n<N),
\]
where the second inequality uses only common parents and children. Taking traces against the positive blocks telescopes to $F(w)\le\sum_\pm p_\pm h_\pm$ on the two Bell edges. Congruence by $\diag_\mu D_\mu^{-1/2}$ makes the conversion and terminal tests rational. For the opposite bound evaluate the primal score with each square root rounded down to 20 decimal places. The script \texttt{witness.py} checks both bounds using integer and rational arithmetic.

\subsection{A quantitative obstruction at the last call}\label{app:stability}

The exact converse excludes zero error at each dimension. To exclude exponentially small error as well, we need a quantitative bound. We obtain one by tracking a function of the content that detects both the motion of the first marks and the interference needed to reach the square.

\begin{boxtheorem}[The error one call below exact recovery]\label{thm:robust}
Let $\delta_q(d)$ denote the optimal worst-case half diamond distance from Theorem~\ref{thm:angle}. Let $e_K(d)$ be the error of the specific $d^2$-query prefix in Eq.~\eqref{eq:prefix-price}, with its best decoder. There is an absolute constant $c>0$ such that for every $d\ge3$,
\begin{equation}\label{eq:gap}
 c\,d^{-10}\le\delta_{d^2}(d)\le e_K(d),\qquad \delta_{d^2+1}(d)=0 .
\end{equation}
In particular, $\delta_{d^2}(d)=O(d^{-2})$ even though it is strictly positive in every such dimension.
\end{boxtheorem}
The lower bound allows joint optimization of all gates and the decoder. It rules out exponential accuracy with $d^2$ calls. Determining the power of $d$ remains open.

\begin{proof}
The upper bounds follow from Eq.~\eqref{eq:prefix-price} and Theorem~\ref{unif:upper}. Suppose along a sequence $d\to\infty$ that an optimal flow has $t=\sqrt{1-F(w)}=o(d^{-5})$. We show that reaching the square consumes almost all the available interference, leaving too little to move the first marks. All constants below are independent of the flow.

\paragraph{Two nonnegative costs.}
Set $L=128d$ and $g(a)=La^2/(L+a)$. For each conversion vector $x$ put
\[
 \alpha=u^Tx,\qquad s=u^T L(LI+\mathsf A)^{-1}x,\qquad
 P(x)=\frac{L|s|^2}{1+u^T(LI+\mathsf A)^{-1}u}.
\]
The function $g$ agrees with $a^2$ to leading order near zero and grows only linearly for large positive $a$. This limits the effect of small probabilities on distant cells. The denominator in $P$ lies between one and two since $\mathsf A\ge-dI$. With $y=\widehat T x$, Eq.~\eqref{sat:moments} gives the exact identity
\begin{equation}\label{eq:two-cost}
 y^\dagger g(\mathsf B)y-x^\dagger g(\mathsf A)x=L|\alpha|^2-P(x).
\end{equation}
Indeed $g(a)=La-L^2+L^3/(L+a)$, and the inverse of $LI+\mathsf A+uu^T$ differs from $(LI+\mathsf A)^{-1}$ by a single outer product. Scalar routes change neither statistic. Write $\Delta=\sum_x|\alpha|^2=\mathbb E_w a-1/d$. Let $g_0$ be the Bell average of $g$ and $g_K=L/(L+d)$ its ideal average at $K$. Then
\[
 \sum_x P(x)=b+L\Delta+g_K-\mathbb E_w g,\qquad
 b=g_0-g_K=\frac{d}{L+d}\frac{L^2}{L^2-1}(1-d^{-2})<1/128 .
\]

\paragraph{The cost of other final diagrams.}
Write $r$ for the joint target distribution with masses $q_\lambda r_{\lambda\mu}$, including the formal parent whenever needed. Equation~\eqref{eq:young-dimension-resolvent} includes this parent. Evaluate it at $-L$ and use the mean in Eq.~\eqref{eq:decoder-mean}, which follows from the same expansion. Hence $\mathbb E_r a=1/d$ and, writing $s_i=\lambda_i-i$,
\[
 \mathbb E_r[g\mid\lambda]=L/d-L^2+
 \frac{L^3}{d}\left[\prod_i(1+1/(L+s_i))-1\right].
\]
Let $\rho$ be the mass outside $K$ and $G=\mathbb E_r g-g_K$. Then $G\ge\rho$ for all sufficiently large $d$. To see this, balance the rows as in Theorem~\ref{sat:strict}. Each move decreases the log product by convexity of $\log(1+1/(L+s))$. The last move into $K$ must transfer a cell from row one or two to row $d$. Before it the two shifted lengths differ by at least $d$. The second derivative on this last interval is at least $2/(L+d+2)^3$, so the log product drops by at least $2(d-1)/(L+d+2)^3$. The product drops by at least as much. Multiplying by $L^3/d$ gives a lower bound tending to $2(128/129)^3>1$.

By Cauchy--Schwarz, a bounded statistic changes by at most its supremum norm times $2\|\sqrt w-\sqrt r\|_2$. The amplitude vectors satisfy $\|\sqrt w-\sqrt r\|_2^2=2\sum_\lambda q_\lambda(1-f_\lambda)\le2t^2$. Since $|a|\le d^2$ and $0\le g(a)\le2a^2$, we have $\Delta=O(d^2t)=o(d^{-3})$ and $|\mathbb E_w g-\mathbb E_r g|=O(d^4t)=o(d^{-1})$. We sharpen both estimates below.

\paragraph{How much must pass through the square?}
Let $m$ be the mass converted at $C=(d^{d-1},d-1)$ on the penultimate call. On $u^\perp$ this conversion has the Bell proportions on its two inputs and sends fraction $1-d^{-2}$ to content zero, by the first two moment identities. Indeed the input mean equals $1/d$ since the output contents are $0,d$ and the second moment is one. Its cost per unit mass is therefore $b$. Since $\|u\|^2=d$, projection onto $u^\perp$ removes squared norm $|\alpha|^2/d$ per vector and at most $\Delta/d$ in total. The output probabilities change by $O(\sqrt{\Delta/d})$. Since the quadratic form $P$ has operator norm at most $Ld$, the removed components have total cost at most $L\Delta$. The reverse triangle inequality gives
$\sqrt{\sum_{x\text{ at }C}P(x)}\ge\sqrt{b(m-\Delta_C/d)}-\sqrt{L\Delta}$, where $\Delta_C=\sum_{x\text{ at }C}|\alpha|^2$. Hence
\[
 p_0=(1-d^{-2})m+O(\sqrt{\Delta/d}),\qquad
 \sum_{x\text{ at }C}P(x)\ge bm-O(\sqrt{d\Delta}).
\]
Here $p_0$ is the mass sent into the square. As in the exact proof, only this mass can reach the zero mark of $K$ by a scalar route.

There is one other way to reach that mark, a last conversion at $B=(d+1,d^{d-2},d-1)$. Call its zero output mass $z$ and its other output mass $\ell$. The output vector satisfies $v^T y=\alpha$ with $v_\kappa=\sqrt{D_\kappa/D_B}$. Since $\|v\|^2=d$ and $v_K^2=d/(d^2-1)$, Cauchy--Schwarz gives $z\le2d\Delta+2d^2\ell$. The other two children have small ideal probability on the edge coming from $B$. Their dimensions are $d[d(d\pm1)/2-1]$ by the Weyl formula, so each conditional probability is at most $4/d^2$. Thus
\[
 \ell\le 8\rho/d^2+4t^2,\qquad
 (1-\rho)(1-d^{-2})-O(t)\le w_{K,B}\le p_0+z .
\]
Substitution gives $2d^2\ell\le16\rho+8d^2t^2$. Thus the small conditional probabilities cancel the factor $d^2$ in the bound on $z$. Moving the contribution of $m$ to the left and dividing by $1-d^{-2}$ gives $1-m\le32\rho+O(t+\sqrt{d\Delta}+d^2t^2)$ for large $d$.

\paragraph{What remains for moving the first marks?}
Write $P_*$ for the sum of $P$ outside the penultimate conversion at $C$. Subtracting its cost and using $32b<1/4$ yields
\[
 P_*+\tfrac34G\le O\left(\sqrt{d\Delta}+t+d^2t^2+
                  |\mathbb E_w g-\mathbb E_r g|\right).
\]
The coarse estimates already give $G=o(1/d)$. This bounds $\mathbb E_r a^2$ by a constant. Indeed the contribution at $K$ is at most one, and off $K$ use $a^2\le(1+d^2/L)g(a)$ and $\mathbb E_r[g\,;\lambda\ne K]=G+\rho g_K$. Cauchy--Schwarz applied to the entrywise identity $w-r=2\sqrt r(\sqrt w-\sqrt r)+(\sqrt w-\sqrt r)^2$ now gives
\[
 \Delta=O(t+d^2t^2),\qquad
 |\mathbb E_w g-\mathbb E_r g|=O(dt+d^3t^2),
\]
where $g(a)\le 2L|a|$ gives $\mathbb E_r g^2=O(d^2)$ for the cross term and $\max g=O(d^3)$ for the squared difference. With $t=o(d^{-5})$ we have $\Delta=o(d^{-5})$, hence $\sqrt{d\Delta}=o(d^{-2})$ and $L\Delta=o(d^{-4})$. Dropping the nonnegative $G$ term now gives $P_*+L\Delta=o(d^{-2})$.

Yet almost all the initial mass must leave cells $(1,2)$ and $(2,1)$, neither of which is removable in $K$. If $(1,2)$ is removable the first row has length two and all later rows have length at most one. If $(2,1)$ is removable the second row has length one and the third is empty. Either hook has at most two physical parents. For the original cell of content $a=\pm1$ let $c$ denote the other content. It has opposite sign and $|c|\ge1$. Eliminating the other amplitude gives
\[
 u_a x_a=\frac{L+a}{L(c-a)}\big[(L+c)s-L\alpha\big].
\]
Since $|c-a|=1+|c|$, both coefficients are $O(L)$ uniformly, and $u_a^2\ge1/d$ by dimension branching. For a single parent use $\alpha$ alone. Since $P(x)\ge L|s|^2/2$, we obtain $|x_a|^2\le O(d^2)[P(x)+L|\alpha|^2]$. These conversions all occur outside $C$. Scalar routes preserve the marked cell. The two cells start with total mass one and end with at most $\rho$, so conversions must remove at least $1-\rho$ even if some mass returns. Summing over flags gives $1-\rho\le O(d^2)(P_*+L\Delta)=o(1)$, a contradiction. The finitely many smaller dimensions have positive minima by compactness and Theorem~\ref{sat:strict}.
\end{proof}
\section{Coefficient calculations for the ordinary inverter}\label{app:ordinary-growth}

\subsection{Proof of Lemma~\ref{lem:square-prefix}}

\begin{proof}
\emph{The invariant.}
At $K$ the second moment is $d^2w(d)$, which also equals $d$ times the mean. At Bell initialization both quantities equal one. We will preserve this relation at intermediate levels by imposing it separately on each pair of contents $\pm s$. Write $w(a)$ for the total weight at content $a$ across all diagrams, $p_s=w(+s)+w(-s)$ for $s>0$ and $p_0=w(0)$. Solving $ds[w(+s)-w(-s)]=s^2p_s$ gives
\begin{equation}\label{unif:moment}
 w(\pm s)=\tfrac12(1\pm s/d)p_s\quad(s>0),\qquad
 \sum_{s=0}^d s^2p_s=d\sum_a a\,w(a).
\end{equation}
All contents through $K$ satisfy $|a|\le d$, and at $s=d$ only $+d$ is physical. Scalar routes preserve the split if we divide the weights of the two marks in the same proportions. To preserve the split in a conversion on $\lambda$, write $\lambda-a$ and $\lambda+b$ for the parent and child at removable content $a$ and addable content $b$. For one flag with input amplitudes $x_a$, absorb the parent dimension factors in Eq.~\eqref{eq:cauchy-transport} into residues,
\[
 r_a=\sqrt{dD_{\lambda-a}/D_\lambda}\,x_a,\qquad
 R(z)=\sum_a\frac{r_a}{z-a},\qquad
 (T_\lambda x)_b=\sqrt{\frac{D_{\lambda+b}}{dD_\lambda}}R(b).
\]
These same residues determine the change in $d$ times the mean content. By Eq.~\eqref{eq:rank-one-transport} the change is $|\sum_a r_a|^2$, summed over flags. To preserve the second moment under the split~\eqref{unif:moment}, it therefore suffices to take residues summing to zero on each flag.

To see how to pair the residues, put
\[
 G(z)=\frac{\prod_a(z-a)}{\prod_b(z-b)},\qquad
 P(b)=\mathop{\rm Res}_{z=b}G(z).
\]
Use every addable corner in the denominator, including the formal corner of content $-d$ when $\lambda$ has $d$ rows. Write $w(a),w'(b)$ locally for the input and output weights of one flag. The dimension ratios in Appendix~\ref{unif:weights} give
\begin{equation}\label{unif:residues}
 w(a)=(1+a/d)[-G'(a)]|r_a|^2,\qquad
 w'(b)=(1+b/d)P(b)|R(b)|^2 .
\end{equation}
To enforce the same split at the output, we want $P(b)=P(-b)$. Transposition of a diagram negates the contents of its corners, so we choose self-transpose diagrams for all conversions before $K$. Then $G$ is odd and $P(b)=P(-b)$. Equal residue magnitudes at opposite inputs give the desired split. An even or odd $R$ preserves it at the output, with $p'_s=2P(s)|R(s)|^2$ for $s>0$, including $s=d$.

\paragraph{The closing conversion at side $M$.}
To reach $K$ we grow squares of side $M=3,\dots,d$ in stages. We carry a pair of marks from one stage to the next at $(M-1,M)$ and $(M,M-1)$. Both cells are removable in the square with corner $(M,M)$ missing. To make either mark in one conversion, leave both cells vacant as well. The resulting diagram $T_M=(M^{M-2},M-1,M-2)$ has removable contents $2,0,-2$. Its addable cells give exactly the inner pair at $\pm1$ and the outer pair at $\pm M$, with only $+M$ physical when $M=d$. Any weight already at absolute content $M$ bypasses this closing conversion.

We seek a single flag that uses the input at zero and preserves the second moment. Within our parity construction the simple pole at zero rules out an even $R$, so we take $R$ odd. Then the residues at $\pm2$ are equal, say $r$, so the zero-sum condition forces the middle residue to be $-2r$. Thus $R(z)=8r/[z(z^2-4)]$. Put $W_s=M^2-s^2$. Since
\[
 G(z)=\frac{z(z^2-4)}{(z^2-1)(z^2-M^2)},\qquad
 -G'(0)=\frac4{M^2},\qquad -G'(2)=\frac8{3(M^2-4)},
\]
Eq.~\eqref{unif:residues} gives $W_0p_0=16|r|^2$ and $W_2p_2=16|r|^2/3$. At the first stage we send all the weight to $T_3=(3,2,1)$. Then $W_0p_0=3W_2p_2$ reads $9(1-p_2)=15p_2$. Hence $p_2=3/8$ and the second moment is $4p_2=3/2$. This is the origin of the factor $3/2$ in the target at $K$.

For larger squares the bypassed weight is unknown. Subtracting the second moment from $M^2$ times the total probability eliminates it because $W_M=0$. Thus $W_2p_2+W_0p_0=Z$, where $Z=M^2-3/2$. The ratio $W_0p_0=3W_2p_2$ therefore fixes a single target at each stage,
\begin{equation}\label{unif:junction}
 \frac{W_2p_2}{Z}=\frac14
 \qquad\Longleftrightarrow\qquad
 p_2=J_M:=\frac{M^2-3/2}{4(M^2-4)} .
\end{equation}
After this conversion only absolute contents $1$ and $M$ remain. The total outer probability $m_M$, including the bypassed weight, follows from the second moment even though the marks can occupy different diagrams,
\begin{equation}\label{unif:invariant}
 (1-m_M)+M^2m_M=\tfrac32,\qquad m_M=\frac1{2(M^2-1)} .
\end{equation}

\paragraph{Initialization at side three.}
Route the Bell weights~\eqref{eq:young-initial} to $(2,1)$. For the residue Gram matrix $\Gamma=\sum_e r_e r_e^\dagger$ in order $(1,-1)$, the input weights and $-G'(\pm1)=2/3$ force both diagonal entries to equal $3/4$. To raise the second moment from $1$ to $3/2$, the sum of all entries must equal $1/2$. This fixes the real part of the off-diagonal entry at $(1/2-2\cdot3/4)/2=-1/2$. Choose
\[
 \Gamma=\begin{pmatrix}3/4&-1/2\\-1/2&3/4\end{pmatrix}.
\]
The eigenvectors $(1,\pm1)$ have eigenvalues $1/4,5/4$ and give two flags with odd and even $R$, respectively. The outgoing absolute contents are $2$ and $0$, so $4p_2=3/2$ and $p_0=5/8$. On each branch the mark occupies one of the three corners of $T_3$. Scalar routes add the other two cells. Applying the closing conversion now gives Eq.~\eqref{unif:invariant} for $M=3$.

\paragraph{Routing from side $L$ to side $M=L+1$.}
Suppose $3\le L<d$ and the stage of side $L$ has produced the weights in Eq.~\eqref{unif:invariant}. To supply marks of absolute content $2$ at $T_M$, we move the outer pair at $(1,M),(M,1)$ along the new column and row, one step at a time. For a conversion to act on the pair at $(j,M),(M,j)$ together with the old inner pair at $(L-1,L),(L,L-1)$, all four cells must be removable. Start with the $L\times L$ square missing $(L,L)$ and extend its first $j$ rows and columns by one cell. The resulting meeting diagram and the absolute content of the moving pair are
\[
 B_{L,j}=(M^j,L^{L-j-1},L-1,j),\qquad s=M-j,\qquad 1\le j\le L-2 .
\]
The bound $j\le L-2$ keeps the old inner marks removable (Fig.~\ref{fig:square-stage}). At each meeting we use a share of their weight. The addable cell $(L,L)$ supplies the central mark of $T_M$. The next two cells $(j+1,M),(M,j+1)$ have contents $\pm(s-1)$. These two marks continue to the next meeting until $s=3$, when they become the two remaining marks of $T_M$. All other outputs have absolute content $M$ and bypass the remaining meetings. Together with the outer marks produced at $T_M$, they go to $B_{M,1}$ if $M<d$. For $M=d$ the only outer content is $+d$, and its weight goes to $K$.

Each destination contains its source and retains the marked cell as a removable corner. Add the missing cells in row order. At each step, deleting the mark before or after the addition gives a partition, hence the two orders define a scalar route. In particular, we can use these routes to carry part of the weight of the old inner pair to any chosen meeting. All paths to a diagram arrive at the same level. When paths reach the same edge, their weights add and can be split again according to Eqs.~\eqref{eq:physical-allocation} and~\eqref{eq:physical-propagation}.

\begin{figure}[!htbp]
\centering
\begin{tikzpicture}[x=.59cm,y=-.59cm,font=\footnotesize\sffamily,>=Stealth]
\foreach \off/\titletext in {0/{Incoming marks},11/{Possible new marks}}{
\begin{scope}[shift={(\off,0)}]
\node[font=\small\sffamily\bfseries,ink] at (4.5,.25){\titletext};
\foreach \row/\len in {1/6,2/6,3/5,4/5,5/4,6/2}{
 \foreach \col in {1,...,\len}{\draw[gray!70] (\col,\row) rectangle ++(1,1);}}
\end{scope}}
\foreach \x/\y/\val/\cl in {5/4/+1/ink,4/5/-1/ink,6/2/+4/rust,2/6/-4/rust,17/3/+3/rust,14/6/-3/rust,16/5/0/teal,18/1/+6/ink,12/7/-6/ink}{
\filldraw[fill=\cl!10,draw=\cl,thick] (\x,\y) rectangle ++(1,1);
\node[text=\cl] at (\x+.5,\y+.5) {$\val$};}
\draw[->,thick,ink] (7.6,3.9)--(11.42,3.9) node[midway,above]{One query};
\node[align=left,anchor=west] at (19.45,3.85) {$\pm3$ \quad Continue\\[6pt]$0$ \qquad Close\\[6pt]$\pm6$ \quad Bypass};
\end{tikzpicture}
\caption{One conversion at $B_{5,2}=(6,6,5,5,4,2)$ for $d\ge7$. Each branch adds only one of the highlighted output cells. Contents $\pm3$ move on to the next meeting, zero goes to $T_6$, and $\pm6$ bypass the remaining meetings. At $d=6$ the seventh row is forbidden and the $-6$ output disappears.}
\label{fig:square-stage}
\end{figure}
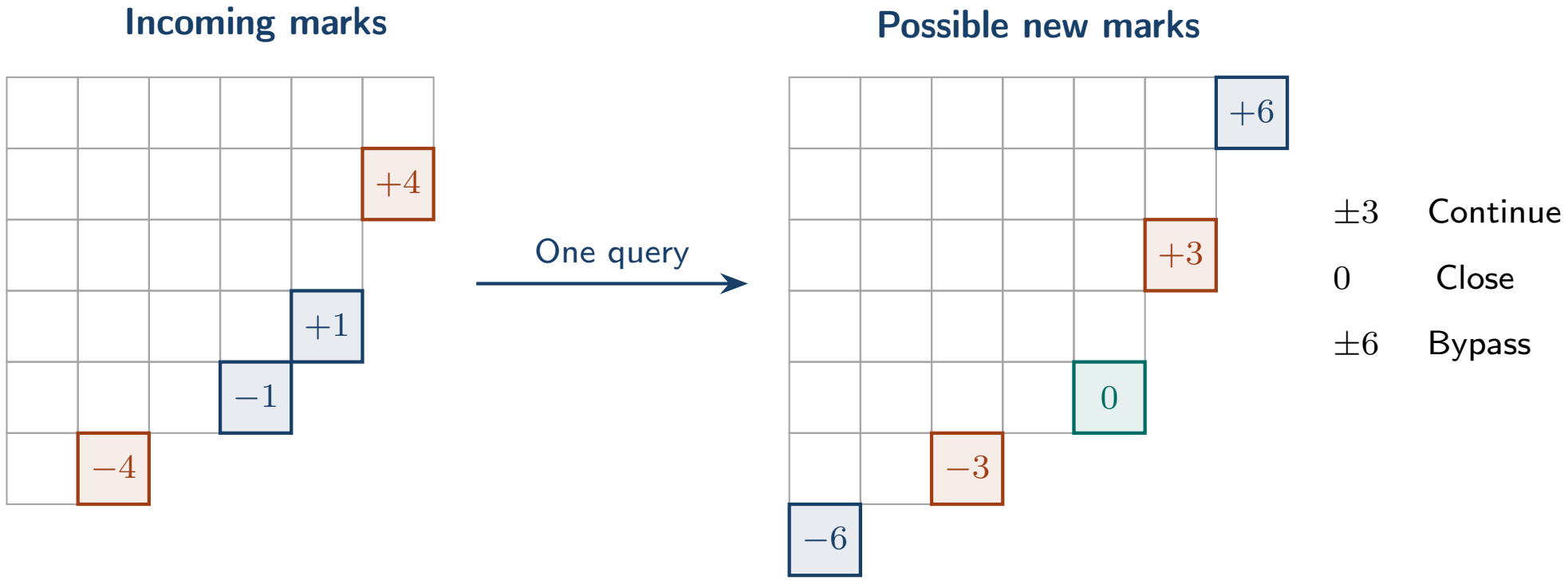

\paragraph{One phase per stage.}
At each meeting we must choose how much of the inner weight $1-m_L$ to use and what phase to assign to the corresponding amplitude. To vary the two input magnitudes independently while keeping the residue sum zero, cancel the residues within each pair. Write them as $(r,-r,-t,t)$ in order $(1,-1,s,-s)$. Then $R$ is even. Let $p_s$ be the moving weight and $\alpha_s$ the share of the inner weight used here. Scale both by the same factors that removed the bypassed weight in Eq.~\eqref{unif:junction}. Choose $v_s,u_s$ with the phases of $t,r$, respectively, and magnitudes
\[
 |v_s|^2=W_sp_s/Z,\qquad |u_s|^2=W_1\alpha_s/Z .
\]
Initially $p_L=m_L$ and $\sum_s\alpha_s=1-m_L$, so $|v_L|^2+\sum_s|u_s|^2=1$. Each meeting preserves the scaled norm because it conserves both probability and the second moment. Since $W_M=0$, only two outputs contribute, at absolute contents $h=s-1$ and zero. Choose output phases from $R(h)$ and $R(0)$, respectively. In these coordinates the map is linear with real coefficients and preserves the norm for every $r,t$, hence is orthogonal.

To find its first row, choose the input that sends zero amplitude to the center. The equation $R(0)=2t/s-2r=0$ gives $t=sr$. Substituting this ratio in the scaled amplitudes yields $|v_s/u_s|^2=s^2(h^2-1)/(s^2-h^2)$ (Appendix~\ref{unif:transfer}). Both coefficients of $R(h)$ are positive, so normalizing this input gives the first row,
\begin{equation}\label{unif:amp}
 v_{s-1}=c_s v_s+q_s u_s,\qquad
 c_s^2=\frac{f(s-1)}{f(s)},\quad q_s^2=1-c_s^2,\quad f(s)=1-1/s^2,
\end{equation}
where $c_s,q_s>0$. Known gates can assign the resulting phase at the next meeting.

Set $P_s=\prod_{t=3}^{s-1}c_t=\sqrt{f(2)/f(s-1)}$, $C=P_{L+1}$ and $b_s=P_s q_s$. As $b_s^2=P_s^2-P_{s+1}^2$, iteration gives
\[
 v_2=Cv_L+\sum_{s=3}^L b_su_s,\qquad
 C^2=\frac{f(2)}{f(L)},\qquad Q^2:=\sum_{s=3}^L b_s^2=1-C^2 .
\]

Fix $v_L=\sqrt\delta$ with $\delta=W_Lm_L/Z$ and take $Q>0$. The remaining amplitudes obey $\sum_s|u_s|^2=1-\delta$. By Cauchy--Schwarz their contribution to $v_2$ has modulus at most $Q\sqrt{1-\delta}$. Choosing the amplitudes to attain this bound leaves just one phase to determine. Thus $u_s=(b_s/Q)e^{i\theta}\sqrt{1-\delta}$, which gives the allocation $\alpha_s=(1-m_L)b_s^2/Q^2$. Equation~\eqref{unif:junction} requires $|v_2|^2=1/4$. Expanding the square fixes the cosine of the relative phase,
\begin{equation}\label{unif:maximum}
 v_2=C\sqrt\delta+Qe^{i\theta}\sqrt{1-\delta},\qquad
 \cos\theta=\frac{1/4-C^2\delta-Q^2(1-\delta)}{2CQ\sqrt{\delta(1-\delta)}} .
\end{equation}
Such a phase exists precisely when $1/2$ lies between $|C\sqrt\delta-Q\sqrt{1-\delta}|$ and $C\sqrt\delta+Q\sqrt{1-\delta}$. Appendix~\ref{unif:rational} proves these inequalities for every $L\ge3$ and shows that the real parts of the residue Gram matrices are rational. Since the conversion matrices are real, these real parts give the same probabilities. This completes the induction.

For instance, $d=4$ requires one meeting at $(4,3,2,1)$. Substituting $L=3$, $M=4$ gives $\delta=7/232$, $C^2=27/32$ and $\cos\theta=271/(45\sqrt{105})$. The target $p_2=J_4=29/96$ fixes $p_0=3W_2p_2/W_0=87/128$ and leaves $p_4=7/384$. Closing at $(4,4,3,2)$ gives $m_4=1/30$ on $+4$.

\paragraph{Collecting the weights at $K$.}
At side $d$ use scalar routes to reach $(d^{d-1},d-1)$ while keeping each inner mark in place. There the split~\eqref{unif:moment} and the evenness of $G'$ in Eq.~\eqref{unif:residues} give equal residue magnitudes. Choose opposite signs to preserve the second moment. The only physical child contents are $0,d$. Collect both outputs and the old outer weight at $K$ by scalar routes. Equation~\eqref{unif:moment} and conservation of the second moment give $d^2w(d)=3/2$. Reaching $K$ costs $|K|-1=d^2$ calls. For $d=3$ there are no intermediate meetings, and call nine gives weights $1/6,5/6$ at $(4,3,3)$.

This proves the lemma. The rational data are given in Appendix~\ref{unif:rational}.
\end{proof}

\subsection{Dimension factors and physical probabilities}\label{unif:weights}
Cancelling consecutive factors in Eq.~\eqref{eq:young-dimension-resolvent} gives $P_\lambda(z)/P_\lambda(z-1)=(z+d)G(z)$. Taking residues of this function and its reciprocal yields, on physical edges,
\[
 \frac{D_{\lambda+b}}{D_\lambda}=(d+b)P(b),\qquad
 \frac{D_{\lambda-a}}{D_\lambda}=\frac1{(d+a)[-G'(a)]}.
\]
Substitution in Eq.~\eqref{eq:cauchy-transport} gives $(T_\lambda x)_b=\sqrt{(1+b/d)P(b)}R(b)$ and proves Eq.~\eqref{unif:residues}. When $\lambda$ has $d$ rows, the factor $z+d$ cancels the pole of $G$ at $-d$. There is no corresponding physical output.

\subsection{The two-dimensional map at a meeting}\label{unif:transfer}
At $B_{L,M-s}$ put $h=s-1$. For residues $(r,-r,-t,t)$ on $(1,-1,s,-s)$,
\[
 G(z)=\frac{(z^2-1)(z^2-s^2)}{z(z^2-h^2)(z^2-M^2)},\qquad
 R(h)=\frac{2r}{h^2-1}+\frac{2st}{s^2-h^2}.
\]
Equation~\eqref{unif:residues} gives the normalized inputs
\[
 v_s=2\sqrt{\frac{s^2-1}{Z(s^2-h^2)}}\,t,\qquad
 u_s=2\sqrt{\frac{s^2-1}{Z(h^2-1)}}\,r .
\]
The moving and central outputs in these coordinates are
$\sqrt{2W_hP(h)/Z}\,R(h)$ and $\sqrt{W_0P(0)/Z}\,R(0)$. Their squared magnitudes sum to $|v_s|^2+|u_s|^2$ for all $t,r$. This follows from conservation of probability and of the second moment, since $W_M=0$. The map is real and hence orthogonal. Its positive first row $(c_s,q_s)$ is parallel to the input vector that gives zero in the second output. As $R(0)=2t/s-2r$, this occurs at $t=sr$, giving
\[
 \frac{c_s^2}{q_s^2}=\frac{s^2(h^2-1)}{s^2-h^2},\qquad
 c_s^2=\frac{s^2(h^2-1)}{h^2(s^2-1)}=\frac{f(h)}{f(s)} .
\]
This proves Eq.~\eqref{unif:amp}. In physical probabilities the two transmission fractions in the recurrence are $c_s^2W_s/W_h$ and $q_s^2W_1/W_h$.

\subsection{Phase feasibility and rational Gram matrices}\label{unif:rational}
Complete $(C,Q)$ to the orthogonal matrix $\left(\begin{smallmatrix}C&Q\\Q&-C\end{smallmatrix}\right)$, which is its own inverse. To realize $|v_2|=1/2$, apply the inverse to two output amplitudes of magnitudes $1/2,\sqrt3/2$. By varying their relative phase, we can give the first input amplitude any magnitude between $(C-\sqrt3Q)/2$ and $(C+\sqrt3Q)/2$. To locate the desired magnitude in this interval, write $a=1/(L^2-1)\le1/8$. Then
\[
 C^2=\tfrac34(1+a),\qquad Q^2=\tfrac14(1-3a),\qquad
 \delta=a\,\frac{2L+1}{2M^2-3}.
\]
Thus $C>\sqrt3Q$ and $a^2<\delta<a$, since $(2L+1)(L^2-1)-(2M^2-3)=L(2L+3)(L-2)>0$ and $M=L+1$. Put $D=\sqrt{1+a}+\sqrt{1-3a}>1+3/4>\sqrt3$. Rationalizing the smaller endpoint gives
\[
 \frac{C-\sqrt3Q}{2}=\frac{\sqrt3\,a}{D}
 <a<\sqrt\delta<\sqrt a<\frac34
 <\frac{\sqrt3D}{4}=\frac{C+\sqrt3Q}{2}.
\]
A common phase makes the first input $\sqrt\delta$. The second then has magnitude $\sqrt{1-\delta}$, proving feasibility in Eq.~\eqref{unif:maximum}.

For the rational construction put $X=C^2\delta$, $Y=Q^2(1-\delta)$ and $\kappa_s=\sum_{t=s}^L b_t^2/Q^2$. Iterating Eq.~\eqref{unif:amp} down to $s$ gives $P_sv_{s-1}=\sqrt X+\kappa_s e^{i\theta}\sqrt Y$, whence
\[
 p_{s-1}=\frac{Z}{W_{s-1}P_s^2}
 \big[X+\kappa_s(1/4-X-Y)+\kappa_s^2Y\big].
\]
All quantities on the right are rational. The inputs determine $|r|^2,|t|^2$ by Eq.~\eqref{unif:residues}, and $p_{s-1}=2P(h)|R(h)|^2$ fixes $\operatorname{Re}(r\overline t)$ by a rational linear equation with nonzero coefficient. The real part of the residue Gram matrix is positive semidefinite and gives the same probabilities because the conversion matrix is real. The closing and collection residues have fixed real ratios and rational squared magnitudes.

Multiplying the residue Gram matrix by $D_\lambda/d$ gives the dimension-weighted matrix $Y_{\lambda\lambda}$ of Eq.~\eqref{eq:physical-gram-coordinates}. At $K$ the parent dimensions are $1$ and $d^2-1$, giving
\[
 Y_{KK}=\frac1{2d^2}\begin{pmatrix}3&-1\\-1&d^2-1\end{pmatrix}.
\]
One can store $Y_{\lambda\lambda}/D_\lambda$ for each conversion. If the compiler writes this matrix as $\sum_e z_e z_e^\dagger$, the factors of $Y_{\lambda\lambda}$ are $\ell_e=\sqrt{D_\lambda}\,z_e$. By Eq.~\eqref{eq:physical-gram-coordinates}, the physical amplitude from parent $\mu$ is therefore $x_{e,\mu}=\sqrt{D_\lambda/D_\mu}\,z_{e,\mu}$. The gate amplitudes can therefore involve square roots even when the stored entries are rational.

\section{Computing the phases for a binomial window}\label{app:window-phases}

The incoming weights prescribe the moduli of residues, while the outgoing weights prescribe the moduli of function values. Both conditions become interpolation constraints on $|h|^2$. We solve for this real polynomial before choosing the phases of $h$.
\subsection{Proof of Lemma~\ref{win:phase-lemma}}

\begin{proof}
As at the central query, write the Cauchy sum as a rational function. For input $x$, put $A(z)=\prod_{a\in\mathcal O}(z-a)$ and introduce a normalization constant $N>0$ by writing
\[
 \sum_{a\in\mathcal O}\frac{\sqrt{D_{\mu_a}}\,x_a}{z-a}
    =N\frac{h(z)}{A(z)} .
\]
Clearing the $m$ denominators gives $\deg h\le m-1$. Conversely, starting with any nonzero $h$ of degree at most $m-1$, take residues at $a$ to obtain the input amplitudes. Evaluating at $b$ gives the outputs by Eq.~\eqref{eq:cauchy-transport}. Explicitly,
\begin{equation}\label{win:node-amplitudes}
 x_a=\frac{N h(a)}{A'(a)\sqrt{D_{\mu_a}}},\qquad
 y_b=\frac{N\sqrt{D_{\kappa_b}}}{D_\lambda}\frac{h(b)}{A(b)},
\end{equation}
where the overall constant normalizes $x$. The probabilities depend only on $F(t)=|h(t)|^2$ for real $t$. At an input or output node $j$ the dimension factors simplify to give the same formula (derived in the next subsection),
\begin{equation}\label{win:mass}
 \frac{N^2}{D_\lambda}\frac{(d+j)F(j)}{(m+j)!(m-j)!}.
\end{equation}
To turn this expression into the desired weight, use
\[
 \binom{2d-1}{d-j}=\frac{d+j}{2d}\binom{2d}{d+j}.
\]
Canceling $d+j$ in Eq.~\eqref{win:mass} fixes $F(j)$ up to a common factor on each window. The two windows must each have mass one. Since $B_j=\binom{2d}{d+j}$ is even in $j$, the sum of $(d+j)B_j$ on either window equals $d$ times the sum of $B_j$. Thus fixing the input scale determines the output scale $r$. The interpolation data are
\begin{equation}\label{win:interpolation}
 \begin{gathered}
 B_j=\binom{2d}{d+j},\qquad G_j=\frac{(m+j)!(m-j)!}{(d+j)!(d-j)!},\qquad
 r=\frac{\sum_{a\in\mathcal O}B_a}{\sum_{b\in\mathcal E}B_b},\\
 F(a)=G_a\quad(a\in\mathcal O),\qquad F(b)=rG_b\quad(b\in\mathcal E).
 \end{gathered}
\end{equation}
There are $2m+1$ prescribed values for a polynomial of degree at most $2m-2$. Symmetry and normalization supply the two extra constraints. Indeed the interpolant of degree at most $2m$ is even by symmetry. By the Lagrange formula its coefficient of $z^{2m}$ is
\[
 \sum_{j=-m}^m\frac{(-1)^{m-j}F(j)}{(m+j)!(m-j)!}
   =\frac{r\sum_{b\in\mathcal E}B_b-\sum_{a\in\mathcal O}B_a}{(2d)!}=0 .
\]
Hence $\deg F\le 2m-2$. The degree bound makes this interpolation unique. If $F$ were negative even at one real point between the prescribed nodes, no choice of phases could realize these weights in a single conversion. Indeed $h(z)\overline{h(\bar z)}$ would have the same values and degree bound as $F$, yet would be nonnegative on the real line.

Lemma~\ref{win:positivity} rules this out in two steps. Inside the window, the full binomial row gives a rational function of known sign. The omitted tail and the normalization correction together are smaller in magnitude than that function. Outside the window, pairing opposite nodes reduces the sign test to a divided difference of a function with positive derivatives. Taking one root
from each conjugate pair, with multiplicity, and the positive square
root of the leading coefficient gives $h$ with $F(t)=|h(t)|^2$.
Apply the input phases $\operatorname{sgn}(A'(a))h(a)/|h(a)|$
and remove the output phases by a known diagonal gate.

On the branch that first extends row $j$, extend the remaining rows
in increasing order. The initial lengths $k-1,\ldots,0$ differ by one,
so extending any subset preserves the partition, including after
removing the mark in row $j$. Each step is therefore a scalar route.
\end{proof}

\subsection{Dimension factors on the interpolation nodes}
Use the notation of Lemma~\ref{win:phase-lemma}, with $m=k-1$.
Set $E(z)=\prod_{b\in\mathcal E}(z-b)$ and
$\Omega(z)=A(z)E(z)=\prod_{j=-m}^m(z-j)$. Cancelling consecutive
factors in Eq.~\eqref{eq:young-dimension-resolvent} gives
\[
 \frac{P_\lambda(z)}{P_\lambda(z-1)}=(z+d)\frac{A(z)}{E(z)} .
\]
Taking residues of this function and its reciprocal yields
\[
 \frac{D_{\kappa_b}}{D_\lambda}=(d+b)\frac{A(b)}{E'(b)},\qquad
 \frac{D_{\mu_a}}{D_\lambda}=-\frac{E(a)}{(d+a)A'(a)} .
\]
In Eq.~\eqref{win:node-amplitudes} the two cases thus have the
same squared modulus~\eqref{win:mass}, since
$\Omega'(j)=(-1)^{m-j}(m+j)!(m-j)!$ is negative on $\mathcal O$
and positive on $\mathcal E$. For a fixed even $F$, symmetry of each
window shows that changing dimension from $k$ to $d$ multiplies its
normalized weight at $j$ by $k(d+j)/[d(k+j)]$.

\subsection{Positivity of the phase polynomial}
\begin{boxlemma}[A polynomial of the required degree for phase synthesis]\label{win:positivity}
For integers $3\le k\le d$, let $m=k-1$. The interpolant of degree at most $2m$ in
Eq.~\eqref{win:interpolation} has degree at most $2m-2$ and is strictly
positive on $\mathbb R$. Consequently it equals $|h(t)|^2$ for real $t$, where $h$ is a complex polynomial of degree at most $m-1$ obtained by taking one root from each conjugate pair and the positive square root of the leading coefficient.
\end{boxlemma}
\begin{proof}
Let $s_j=(-1)^{m-j}$ and, for $j\in\mathcal E$,
$p_j=B_j/\sum_{i\in\mathcal E}B_i$. Pascal's identity gives
\[
 C=\sum_{j=-m}^m s_jB_j=2\binom{2d-1}{d+m}
   =(1-m/d)B_m=(1-r)\sum_{j\in\mathcal E}B_j .
\]
Thus $0<C<B_m$. Lagrange interpolation gives
\[
 F(z)=\frac{\Omega(z)H(z)}{(2d)!},\qquad
 H(z)=\sum_{j=-m}^m\frac{s_j B_j}{z-j}
     -C\sum_{j\in\mathcal E}\frac{p_j}{z-j}.
\]
The residues of $H$ have zero sum and, by symmetry, zero first moment.
Hence $H(z)=O(z^{-3})$ at infinity, giving the degree bound.
By symmetry of the interpolation data, $F$ is even, and its values at all nodes are positive.

\emph{Between nodes.}
Let $0<z<m$ be nonintegral. Extend the first sum in $H$ to
$-d\le j\le d$, writing $T$ for the added terms and
$P=\sum_{j\in\mathcal E}p_j/(z-j)$. Partial fractions give
\[
 H=H_0-T-CP,\qquad
 H_0=\frac{(-1)^{d-m}(2d)!}{\prod_{j=-d}^d(z-j)} .
\]
Each extra pair of factors $z^2-j^2$ is negative, so $H_0$ has the
sign of $\Omega$. Let $\ell$ be a nearest integer to $z$,
$\eta=z-\ell$ and $e=|\eta|\in(0,1/2]$. Pairing about $\ell$ gives
\[
 \left|\prod_{j=-d}^d(z-j)\right|
 =e\prod_{i=1}^{d-\ell}(i^2-e^2)\prod_{i=d-\ell+1}^{d+\ell}(i+\eta)
 \le e(1-e^2)(d+m)!(d-m)! .
\]
Since $d-\ell\ge1$, we can retain the first pair $1-e^2$ and bound the others
by $i^2$. For $\eta\le0$, bounding $i+\eta$ by $i$ gives
$(d+\ell)!(d-\ell)!$. For $\eta>0$ we have $\ell<m$, and bounding
by $i+1$ gives at most $(d+\ell+1)!(d-\ell-1)!$. Both estimates use
monotonicity of $(d+j)!(d-j)!$ for $0\le j\le d$.
Consequently $|H_0|\ge B_m/[e(1-e^2)]\ge B_m(1/e+e)$.

Pairing $\pm j$ in $T$ produces alternating terms of decreasing
magnitude $2zB_j/(j^2-z^2)$ for $j>m$, so
$|T|\le B_{m+1}/(m+1-z)<B_m$. Symmetry gives $p_j\le1/2$ for $j\ne0$. If $0\in\mathcal E$, the nodes $\pm2$ are present and
$B_2/B_0=d(d-1)/[(d+1)(d+2)]\ge3/10$, whence $p_0\le 5/8$. In particular every $p_j\le2/3$.
On either side of $z$, let $p$ be the mass of the nearest node of $\mathcal E$.
The contribution from that side to $P$ has magnitude at most $p/e+(1-p)/2$ by the spacing
of the nodes. The two contributions have opposite signs. Hence
\[
 |P|\le\frac{2}{3e}+\frac16,\qquad
 |T+CP|<B_m\left(\frac{2}{3e}+\frac76\right)
 \le B_m(1/e+e).
\]
The last inequality follows from $(1-2e)(2-3e)\ge0$.
Thus $\Omega H>0$ in every gap.

\emph{Outside the window.}
For $z>m$ put $x=z^2$. Pair $\pm j$ in $H/z$ and bound the
$p_j$-average of $1/(x-j^2)$ by $1/(x-m^2)$. Since $\sum s_jB_j=C$,
\[
 \frac{(x-m^2)H(z)}z
 \ge\sum_{j=-m}^m\frac{s_j B_j(j^2-m^2)}{x-j^2}.
\]
The endpoint terms vanish. Set $g=m-1$, $Q(t)=\prod_{j=-g}^g(t-j)$ and
\[
 f(t)=\frac1{(x-t)\prod_{a=m+1}^d(a^2-t)} .
\]
For $|j|\le g$, $Q'(j)=(-1)^{g-j}(g+j)!(g-j)!$. Moreover,
\[
 (d+j)!(d-j)!=(g+j)!(g-j)!\,(m^2-j^2)
       \prod_{a=m+1}^d(a^2-j^2).
\]
The sum on the right therefore equals
\[
 (2d)!\sum_{j=-g}^g\frac{f(j^2)}{Q'(j)}
 =(2d)!\sum_{j=0}^g
 \frac{f(j^2)}{\prod_{0\le i\le g,\ i\ne j}(j^2-i^2)} .
\]
Indeed $Q(t)=t\prod_{i=1}^g(t^2-i^2)$, so the two terms at $\pm j$
cancel the factor two in $Q'(j)$ for $j>0$. At zero the derivative
already equals the displayed denominator.

The final sum, without $(2d)!$, is the coefficient of $t^g$ in the
polynomial $I$ of degree at most $g$ interpolating $f$ at $0^2,1^2,\ldots,g^2$.
Since $f-I$ has $g+1$ distinct zeros, repeated application of Rolle's
theorem gives this coefficient as $f^{(g)}(\xi)/g!$ for some
$0<\xi<g^2$. Each reciprocal factor of $f$ has positive derivatives
of every order on $[0,g^2]$, so the coefficient is strictly positive.
Thus $H(z)>0$ for $z>m$. Since $\Omega(z)>0$ there, evenness
completes the proof.
\end{proof}

Positivity on the entire real line is essential here. Values at the interpolation nodes specify probabilities, but a single polynomial amplitude must have nonnegative squared modulus between the nodes as well. The lemma closes this gap for the binomial weights.

\Needspace{10\baselineskip}
\section{Rectangular complementation and the central query}\label{sec:rectangle-reflection}

\subsection{Reversing a path by taking complements}
To retrace an amplitude transfer we need the transpose of its real orthogonal matrix. Complementing diagrams in a rectangle exchanges the incoming and outgoing edges and produces this transpose with another forward query. The argument works for any rectangle width.

\begin{boxproposition}[Reversing a sequence using only forward queries]\label{prop:rectangle-reflection}
Fix a rectangle with $d$ rows of width $m\ge2$. For each diagram inside it set $\lambda_i^c=m-\lambda_{d+1-i}$. Take any feasible sequence supported inside the rectangle. Read its levels backwards, placing the weight of each edge $(\lambda,\mu)$ on $(\mu^c,\lambda^c)$.

The resulting sequence is feasible with the same number of forward calls. Thus the original output weights become the new input weights under complementation. The complemented Bell initialization is the decoder distribution at $(m,\ldots,m,m-1)$.
\end{boxproposition}
\begin{proof}
In Weyl's dimension formula, the pair of rows $i<j$ for the complement gives the factor for rows $d+1-j<d+1-i$ of the original diagram. Thus $D_{\lambda^c}=D_\lambda$. Rotation sends cell $(i,j)$ to $(d+1-i,m+1-j)$, taking content $c$ to $m-d-c$. Let $S_\lambda$ be the matrix in Eq.~\eqref{eq:cauchy-transport} restricted to children inside the rectangle. Label the children of $\lambda^c$ by the parents of $\lambda$ and vice versa. Then $S_{\lambda^c}=S_\lambda^T$ because the dimension factors agree and the content difference becomes $(m-d-a)-(m-d-b)=b-a$.

Consider a conversion at $\lambda$ with physical Gram matrix $X\succeq0$. The omitted child rows $O_\lambda$ receive zero weight, so positivity gives $O_\lambda X^{1/2}=0$. The full one-query matrix is an isometry and consequently $S_\lambda^T S_\lambda X=X$. For the reflected conversion take $X'=S_\lambda X S_\lambda^T$. Its input diagonal is the original output diagonal, and its retained output block is $S_\lambda^TX'S_\lambda=X$. Both have trace $\Tr X$, so the full reverse isometry assigns zero weight to children outside the rectangle. A scalar route $(\lambda,\mu)\to(\kappa,\nu)$ reflects to $(\nu^c,\kappa^c)\to(\mu^c,\lambda^c)$ with the same weight. These two operations exchange the incoming and outgoing allocations at every edge.

The Bell weights are $D_{(2)}/d^2$ and $D_{(1,1)}/d^2$. Their reflected diagram is the complement of $(1)$ and therefore has dimension $d$. Its parents $(2)^c$ and $(1,1)^c$ have the same dimensions as $(2)$ and $(1,1)$, respectively. Thus each weight equals its parent dimension divided by $d^2$, as required by Eq.~\eqref{eq:young-terminal}.
\end{proof}

The transpose acts only on known coefficients. The reversed path still queries $U$ in every slot.

\subsection{Proof of Proposition~\ref{prop:staircase-center}}

Choosing an eigenvector as the input suffices to match the weights. To find one, associate the input amplitudes $u_j$ with the rational function
\[
 H(z)=\sum_j\frac{\sqrt{\rho_j}\,u_j}{z-c_j}=\frac{h(z)}{P(z)},
 \qquad P(z)=\prod_i(z-c_i).
\]
The input amplitudes are the residues divided by $\sqrt{\rho_j}$, and the output amplitudes are $\sqrt{\rho_i}\,H(1-c_i)$. Because $P(-z)=(-1)^dP(z)$ and $\rho_i=-P(c_i-1)/P'(c_i)$ by Eq.~\eqref{eq:young-dimension-resolvent}, these expressions reduce to
\[
 u_i=\frac{h(c_i)}{\sqrt{\rho_i}P'(c_i)},\qquad
 (\mathsf T_d u)_i=(-1)^{d-1}\frac{h(1-c_i)}{\sqrt{\rho_i}P'(c_i)} .
\]
The simplest numerator unchanged by reflection is $h=1$. The residues of $1/P$ yield the following distribution.

\begin{proof}
With $h=1$ the calculation above gives $u_i=1/(\sqrt{\rho_i}P'(c_i))$ and $\mathsf T_d u=(-1)^{d-1}u$. To normalize $u$, combine the factors in $\rho_i P'(c_i)^2=-P(c_i-1)P'(c_i)$ into the derivative of a single polynomial.
The roots of $Q(z)=P(z)P(z-1)$ are the consecutive integers $1-d,\ldots,d$.
Consequently
\[
 |u_i|^2=\frac{1}{|Q'(c_i)|}
 =\frac1{(d+c_i-1)!(d-c_i)!}
 =\frac{\binom{2d-1}{2i-1}}{(2d-1)!}.
\]
Exactly $i-1$ roots of $P$ exceed $c_i$, giving the required sign.
The odd-indexed entries of row $2d-1$ sum to $2^{2d-2}$, so $u/\|u\|=v$.
\end{proof}

\subsection{Dimension factors at the staircase}\label{app:midpoint-coefficients}
The middle query takes place at the staircase $\sigma=(d,d-1,\ldots,1)$. For each parent $\mu_i=\sigma-e_i$, let $c_i$ be the content of the removed cell. Weyl's formula gives
\begin{equation}\label{eq:staircase-data}
 \begin{gathered}
 c_i=d+1-2i,\qquad D_\sigma=2^{d(d-1)/2},\\
 \rho_i=\frac{D_{\mu_i}}{D_\sigma}
 =\prod_{j=1}^{i-1}\frac{2j+1}{2j}
  \prod_{j=1}^{d-i}\frac{2j-1}{2j}.
 \end{gathered}
\end{equation}
Empty products equal one. Complementation in the $d\times(d+1)$ rectangle takes $\mu_i$ to a child of the same dimension with content $1-c_i$. Substituting these data into the physical Cauchy matrix gives the reflection $\mathsf T_d$ in Eq.~\eqref{eq:staircase-involution}.

\subsection{Gram matrices at the central query}
For $\sigma=\sigma_d$ and $c_i=d+1-2i$, put $A(z)=\prod_i(z-c_i)$ and $K=2^{d-1}(d-1)!$. The choice $\ell_i=K/A'(c_i)$ fixes the scaling of the residues used in Proposition~\ref{prop:staircase-center}. With the dimension-weighted coordinates of Eq.~\eqref{eq:physical-gram-coordinates}, the central block is
\begin{equation}\label{eq:binomial-center}
 \ell_i=(-1)^{i-1}\binom{d-1}{i-1},\qquad
 Y_{\sigma\sigma}=\gamma_d\ell\ell^T,\qquad
 \gamma_d=\frac{D_\sigma(2d-1)!}{16^{d-1}((d-1)!)^2}.
\end{equation}
Equation~\eqref{eq:staircase-data} gives $\gamma_d\ell_i^2/D_{\mu_i}=w_d(c_i)$, so the physical Gram matrix is $vv^T$ with $v$ given by Eq.~\eqref{eq:overview-binomial}.

\subsection{A common prefix for qutrits}\label{app:shared}

For $d=3$ the two circuits can share all six calls through the central query of the clean circuit. The first two calls give the Bell weights on $(2,1)$. For $k=3$ the interpolation in Eq.~\eqref{win:interpolation} gives an even quadratic with $F(0)=5/48$ and $F(1)=6/48$. Choosing $h(z)=(z+i\sqrt5)/\sqrt{48}$ gives the complex input of Eq.~\eqref{eq:qutrit-column-amplitudes} and weights $(5,10,1)/16$ at $(2,0,-2)$.
The residues $(1+i\sqrt5,1-i\sqrt5)/\sqrt8$ in Eq.~\eqref{unif:residues}
have a Gram matrix with real part $\Gamma$. Since the conversion matrix is real,
this choice also works for ordinary inversion. Two scalar steps reach $(3,2,1)$.
On call six, multiplying the signed input amplitudes by the square roots of the
parent dimensions $(3,6,15)$ gives
\[
 (\sqrt{3\cdot5},-\sqrt{6\cdot10},\sqrt{15\cdot1})/4
 \ \propto\ (1,-2,1).
\]
These are the relative residues of the ordinary closing conversion.
Thus call six both closes the square stage at $T_3$ and matches the staircase to its complement. The common output has weights $(1,10,5)/16$ at $(3,1,-1)$.
Both circuits recover the data on call ten, but their reset costs differ. By Proposition~\ref{prop:representation-reset}, the conjugate Bell pair takes one more call to erase and the two forward Choi states take four.

\Needspace{12\baselineskip}
\section{Resetting the decoder program}\label{app:route-constraints}\label{app:reset}
Completing every occupied diagram to the same rectangle leaves the same determinant phase on every branch. This gives the reset circuit in Proposition~\ref{prop:representation-reset}. For optimality we must also rule out a shorter reset that mixes the branches.

\begin{proof}
\emph{Completing the rectangle.}
The Bell identity suggests acting on the reference half by $\overline{U_\lambda}$ up to a phase common to all branches. Multiplying by $(\det U)^s$ gives highest weight $(s-\lambda_d,\ldots,s-\lambda_1)$. The smallest $s$ making all these rows nonnegative is $W$. The resulting diagrams are the rotated complements
$\lambda^c=(W-\lambda_d,\ldots,W-\lambda_1)$ in one rectangle. Each has $r=dW-N$ cells and carries
$U_{\lambda^c}\simeq(\det U)^W\overline{U_\lambda}$.
Use the diagram label to select a known encoding of the second Bell register into a copy of $\lambda^c$ in $(\C^d)^{\otimes r}$. On every branch apply the same $r$ unconditional calls, one to each register, and undo the encoding. Since $(A\otimes\overline A)\ket{\Phi_D}=\ket{\Phi_D}$ for unitary $A$, each branch returns a known Bell state with the same phase $(\det U)^W$. A known gate can now unprepare the coherent sum.

\emph{Necessity of the width.}
Consider any normalized homogeneous program \(v(U)\) of degree \(N\), with fixed scratch included. An arbitrary $r$-call reset may mix all components. Write $C(U)v(U)=g(U)\xi$, where $C(U)$ is an isometry and $\xi$ is the fixed normalized output. Taking the overlap with $\xi$ shows that $g$ is homogeneous of degree $N+r$ and has unit modulus. The polynomial argument in Section~\ref{sec:clean-inversion} gives $g(U)=c(\det U)^s$ and $N+r=ds$. Multiplying by $C(U)^\dagger$ gives $C(U)^\dagger\xi=\overline{g(U)}v(U)$, so we can examine each diagram coordinate even if the reset mixes labels. Taking complex conjugates keeps the circuit entries polynomial and gives
\begin{equation}\label{eq:reset-highest-weight}
 C(U)^{\mathsf T}\overline\xi=g(U)\overline{v(U)} .
\end{equation}
Each component on the left is a homogeneous polynomial of degree $r$, hence a linear combination of matrix coefficients of $U^{\otimes r}$. Every highest weight occurring there has nonnegative entries. On the right, conjugation and the determinant twist take each supported $\lambda$ to the highest weight
\[
 (s-\lambda_d,\ldots,s-\lambda_1).
\]
This correspondence is injective. A nonzero coefficient block stays nonzero under conjugation, the twist and a change of basis, and inequivalent blocks are orthogonal on $\U(d)$. Thus even a program with overlapping coefficient ranges requires $s\ge\lambda_1$ for every supported $\lambda$. It follows that $r=ds-N\ge dW-N$.
\end{proof}

\section{Implementing the known gates}\label{app:gate-detail}

\subsection{The query registers}

\begin{figure}[!htbp]
\centering
\begin{tikzpicture}[x=.89cm,y=.82cm,font=\small,>=Stealth,
gate/.style={draw=QPblue,fill=QPbluewash,rounded corners=1.5pt,align=center,minimum width=1.55cm,inner sep=3pt},
op/.style={draw=QPgreen,fill=QPgreenwash,rounded corners=1.5pt,align=center,minimum width=1.4cm,inner sep=2pt}]
\foreach \y/\lab/\out in {0/{\lambda,\mu}/{\kappa,\nu},-1/{\overline{\mathcal H}_\mu}/{\overline{\mathcal H}_\nu},-2/{Q\colon 0}/{0},-3/{\mathcal H_\lambda}/{\mathcal H_\kappa},-4/{e\colon 0}/{0}}{
 \node[anchor=east] at (0,\y){$\lab$};
 \draw[->] (0,\y)--(13.6,\y);
 \node[anchor=west] at (13.6,\y){$\out$};}
\node[gate,minimum height=3.83cm] at (2,-2){$W_n^{\rm in}$\\[3pt]allocate\\and couple};
\node[op,fill=ink,text=white,draw=ink,minimum height=.58cm] at (4.95,-2){$U$};
\draw[ink,thick] (7.45,0)--(7.45,-2);
\fill[ink] (7.45,0) circle(2.2pt);
\node[above] at (9.1,-2){$\kappa$};
\node[gate,minimum height=1.34cm] at (7.45,-2.5){$C^\dagger$\\recouple};
\node[gate,minimum height=3.83cm] at (11.15,-2){Relabel\\and reset\\the flag};
\node[above] at (5,0){$\lambda,\nu$};
\node[above] at (5,-1){$b$};
\node[above] at (5,-3){$a$};
\node[above] at (5,-4){route flag};
\draw[draw=ink!70,dashed,rounded corners=3pt] (6.34,.76) rectangle (12.7,-4.60);
\node[fill=white,text=ink] at (9.5,.76) {$W_n^{\rm out}$};
\end{tikzpicture}

\small
$\ket\psi_G\ket\Phi_{RQ}\ \xrightarrow{\,U_Q,\ C_{QG}^\dagger\,}\
 V_2(U)\ket\phi\ \xrightarrow{\ \text{repeat the block }N-2\text{ times}\ }\
 V_N(U)\ket\phi\ \xrightarrow{\ F\ }\ \ket{\eta_U}\ket\phi_G$
\caption{One iteration of the query circuit. Only $Q$ passes through $U$. The controlled coupling $C^\dagger$ and the final flag rotation together implement $W_n^{\rm out}$ on padded registers. The query and flag registers return to zero. The full sequence below the circuit ends at data recovery, before any optional reset of the memory.}
\label{fig:wires}
\end{figure}
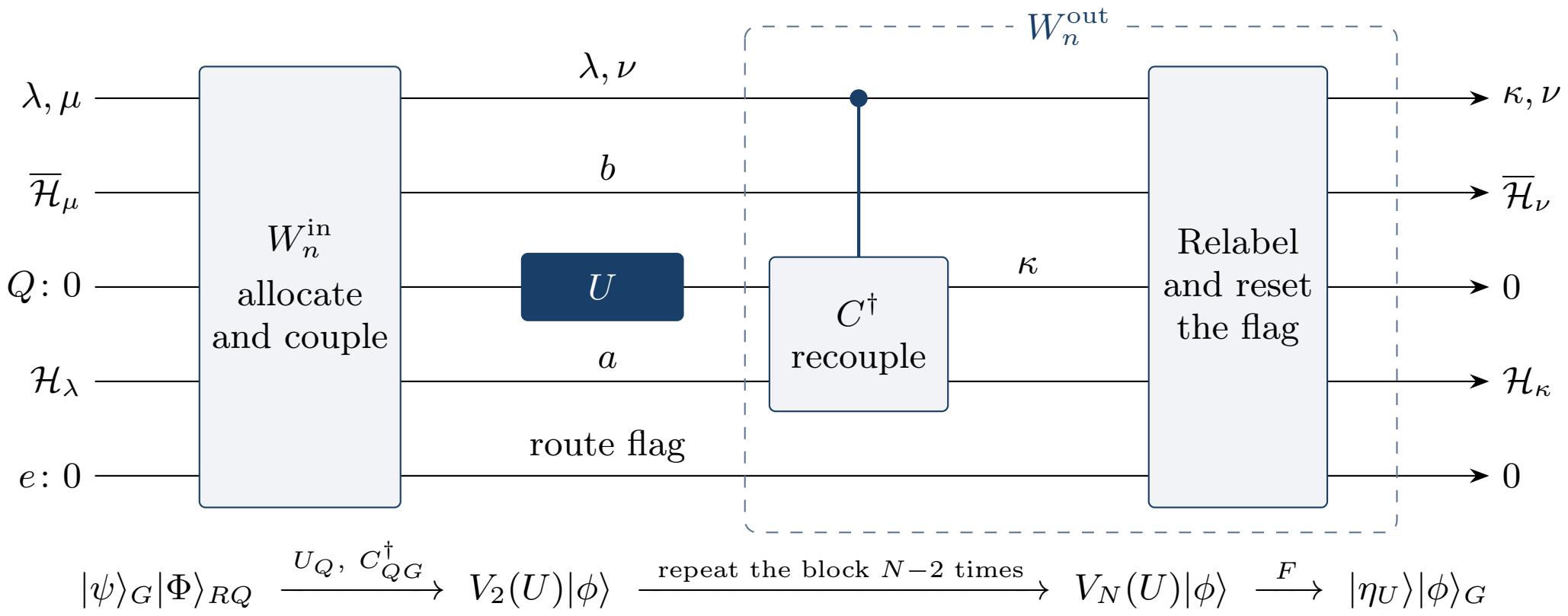

At level $n$ the logical data need not occupy a separate register. They are spread over the representation and its reference. The next query acts on a fresh fundamental register obtained from the reference, and the output rotation removes the route information before the next step (Fig.~\ref{fig:wires}). Tracing out the route before the rotation would remove the cross terms between paths that must interfere.

\subsection{Size of the rectangular circuit's middle encoding}\label{sec:canonical-memory}
The final program of the rectangular circuit occupies two $d$-level registers, but the encoding at the midpoint requires a larger space. At the staircase, every binomial parent weight is positive and
\begin{equation}\label{eq:canonical-midpoint-dimension}
 \dim\mathcal H_{\rm mid}
 =D_{\sigma_d}\sum_{\mu\nearrow\sigma_d}D_\mu
 =dD_{\sigma_d}^2=d\,2^{d(d-1)}.
\end{equation}
The last equality follows from Weyl's formula, in which every factor for the staircase equals two. The encoded family spans this entire space. To see this, multiply the amplitude on each edge of weight $w_\mu$ by $\sqrt{D_\mu/(dD_{\sigma_d}w_\mu)}$. An invertible rescaling preserves the dimension of the span. The decoder then maps the family to $\operatorname{vec}(U_{\sigma_d})/\sqrt{D_{\sigma_d}}\otimes\phi$, where $\operatorname{vec}$ stacks the matrix entries. Irreducibility makes the linear span of $U_{\sigma_d}$ the full matrix algebra, while $\phi$ spans $\C^d$. Thus any fixed lossless isometric realization of this family needs at least $\lceil\log_2\dim\mathcal H_{\rm mid}\rceil=d(d-1)+\lceil\log_2d\rceil$ live qubits, including the data.
\subsection{Proof of Proposition~\ref{prop:space}}

\begin{proof}
For an occupied edge set $\mathcal A_n$ and flags of counts $r_{\lambda\nu}$ after Gram factorization, the two successive dimensions in an explicit layout are
\begin{equation}\label{eq:active}
 B_n=\sum_{(\lambda,\mu)\in\mathcal A_n}D_\lambda D_\mu,\qquad
 P_n=d\sum_{\lambda,\nu}r_{\lambda\nu}D_\lambda D_\nu .
\end{equation}
One may reuse a single padded space of the maximum of these sizes and the input and decoded sizes. Each flag rank is at most $d$. The character of the symmetric power of $\C^d\otimes\C^d$ gives the Cauchy identity $\sum_{|\lambda|=n}D_\lambda^2=\binom{n+d^2-1}{n}$. Equivalently, decompose the two tensor powers by Schur--Weyl duality and take invariants under simultaneous permutations. Only equal labels contribute, with multiplicity one. Write $S_n=\binom{n+d^2-1}{n}$ and let $h_n$ count the diagrams at level $n$. By Cauchy--Schwarz, $P_n\le d^2(\sum_{|\lambda|=n}D_\lambda)^2\le d^2 h_n S_n$. Applying the same estimate to each level in $B_n$ gives $B_n\le\sqrt{h_n S_n h_{n-1} S_{n-1}}$. For $n\le d(d+1)$, $\log S_n=O(d^2)$ and $\log h_n\le d\log(n+1)$. Thus either register fits in $O(d^2)$ qubits.

For the rectangular circuit use the midpoint in Eq.~\eqref{eq:canonical-midpoint-dimension}. For the ordinary circuit take $M=\lfloor d/2\rfloor$ and the occupied diagram $T_M$. In the Weyl product the pairs $i\le M-2$, $j>M$ each contribute at least $1+M/(d-1)$. Thus $D_{T_M}\ge(1+M/(d-1))^{(M-2)(d-M)}$. These lower bounds apply to the two specified layouts. They leave open the space required by other query-optimal circuits.

For gate synthesis we use the schedule and precision estimates below. A Gelfand--Tsetlin pattern has $O(d^2)$ integers of $O(\log d)$ bits here. Use the fundamental and dual Clebsch--Gordan circuits~\cite{bacon-schur,mixed-schur,mixed} on these patterns and polynomial-size controlled rotations on the labels. Polynomially many such blocks, each to inverse-polynomial share of $\epsilon$, give the claim by telescoping. This implementation need not achieve the compact space bound.
\end{proof}

\begin{table}[!htb]\centering
\caption{Qutrit circuits have equal peak dimensions but differ fivefold at release. Equation~\eqref{eq:active} counts basis states before reset, excluding scratch space.}
\label{tab:active}
\setlength{\tabcolsep}{10pt}\begin{tabular}{@{}lrrr@{}}
\toprule
Circuit & Peak encoded $B_n$ & Peak prepared $P_n$ & At release $B_{11}$\\
\midrule
Square & 405 & 675 & 135\\
Rectangle & 405 & 675 & 27\\
\bottomrule
\end{tabular}
\end{table}

\paragraph{Schedule size.}
We bound the lengths of the operation lists for the two uniform constructions. In the square schedule there are $O(d^2)$ closing and meeting operations altogether. Each meeting has a bounded number of inputs and outputs. The two inner marks can be split into $O(d)$ shares per side, already $O(d^2)$ shares in total. Each share or bypass follows at most $O(d^2)$ scalar steps. The resulting list has $O(d^4)$ entries even before coincident scalar paths are combined. The rectangular construction has $O(d)$ columns, with $O(k^2)$ scalar records in column $k$ and its reflection, hence $O(d^3)$ records. These upper bounds allow a sequential scan with gates controlled by the level and labels. No random-access memory is needed. A flag set has size at most the list length. The number of incoming marks in a conversion is at most $d$.

\paragraph{Coupling the reference without dense synthesis.}
The transform on the representation register is one fundamental coupling. The reference uses a reciprocal coupling, related to dual Clebsch--Gordan transforms~\cite{mixed-schur}. We give an alternative implementation to make the phase and cost explicit. Fix $\nu$ and consider the input direct sum over $\mu\nearrow\nu$. Prepare a normalized Bell pair, couple the first half with $\mu$ using $C^\dagger$, and select child $\nu$. On the retained copy of the old label project onto a known vector with amplitudes $\sqrt{D_\mu/(dD_\nu)}$. The sum of their squares is at most one, so one unused label completes the vector. The good block on the remaining row and Bell register is exactly
\[
 \frac{1}{\sqrt d}\sqrt{\frac{D_\mu}{dD_\nu}}\,(C_{\nu\mu})_{mj,b}
 =\frac1d(F_{\nu\mu})_{bj,m}.
\]
Concatenation over $\mu$ gives an isometry scaled uniformly by $1/d$. Both success and input subspaces have known flag tests. Exact amplitude amplification of this known block therefore costs $O(d)$ couplings, with no oracle calls. For instance, first reduce the good amplitude by a known rotation to $\sin[\pi/(4t+2)]\le1/d$ with $t=O(d)$, then use $t$ reflection pairs. This also implements the final decoder. The input multiplicity label is erased coherently in the good block.

Use a real coupling basis throughout. The sign of an off-diagonal recoupling can alternatively be corrected without a phase convention. Prepare a fixed highest-weight basis state of the common child, split it along one path, exchange the last two factors, and recouple along the other path. The overlap block is the real number $\tau$ of Eq.~\eqref{eq:young-CG-contraction}. Its known modulus $\sqrt{1-1/(b-a)^2}\ge\sqrt3/2$ on a scalar route allows the same amplification with a constant number of known transforms. The resulting sign cancels the scalar sign. On a conversion the two paths coincide and the diagonal entry is fixed. Terminal changes of basis on two copies use the same fundamental transform. At the complement of one box the dual fundamental can be identified by reversing weights and fixing lowering-operator signs in the $d$-dimensional space.

\paragraph{Bit costs and precision.}
The integer dimensions have $O(d^2)$ bits by the Cauchy identity. For the ordinary schedule all dimension-weighted Gram entries can be obtained from the rational formulas of Appendix~\ref{unif:rational}. The products $P_s^2$ telescope. Each individual probability is a ratio of products of polynomially many polynomial-bit integers, or a sum of polynomially many such ratios. Exact elimination of a rational positive semidefinite block uses ratios of minors of polynomial bit length. Square roots enter when preparing the flags. Thus rational preprocessing of weights does not imply rational unitary gates.

For a binomial column use interpolation on $O(d)$ integer nodes with factorial data and clear denominators. The degree is $O(d)$ and the integer coefficient bit lengths are polynomial in $d$ by the Lagrange formula. Square-free decomposition separates multiplicities. Standard complex polynomial root isolation and refinement~\cite{root-isolate} give the upper-half-plane roots to $b$ bits in polynomial time in $d,b$. The separation from the conjugate of any distinct nonreal root is at least $2^{-\operatorname{poly}(d)}$ by the integer discriminant bound applied to the square-free part. At each integer node the known nonzero squared modulus is a rational number of polynomial bit length. Root magnitudes are at most $2^{\operatorname{poly}(d)}$ by the coefficient bound. The product rule therefore costs at most polynomially many guard bits for the normalized phases. A reversed conversion uses the forward output amplitudes, which have known binomial magnitudes.

In both lists exact zero routes are omitted. Nonzero normalizations are bounded below by $2^{-\operatorname{poly}(d)}$ using the rational squared weights or the explicit binomial values. Real Gram factors can be chosen by rational $LDL^T$ followed by square roots, so cancellations within a single flag can be handled before rounding. Label rotations can be decomposed into two-level gates by successive elimination. With $L$ primitive coupling or rotation blocks, use operator accuracy $\epsilon/L$ per block. The resulting error is at most $\epsilon$ on the initialized subspace by the triangle inequality. There are $O(d^3)$ fundamental coupling calls for the reciprocal construction over $O(d^2)$ queries, with polynomial additional label logic. Efficient Schur circuits~\cite{bacon-schur} and finite-gate approximation~\cite{solovay} give a polynomial bound in $d$ and $\log(1/\epsilon)$. This estimate is for approximating the known operations. The exact query model permits the ideal rotations.

\FloatBarrier

\begingroup

\clearpage\noindent\textbf{Supplemental references}\par\begin{supprefs}
\small\setlength{\itemsep}{3pt}
\raggedright
\bibitem{no-control}
M. Ara\'ujo, A. Feix, F. Costa, and \v{C}. Brukner,
\emph{Quantum circuits cannot control unknown operations},
New J. Phys. \textbf{16}, 093026 (2014),
\href{https://arxiv.org/abs/1309.7976}{arXiv:1309.7976}.
\bibitem{gavorova-topology}
Z. Gavorov\'a, M. Seidel, and Y. Touati,
\emph{Topological obstructions to quantum computation with unitary oracles},
Phys. Rev. A \textbf{109}, 032625 (2024),
\href{https://arxiv.org/abs/2011.10031v3}{arXiv:2011.10031v3}, doi:10.1103/PhysRevA.109.032625.
\bibitem{comb08}
G. Chiribella, G. M. D'Ariano, and P. Perinotti, \emph{Quantum Circuit Architecture}, \href{https://doi.org/10.1103/PhysRevLett.101.060401}{Phys. Rev. Lett. \textbf{101}, 060401 (2008)}.
\bibitem{comb09}
G. Chiribella, G. M. D'Ariano, and P. Perinotti, \emph{Theoretical framework for quantum networks}, \href{https://doi.org/10.1103/PhysRevA.80.022339}{Phys. Rev. A \textbf{80}, 022339 (2009)}.
\bibitem{guide}
P. Taranto, S. Milz, M. Murao, M. T. Quintino, and K. Modi, \emph{A Guide to Higher-Order Quantum Operations}, \href{https://doi.org/10.1103/92c4-g7qs}{PRX Quantum \textbf{7}, 042001 (2026)}.
\bibitem{grinko-combs}
D. Grinko, S. Yoshida, M. Murao, and M. Ozols,
\emph{Sequential quantum processes with group symmetries},
\href{https://arxiv.org/abs/2510.07100v3}{arXiv:2510.07100v3} (2026).
\bibitem{knill-laflamme}
E. Knill and R. Laflamme,
\emph{Theory of quantum error-correcting codes},
Phys. Rev. A \textbf{55}, 900--911 (1997),
\href{https://doi.org/10.1103/PhysRevA.55.900}{doi:10.1103/PhysRevA.55.900}.
\bibitem{yoshida}
S. Yoshida, A. Soeda, and M. Murao,
\emph{Reversing Unknown Qubit-Unitary Operation, Deterministically and Exactly},
Phys. Rev. Lett. \textbf{131}, 120602 (2023), \href{https://arxiv.org/abs/2209.02907}{arXiv:2209.02907}.
\bibitem{qura}
Y.-A. Chen, Y. Mo, Y. Liu, L. Zhang, and X. Wang,
\emph{Quantum Algorithm for Reversing Unknown Unitary Evolutions},
\href{https://arxiv.org/abs/2403.04704v3}{arXiv:2403.04704v3} (2025).
\bibitem{bacon-schur}
D. Bacon, I. L. Chuang, and A. W. Harrow,
\emph{Efficient Quantum Circuits for Schur and Clebsch-Gordan Transforms}, \href{https://doi.org/10.1103/PhysRevLett.97.170502}{Phys. Rev. Lett. \textbf{97}, 170502 (2006)}. See also \emph{The Quantum Schur Transform: I. Efficient Qudit Circuits},
\href{https://arxiv.org/abs/quant-ph/0601001}{arXiv:quant-ph/0601001} (2006).
\bibitem{vershik-okounkov}
A. M. Vershik and A. Yu. Okounkov,
\emph{A New Approach to the Representation Theory of the Symmetric Groups. II},
J. Math. Sci. (N.Y.) \textbf{131}, 5471--5494 (2005).
\bibitem{mixed-schur}
Q. T. Nguyen, \emph{The mixed Schur transform: efficient quantum circuit and applications},
\href{https://arxiv.org/abs/2310.01613}{arXiv:2310.01613} (2023).
\bibitem{mixed}
D. Grinko, A. Burchardt, and M. Ozols, \emph{Gelfand--Tsetlin basis for partially transposed permutations, with applications to quantum information}, \href{https://arxiv.org/abs/2310.02252}{arXiv:2310.02252} (2023).
\bibitem{root-isolate}
K. Mehlhorn, M. Sagraloff, and P. Wang,
\emph{From Approximate Factorization to Root Isolation with Application to Cylindrical Algebraic Decomposition},
\href{https://arxiv.org/abs/1301.4870}{arXiv:1301.4870} (2014).
\bibitem{solovay}
C. M. Dawson and M. A. Nielsen, \emph{The Solovay-Kitaev algorithm},
Quantum Inf. Comput. \textbf{6}, 81--95 (2006).
\end{supprefs}
\endgroup
\end{document}